\documentclass[10pt,letterpaper]{article}
\usepackage[T1]{fontenc}
\usepackage{lmodern}
\usepackage{microtype}
\usepackage[margin=1in]{geometry}
\usepackage{amsmath,amssymb,amsthm}
\usepackage[numbers,sort&compress]{natbib}
\usepackage[hidelinks]{hyperref}
\hypersetup{pdfsubject={Probability and Statistics}}

\numberwithin{equation}{section}
\allowdisplaybreaks
\newtheorem{theorem}{Theorem}[section]
\newtheorem{lemma}[theorem]{Lemma}
\newtheorem{proposition}[theorem]{Proposition}

\author{\parbox{\dimexpr\textwidth-2\tabcolsep\relax}{\centering
  Wenrui Wu\textsuperscript{1}\quad Bingye Yang\textsuperscript{1}\quad
  Wen-Xin Zhou\textsuperscript{2}\quad Xu Guo\textsuperscript{3,*}\\[0.8em]
  \small
  \textsuperscript{1}School of Mathematical Sciences, Peking University, Beijing 100871, China\\
  \textsuperscript{2}Department of Information and Decision Sciences, University of Illinois Chicago,\\
  Chicago, IL 60607, USA\\
  \textsuperscript{3}School of Statistics, Beijing Normal University, Beijing 100875, China\\[0.6em]
  \nolinkurl{wenruiwu@stu.pku.edu.cn}, \nolinkurl{byyang25@stu.pku.edu.cn}\\
  \nolinkurl{wenxinz@uic.edu}, \nolinkurl{xustat12@bnu.edu.cn}\\[0.3em]
  \textsuperscript{*}Corresponding author}}
\date{}

\theoremstyle{remark}
\newtheorem{paperremark}{Remark}[section]
\newcommand{\suppLemma}[1]{Lemma~#1}
\newcommand{\mainTheorem}[1]{Theorem~#1}
\newcommand{\mainProposition}[1]{Proposition~#1}

\newcommand{\mainEquation}[1]{equation~(#1)}

\makeatletter
\newenvironment{condition}[1]{%
  \begingroup
  \tagsleft@true
  \begin{equation*}
  \tag{#1}
}{%
  \end{equation*}
  \endgroup
}
\makeatother

\title{Cram\'er-type moderate deviations for high-dimensional U-statistics}
\hypersetup{pdftitle={Cram\'er-type moderate deviations for high-dimensional U-statistics},
  pdfauthor={Wenrui Wu, Bingye Yang, Wen-Xin Zhou, Xu Guo}}

\begin{document}
\maketitle

\begin{abstract}
In this work, we establish Cram\'er-type moderate deviation theorems for high-dimensional self-normalized U-statistics under finite moment conditions. These results substantially extend recent developments on Cram\'er-type moderate deviations for self-normalized sums. The nonlinear structure of U-statistics introduces new analytical challenges, especially in high dimensions. We further establish Cram\'er-type moderate deviation theorems for two-sample U-statistics. As a by-product, we develop several Cram\'er-type moderate deviation results for one-sample and two-sample self-normalized sums under general correlation structures, which may be of independent interest.
Finally, we apply our theory to high-dimensional one-sample and two-sample Wilcoxon statistics. 


\end{abstract}

\section{Introduction}

Let \(\{X_i\}_{i=1}^n\) be a sequence of independent and identically distributed (i.i.d.) $d$-dimensional random vectors with mean zero. Let 
\[
h:\underbrace{\mathbb{R}^d\times \mathbb{R}^d\times \cdots \times \mathbb{R}^d}_{m\ \text{times}}\to \mathbb{R}^p
\]
be a $p$-dimensional symmetric kernel, and for a vector $a$ denote by $a^{(j)}$ its $j$th component. Consider the $p$-dimensional U-statistic of order $m$,
\[
U_n=\binom{n}{m}^{-1}\sum_{1\le i_1<\cdots<i_m\le n} h(X_{i_1},\ldots,X_{i_m})
    =(U_n^{(1)},\ldots,U_n^{(p)})^\top,
\]
where $n$ denotes the sample size. For each component, define the first-order projection
\[
h_1^{(j)}(x)=\mathbb{E}\bigl\{h^{(j)}(X_1,\ldots,X_m)\mid X_1=x\bigr\},
\]
and let $\sigma^{(j)2}=\mathrm{Var}\bigl(h_1^{(j)}(X_1)\bigr)$. Since the variances $\sigma^{(j)2}$ are typically unknown, we work with the studentized (equivalently, self-normalized) U-statistics
\[
T_n^{(j)}=\frac{\sqrt{n}\,\bigl(U_n^{(j)}-\theta^{(j)}\bigr)}{m s_1^{(j)}},
\qquad j=1,\ldots,p,
\]
where $s_1^{(j)}$ denotes the jackknife estimator of $\sigma^{(j)}$ and $\theta=\mathbb{E}(U_n)$. This paper investigates Cram\'er-type moderate deviation theorems for the high-dimensional studentized U-statistic $T_n$.

When $p$ is fixed (in particular, when $p=1$), the Gaussian approximation theory for U-statistics has been extensively studied. Early results, typically derived under exponential moment conditions, include Berry-Esseen bounds controlling the absolute approximation error between the distribution of a normalized U-statistic and the standard normal law \cite{1977Chan, helmers1985berry}, as well as Cram\'er-type moderate deviation theorems quantifying the relative error in tail probabilities \cite{vandemaele1985cramer}. Building on techniques developed in \cite{shao1999cramer}, subsequent work established Berry-Esseen type bounds for classical self-normalized one-sample U-statistics under weaker assumptions \cite{wang2000berry, leung2024nonuniform} and Cram\'er-type moderate deviation theorems under only finite second- or third-moment conditions \cite{LaiShaoWang2011, shao2016cramer}. Related developments include moderate deviation results for the two-sample $t$-statistic \cite{Cao2007}, Cram\'er-type moderate deviation theorems for self-normalized two-sample U-statistics \cite{chang2016cramer}, and recent advances for degenerate self-normalized U-statistics \cite{ge2025self}.

The rapid growth of high-dimensional data has generated substantial interest in the behavior of complex test statistics that involve many marginal components. \cite{cherno2013, cherno2017} developed Gaussian approximations over hyperrectangles for maxima of sums of independent random vectors. For high-dimensional U-statistics, \cite{chen2018gaussian} established parallel Gaussian approximation results. In particular, for $m = 2$, \cite{chen2018gaussian} proved that
\begin{equation}
\label{berry_esssen_highU}
    \sup_{A \in \mathcal{R}} \Big| \mathbb{P} \big\{ \sqrt{n} (U_n - \theta) \in A \big\} - \mathbb{P}(Z^{\Sigma} \in A) \Big| \leq C \bigg\{ \frac{B_n^2 \log^7 (pn)}{n} \bigg\}^{1/6},
\end{equation}
under mild conditions, where $\mathcal{R}$ is the class of hyperrectangles in $\mathbb{R}^p$, $Z^{\Sigma} \sim N(0, \Sigma)$ is a $p$-dimensional Gaussian vector with covariance matrix $\Sigma$ corresponding to $h_1(X_1)$, and $B_n$ bounds the Orlicz norm of each coordinate of $h(X_1, X_2)$. This rate $\{ B_n^2 \log^7 (pn) / n \}^{1/6}$ was later sharpened to $\{ B_n^2 \log^5 (pn) / n \}^{1/4}$ in \cite{CHENG2022}.

It is important to emphasize that Cram\'er-type moderate deviation results are conceptually and technically distinct from Berry-Esseen bounds. Cram\'er-type moderate deviation theorems provide sharper asymptotic characterizations of tail probabilities, which is essential when analyzing extreme quantiles of max-type statistics. In contrast, Berry-Esseen bounds control the absolute error in distributional convergence and therefore do not offer sufficient precision for extreme quantiles, particularly in high-dimensional settings. 
To illustrate the limitation of Berry-Esseen bounds, consider $\Sigma= I_p$ in (\ref{berry_esssen_highU}). As $p(1 - \Phi(x)) \to 0$,
\[
\mathbb{P} \bigg( \max_{1 \leq j \leq p} Z_j^I > x \bigg) \sim p(1 - \Phi(x)) \ll \frac{p^{1-c}}{(\log p)^{1/2}} \ll \bigg\{ \frac{(\log p)^5}{n} \bigg\}^{1/4}
\]
whenever $x \geq (2c \log p)^{1/2}$, $n \ll (\log p)^6 p^{2c-2}$, and $c \geq 1$. Consequently, even if a Berry-Esseen bound such as (\ref{berry_esssen_highU}) is available, it does not justify approximating $\mathbb{P} ( \max_{1 \leq j \leq p} \sqrt{n} (U_{nj} - \theta) > x )$ by $\mathbb{P} ( \max_{1 \leq j \leq p} Z_j^I > x )$ for large values of $x$. Yet, in statistical applications involving max-type test statistics, rejection typically occurs only for such large $x$. Thus, using the quantile of $\max_{1 \leq j \leq p} Z_j^I$ to approximate that of $\max_{1 \leq j \leq p} \sqrt{n} (U_{nj} - \theta)$ requires a Cram\'er-type moderate deviation theorem rather than a Berry-Esseen bound. The technical foundations of these two theories differ substantially. Proofs of results like \eqref{berry_esssen_highU} rely on Slepian's interpolation and maximal moment inequalities derived from Stein's leave-one-out method \cite{cherno2013, chen2018gaussian}. In contrast, Cram\'er-type moderate deviation theorems under finite moment conditions are obtained through the conjugate distribution method and concentration inequalties developed via Stein's method \cite{shao1999cramer, shao2016cramer}. 

The challenging problem of establishing a Cram\'er-type moderate deviation theorem for the maxima of high-dimensional self-normalized statistics was recently addressed by \cite{qiu2025self}, which, to the best of our knowledge, is the first work to obtain such results under dependence. Define $T_{n,j} = \sum_{i=1}^n X_{ij} / \sqrt{\sum_{i=1}^n X_{ij}^2}$ for $1 \leq j \leq p$. Under the moment condition
\[
\max_{1 \le j \le p} \frac{{\mathbb{E}|X_{ij}|^{2+\tau}}}{(\mathbb{E} X_{ij}^2)^{1+\tau/2}} \le \gamma_\tau
\]
for some constants $0 < \tau \le 1$ and $\gamma_\tau < \infty$, along with regularity conditions on the correlation matrix of $X_i$, \cite{qiu2025self} proved that, as $n \to \infty$, the relative error between the tail probability of the coordinate-wise maximum and its Gaussian counterpart vanishes uniformly over the moderate deviation range of $x$. Specifically,
\[
\frac{\mathbb{P} \big( \max_{1 \le j \le p} T_{n,j} > x \big)}{\mathbb{P} \big( \max_{1 \le j \le p} Z_j^I > x \big)} \to 1, \quad
\frac{\mathbb{P} \big( \max_{1 \le j \le p} |T_{n,j}| > x \big)}{\mathbb{P} \big( \max_{1 \le j \le p} |Z_j^I| > x \big)} \to 1,
\]
uniformly for $1 \ll x \ll n^{\tau/(4 + 2\tau)}$ and $p \geq 1$, where $Z^I = (Z_1^I, \ldots, Z_p^I)^\top \sim N(0, I_p)$ is the standard $p$-dimensional Gaussian vector. For the maxima of self-normalized U-statistics,
\[
\max_{1 \le j \le p} T_n^{(j)}, \quad \text{where} \quad
T_n^{(j)} = \frac{\sqrt{n} (U_n^{(j)} - \theta^{(j)})}{m s_1^{(j)}}, \quad j = 1, \ldots, p,
\]
a natural question then arises: can a self-normalized Cram\'er-type moderate deviation theorem be established? The nonlinear structure of U-statistics makes this problem substantially more challenging than for self-normalized sums of independent random vectors. Moreover, the high dimensionality renders our analysis fundamentally different from previous studies on low-dimensional self-normalized U-statistics. 

In this paper, we develop Cram\'er-type moderate deviation results for high-dimensional self-normalized U-statistics. Our approach proceeds in two steps. First, we introduce an intermediate statistic that approximates the studentized U-statistic and decomposes it into a self-normalized version of the H\'ajek projection and a collection of degenerate remainder terms. The leading component is the linear term in the Hoeffding decomposition, while the nonlinear canonical remainders are shown to be negligible via suitable concentration bounds. Second, we approximate the resulting self-normalized linear term by a standard Gaussian vector by invoking a recent high-dimensional Cram\'er-type deviation theorem \cite{qiu2025self}. During this period, we improve the self normalized Cram\'er-type moderate deviation theorems in \cite{qiu2025self}, which retains the correlation matrix of the high-dimensional vectors under more general correlation conditions. 
This yields uniform ratio-type Gaussian approximations for high-dimensional U-statistics under finite low-order moment and general correlation structure. In particular, under a uniform third-moment condition, the admissible moderate deviation range for $x$ attains the optimal order $o(n^{1/6})$. Motivated by \cite{Cao2007} and \cite{chang2016cramer}, we further establish Cram\'er-type moderate deviation theorems for high-dimensional self-normalized two-sample U-statistics. As a by-product, we obtain Cram\'er-type moderate deviation theorem for two-sample self-normalized sums, which is of independent interest.

To illustrate the scope of our results, we apply the developed theory to high-dimensional one-sample and two-sample Wilcoxon tests. Contemporary statistical procedures built upon U-statistics arise in a wide range of problems, including robust estimation \cite{10.1093/biomet/30.1-2.81, c4091bd3-d888-3152-8886-c284bf66a93a, JOLY20163760, 10.1214/aoms/1177704172, fan2023robust, 10.3150/19-BEJ1149}, regression \cite{182de1d1-f0c1-37c4-a329-37874075a258, Zhou02042024, Cai11042025}, covariance matrix testing \cite{chen2023sharp, qiu2024minimax, he2021asymptotically}, high-dimensional mean testing \cite{chen2010tests, chen2010two, TonyCai2013}, and independence testing \cite{10.1214/14-AOS1255, 10.1214/20-AOS2041, 10.1214/21-AOS2151}. Our theoretical conclusions are applicable to these settings. In particular, relative to Berry-Esseen based approaches for constructing tests based on U-statistics, our theory replaces exponential-type moment requirements with a finite third moment condition while simultaneously providing a sharper characterization of tail probabilities. Intuitively, self-normalization mitigates the influence of extreme observations through an intrinsic cancellation mechanism; consequently, such statistics exhibit increased robustness under heavy-tailed distributions and can be analyzed under weaker moment assumptions.

The primary goal of this paper is to establish Cram\'er-type moderate deviation theorems for  \(\max_{1 \leq j \leq p} T_{n}^{(j)}\) under finite \(r\)th moment assumptions with \(2<r\leq 3\). The main contributions and technical challenges can be summarized as follows. First, we derive high-dimensional Cram\'er-type moderate deviation theorems for both one-sample and two-sample U-statistics, which are intrinsically nonlinear objects. Existing Cram\'er-type results for U-statistics are largely restricted to the one-dimensional setting \cite{shao2016cramer, chang2016cramer}, whereas high-dimensional Gaussian approximation results of Berry-Esseen type are currently available only for one-sample U-statistics \cite{chen2018gaussian}. Second, we work with self-normalized U-statistics, which introduce substantially technical difficulties.
Third, our two-sample results cover two-sample self-normalized sums as a special case, thereby providing an initial step toward a high-dimensional two-sample Cram\'er-type deviation theory. Lastly we also make improvement on Cram\'er-type moderate deviation theorems for self normalized one-sample sums in \cite{qiu2025self}. Now we retain the correlation matrix of the high-dimensional vectors under more general correlation conditions. 

The remainder of the paper is organized as follows. Section~\ref{sec_self_normalized_sums} establishs Cram\'er type moderate deviation for high-dimensional self-normalized sums under general correlation structure. Sections \ref{sec_one_sample_u} and~\ref{sec_two_sample_u} develop the one-sample and
two-sample U-statistic theory respectively. Section~\ref{sec_all_p_upgrades} gives extensions over optimal convergence range under additional dependence conditions. Section~\ref{sec_4} presents applications to one-sample and two-sample Wilcoxon statistics. The appendices contain auxiliary lemmas and all the proofs.

\medskip
\noindent\textbf{Notation.}
For a finite set $J$, $|J|$ denotes its cardinality. Let $1_E$ denote the indicator of an event $E$. The symbols $1_k$ and $I_k$ denote the $k$-vector of ones and the $k\times k$ identity matrix, respectively. For $u\in\mathbb R$, write $u_+=\max(u,0)$, and let $\operatorname{sign}(u)$ have its usual values
in $\{-1,0,1\}$. For a vector $x$, $x_j$ or $x^{(j)}$ denotes its $j$th coordinate. We set $\lVert x\rVert_\infty=\max_j|x_j|$.
For a symmetric matrix $A=(A_{jk})_{d \times d}$, $A^\top$ denotes its transpose,
$\lambda_{\min}(A)$ denotes its smallest eigenvalue, and $A(J)$ denotes its principal submatrix indexed by $J$. The diagonal sign matrix of A is defined as $\text{sign}(A) = \text{diag}(\text{sign}(A_{11}), \cdots, \text{sign}(A_{dd}))$, which has diagonal entries in $\{-1,1\}$. If a symmetric matrix $A_{d \times d}$ has positive diagonal, set
$\operatorname{corr}(A)=D_A^{-1/2}AD_A^{-1/2}$, where
$D_A=\operatorname{diag}(A_{11},\ldots,A_{dd})$; for a random vector
$X$, $\operatorname{corr}(X)=
\operatorname{corr}\{\operatorname{Cov}(X)\}$.  For a covariance matrix $\Sigma$, $Z^{\Sigma} \sim N(0,\Sigma)$ is a centered Gaussian vector with covariance matrix $\Sigma$. The functions $\phi$ and $\Phi$ denote
the density and distribution function of $N(0,1)$, and
$\overline\Phi=1-\Phi$.

Unless stated otherwise, asymptotic limits are taken as the effective
sample size $n\to\infty$, with $p$ is allowed to depend on $n$.  For positive sequences $a_n$ and $b_n$, the relations $a_n\ll b_n$ and $a_n=o(b_n)$ both mean $a_n/b_n\to0$. The notation $X_n=O_{\mathbb P}(a_n)$ means that $X_n/a_n$ is bounded in probability, while $X_n=o_{\mathbb P}(a_n)$ means that
$X_n/a_n\xrightarrow{\mathbb P}0$ and $X_n\xrightarrow{\mathbb P}X$ denotes
convergence in probability. The symbols $c,C>0$ denote generic
constants whose values may change from line to line unless their
dependence is stated explicitly.

\section{Moderate deviations for high-dimensional self-normalized sums}
\label{sec_self_normalized_sums}

We begin with self-normalized sums because they will be used for the H\'ajek
projections of the studentized U-statistics considered later. Throughout
the paper, $2<r\leq3$ denotes the available moment order, and
\begin{equation*}
    a_r=\frac12-\frac1r=\frac{r-2}{2r}.
\end{equation*}
Define
\begin{equation*}
    \Delta_{n,r}(x)
    =\frac{(1+x)^r}{n^{r/2-1}}
     +(1+x)n^{-a_r}+n^{-(r-2)/(r+4)}.
\end{equation*}
For $0\leq\rho_0<1$, let
\begin{equation*}
    \kappa_{\rho_0}=\frac{1-\rho_0}{2(1+\rho_0)},
    \qquad
    \eta_{p,\rho_0}(x)=p(1+x)\exp\{-\kappa_{\rho_0}x^2\}.
\end{equation*}
Let $X_1,\ldots,X_n$ be i.i.d. mean-zero random vectors in $\mathbb R^p$ in this section. Put
\begin{equation*}
    W_{n,j}=\sum_{i=1}^nX_{ij},
    \qquad
    V_{n,j}^2=\sum_{i=1}^nX_{ij}^2,
    \qquad
    L_{n,j}=\frac{W_{n,j}}{V_{n,j}},
\end{equation*}
and let $R=\operatorname{corr}(X_1)=(\rho_{jk})_{1\leq j,k\leq p}$. We first introduce Cram\'er type moderate deviations in non-asymptotic bounds under general correlation structure.

\begin{theorem}
\label{thm:exact_R_self_normalized_rare}
Assume that, for some $2<r\leq3$ and $\gamma_r<\infty$,
\begin{condition}{A.1}
\label{condition_a1}
    \max_{1\leq j\leq p}
    \frac{\mathbb E|X_{1j}|^r}{(\mathbb EX_{1j}^2)^{r/2}}
    \leq\gamma_r.
\end{condition}
and
\begin{condition}{A.2}
\label{condition_a2}
    \max_{1\leq j<k\leq p}|\rho_{jk}|\leq\rho_0<1.
\end{condition}
There exist constants $c,C>0$, depending only on $r$, $\gamma_r$, and $\rho_0$, such that, whenever $1\leq x\leq cn^{a_r}$ and $\Delta_{n,r}(x)+\eta_{p,\rho_0}(x)\leq c$,
\begin{equation}
\label{self_normalized_rare_one}
\Bigg|\frac{\mathbb P(\max_{1\leq j\leq p}L_{n,j}>x)}
{\mathbb P(\max_{1\leq j\leq p}Z_j^R>x)}-1 \Bigg|
\leq C\{\Delta_{n,r}(x)+\eta_{p,\rho_0}(x)\},
\end{equation}
and
\begin{equation}
\label{self_normalized_rare_abs}
\Bigg|\frac{\mathbb P(\max_{1\leq j\leq p}|L_{n,j}|>x)}
{\mathbb P(\max_{1\leq j\leq p}|Z_j^R|>x)}-1\Bigg|
\leq C\{\Delta_{n,r}(x)+\eta_{p,\rho_0}(x)\}.
\end{equation}
Consequently, both ratios converge to one, uniformly for \( 1\ll x\ll n^{a_r}\) and \(\kappa_{\rho_0}x^2-\log p-\log(1+x)\to\infty\).
\end{theorem}

Our theoretical results have two main differences with those in \cite{qiu2025self}. Firstly, Theorem~\ref{thm:exact_R_self_normalized_rare} retains the actual
correlation matrix $R$ in the Gaussian reference $Z^R$, instead of using $Z^I$ for approximation in the Theorem 2.2 of \cite{qiu2025self}. Secondly, compared with the assumptions about correlation structure in \cite{qiu2025self}, our assumption (A.2) is milder. Actually besides assuming the same (A.2), \cite{qiu2025self} also made some weak-dependence assumption. See their assumption (2.5) or (2.8)-(2.9). The proof is based on a non-asymptotic transfer principle from approximations for one-dimensional events to the corresponding approximation for $p$-dimensional maximum; see \suppLemma{A.5}. 

We now generalize the above Theorem to two-sample sums. For two independent samples $X_1,\ldots,X_{n_1}$ and $Y_1,\ldots,Y_{n_2}$ of mean-zero $p$-vectors, define
\begin{equation*}
    W_{\bar n,j}=\sum_{i=1}^{n_1}X_{ij}+\sum_{i=1}^{n_2}Y_{ij},
    \qquad
    V_{\bar n,j}^2=\sum_{i=1}^{n_1}X_{ij}^2+\sum_{i=1}^{n_2}Y_{ij}^2,
    \qquad
    L_{\bar n,j}=\frac{W_{\bar n,j}}{V_{\bar n,j}},
\end{equation*}
where $\bar n=(n_1,n_2)$ and $n=\min\{n_1,n_2\}$. Let
\(
    \widetilde R_{\bar n}=\operatorname{corr}\{n_1\operatorname{Cov}(X_1)+n_2\operatorname{Cov}(Y_1)\}
\).
\begin{theorem}
\label{thm:exact_R_two_sample_self_normalized_rare}
Assume, for some $2<r\leq3$ and $C_r<\infty$, that
\begin{condition}{A.3}
\label{condition_a3}
    \max_{1\leq j\leq p}\max\Biggl\{
    \frac{\mathbb E|X_{1j}|^r}{(\mathbb EX_{1j}^2)^{r/2}},
    \frac{\mathbb E|Y_{1j}|^r}{(\mathbb EY_{1j}^2)^{r/2}}
    \Biggr\}\leq C_r.
\end{condition}
Assume further that, uniformly in $\bar n$,
\begin{condition}{A.4}
\label{condition_a4}
    \max_{1\leq j<k\leq p}|\widetilde\rho_{\bar n,jk}|\leq\rho_0<1.
\end{condition}
Then, as $n \to \infty$,
\begin{align*}
    \frac{\mathbb P(\max_{1\leq j\leq p}L_{\bar n,j}>x)}
    {\mathbb P(\max_{1\leq j\leq p}Z_j^{\widetilde R_{\bar n}}>x)}
    \longrightarrow1, \qquad
    \frac{\mathbb P(\max_{1\leq j\leq p}|L_{\bar n,j}|>x)}
    {\mathbb P(\max_{1\leq j\leq p}|Z_j^{\widetilde R_{\bar n}}|>x)}
    \longrightarrow1,
\end{align*}
uniformly for \( 1\ll x\ll n^{a_r}\) and \(\kappa_{\rho_0}x^2-\log p-\log(1+x)\to\infty
\).
\end{theorem}

The convergence ranges of $p$ and $x$ are related in Theorems~\ref{thm:exact_R_self_normalized_rare} and \ref{thm:exact_R_two_sample_self_normalized_rare}. The following results give admissible ranges that no longer depend on the relation of $p$ and $x$. Define
\begin{equation}
\label{eq:stitched_dimension_exponent}
    \varkappa_*(r,\rho_0)
    =\frac{\kappa_{\rho_0}(r-2)}{r+1+2\kappa_{\rho_0}}.
\end{equation}

\begin{theorem}
\label{thm:stitched_exact_R_polynomial_p}
Assume Conditions~\textup{(A.1)}--\textup{(A.2)} and let
$0\leq\varkappa<\varkappa_*(r,\rho_0)$. Then, as $n \to \infty$,
\begin{align*}
    \frac{\mathbb P(\max_{1\leq j\leq p}L_{n,j}>x)}
    {\mathbb P(\max_{1\leq j\leq p}Z_j^R>x)}
    \longrightarrow1,\qquad 
    \frac{\mathbb P(\max_{1\leq j\leq p}|L_{n,j}|>x)}
    {\mathbb P(\max_{1\leq j\leq p}|Z_j^R|>x)}
    \longrightarrow1,
\end{align*}
uniformly for \(0\leq x\ll n^{a_r}\) and \(1\leq p\leq n^{\varkappa}\).
\end{theorem}

\begin{theorem}
\label{thm:stitched_exact_R_two_sample_polynomial_p}
Assume Conditions~\textup{(A.3)}--\textup{(A.4)}. Let $0\leq\varkappa<\varkappa_*(r,\rho_0)$. Then, as $n \to \infty$,
\begin{align*}
    \frac{\mathbb P(\max_{1\leq j\leq p}L_{\bar n,j}>x)}
    {\mathbb P(\max_{1\leq j\leq p}Z_j^{\widetilde R_{\bar n}}>x)}
    \longrightarrow1,\qquad
    \frac{\mathbb P(\max_{1\leq j\leq p}|L_{\bar n,j}|>x)}
    {\mathbb P(\max_{1\leq j\leq p}|Z_j^{\widetilde R_{\bar n}}|>x)}
    \longrightarrow1,
\end{align*}
uniformly for $0\leq x\ll n^{a_r}$ and $1\leq p\leq n^{\varkappa}$.
\end{theorem}

\begin{paperremark}
The dimensional ranges for $p$ in Theorems
\ref{thm:stitched_exact_R_polynomial_p} and
\ref{thm:stitched_exact_R_two_sample_polynomial_p} are independent of
$x$ and the results hold throughout $0\leq x\ll n^{a_r}$. Their proofs combine a Gaussian approximation for the central region with the control for rare-union event in the tail. Theorem~\ref{thm:exact_R_two_sample_self_normalized_rare} and \ref{thm:stitched_exact_R_two_sample_polynomial_p} not only provide the key probabilistic ingredient for Theorem~\ref{our_thm2_3}-\ref{our_thm2_4}, but also extend \cite{qiu2025self} from one-sample to two-sample self-normalized sums, making them of independent interest. 
\end{paperremark}
For the convergence range of $x$, the one-dimensional optimal rate is $x \in [0, o(n^{1/6})]$, as established in \cite{jing2003self} and \cite{chistyakov2004bounds}. When $r=3$, our results attain this optimal rate.

\section{Moderate deviations for high-dimensional one-sample U-statistics}
\label{sec_one_sample_u}

\subsection{Brief review of one-sample U-statistics}

Let $X_1, \ldots, X_n$ be i.i.d.\ $d$-dimensional random vectors, and let
\begin{equation*}
h=(h^{(1)},\ldots,h^{(p)})^\top:
(\mathbb R^d)^m\longrightarrow\mathbb R^p
\end{equation*}
be a $p$-dimensional symmetric kernel of order $m$. The corresponding one-sample U-statistic is
\begin{equation}
    U_n = \frac{1}{\binom{n}{m}} \sum_{1 \leq i_1 < \cdots < i_m \leq n} h(X_{i_1}, \ldots, X_{i_m}).
\end{equation}
Define $h_1^{(j)}(x)=\mathbb E\{h^{(j)}(X_1,\ldots,X_m)\mid X_1=x\}$,
and put $h_{1i}^{(j)}=h_1^{(j)}(X_i)$.  For each $j$, these variables
are i.i.d.\ across $i$.  Write
\begin{align*}
&\theta^{(j)}=\mathbb Eh^{(j)}(X_1,\ldots,X_m) =\mathbb Eh_1^{(j)}(X_1), \qquad \sigma^{(j)2}=\operatorname{Var}\{h_1^{(j)}(X_1)\},     \\
&\sigma_{h^{(j)}}^2=\operatorname{Var}\{h^{(j)}(X_1,\ldots,X_m)\}, \qquad v_r^{(j)}=\{\mathbb E|h_1^{(j)}(X_1)-\theta^{(j)}|^r\}^{1/r}.
\end{align*}
Motivated by a substantial literature \cite{arvesen1969jackknifing, wang2009relative, wang2000berry, helmers1985berry, DelaigleHallJin2011, vandemaele1985cramer, LaiShaoWang2011}, we study the studentized U-statistic
\begin{equation*}
T_n^{(j)} = \frac{\sqrt{n}(U_n^{(j)} - \theta^{(j)})}{m s_1^{(j)}},
\end{equation*}
where $s_1^{(j)2}$ is the leave-one-out jackknife estimator of
$\sigma^{(j)2}$:
\begin{align*}
    s_1^{(j)2}  = \frac{n-1}{(n-m)^2} \sum_{i=1}^n (q_i^{(j)} - U_n^{(j)})^2, 
\end{align*}
with
\begin{equation*}
 q_i^{(j)}=\binom{n-1}{m-1}^{-1}
 \sum_{\substack{1\leq l_1<\cdots<l_{m-1}\leq n\\
                   i\notin\{l_1,\ldots,l_{m-1}\}}}
 h^{(j)}(X_i,X_{l_1},\ldots,X_{l_{m-1}})
\end{equation*}
denoting the leave-one-out version of the kernel. The studentized statistic is preferred to the standardized version because $\sigma^{(j)}$ is typically unknown.

A common special case arises when the kernel is componentwise:
\begin{equation}
\label{special_form_h}
\begin{aligned}
        h(X_1, \ldots, X_m) &= (h^{(1)}(X_{11}, X_{21}, \ldots, X_{m1}), \ldots, h^{(p)}(X_{1p}, X_{2p}, \ldots, X_{mp}))^\top,
\end{aligned}
\end{equation}
meaning that the $j$th component depends only on the $j$th coordinates
of the observations.  The high-dimensional Wilcoxon statistic in
Section~\ref{sec_4} is an example.  Although our theorems apply to
general vector-valued kernels, this special form helps clarify key assumptions. Under \eqref{special_form_h}, the $j$-th component of the U-statistic can be written as 
\begin{equation*}
U_n^{(j)} = \frac{1}{\binom{n}{m}} \sum_{1 \leq i_1 < \cdots < i_m \leq n} h^{(j)}(X_{i_1j}, X_{i_2j}, \ldots, X_{i_mj}).
\end{equation*}

\subsection{Main results}
\label{sec_2_2}

Assume that there exist constants $B_r,B,b>0$ such that, for some $2<r\leq3$,
\begin{condition}{B.1}
\label{condition_b1}
    \max_{1\leq j\leq p}v_r^{(j)}\leq B_r,
    \qquad
    \min_{1\leq j\leq p}\sigma^{(j)}\geq b,
    \qquad
    \max_{1\leq j\leq p}\sigma_{h^{(j)}}\leq B.
\end{condition}
and that there exist constants $c\geq1$ and $\tau_0>0$ such that
\begin{condition}{B.2}
\label{condition_b2}
    \bigl\{h^{(j)}(x_1,\ldots,x_m)-\theta^{(j)}\bigr\}^2
    \leq c\Bigl\{\tau_0\sigma^{(j)2}
    +\sum_{i=1}^m\bigl[h_1^{(j)}(x_i)-\theta^{(j)}\bigr]^2\Bigr\}
\end{condition}
for all $j$. Write \(R_h=\operatorname{corr}\{h_1(X_1)\}=(\rho_{jk}^h)_{1\leq j,k\leq p}\). Assume further that
\begin{condition}{B.3}
\label{condition_b3}
    \max_{1\leq j<k\leq p}|\rho_{jk}^h|\leq\rho_0<1.
\end{condition}
Conditions (B.1) and (B.2) are taken from Theorem 3.1 of \cite{shao2016cramer}, where they serve as sufficient conditions for the one-dimensional case. As shown in \cite{shao2016cramer}, condition (B.2) is satisfied by most commonly used U-statistics, including the $t$-statistic, Kendall's $\tau$, and the one-sample Wilcoxon statistic. Condition (B.3) is in the same spirit as condition (A.2).

We now have the following Theorem.
\begin{theorem}
\label{our_thm2_1}
Assume Conditions~\textup{(B.1)}--\textup{(B.3)}. Then, as $n \to \infty$,
\begin{equation}
\label{one_sample_U_rare_one}
    \frac{\mathbb P(\max_{1\leq j\leq p}T_n^{(j)}>x)}
    {\mathbb P(\max_{1\leq j\leq p}Z_j^{R_h}>x)}\longrightarrow1,
\end{equation}
and
\begin{equation}
\label{one_sample_U_rare_abs}
    \frac{\mathbb P(\max_{1\leq j\leq p}|T_n^{(j)}|>x)}
    {\mathbb P(\max_{1\leq j\leq p}|Z_j^{R_h}|>x)}\longrightarrow1,
\end{equation}
uniformly for \(1\ll x\ll n^{a_r}\) and \(\kappa_{\rho_0}x^2-\log p -\log(1+x)\to\infty\).
\end{theorem}

\begin{theorem}
\label{our_thm2_1_stitched}
Assume Conditions~\textup{(B.1)}--\textup{(B.3)} and let
$0\leq\varkappa<\varkappa_*(r,\rho_0)$. Then, as $n \to \infty$,
\begin{align*}
    \frac{\mathbb P(\max_{1\leq j\leq p}T_n^{(j)}>x)}
    {\mathbb P(\max_{1\leq j\leq p}Z_j^{R_h}>x)}
    \longrightarrow 1 ,
\end{align*}
and
\begin{align*}
    \frac{\mathbb P(\max_{1\leq j\leq p}|T_n^{(j)}|>x)}
    {\mathbb P(\max_{1\leq j\leq p}|Z_j^{R_h}|>x)}
    &\longrightarrow 1 ,
\end{align*}
uniformly for \( 0\leq x\ll n^{a_r} \) and \(1\leq p\leq n^{\varkappa}\).
\end{theorem}

    
    Theorems~\ref{our_thm2_1} and \ref{our_thm2_1_stitched} extend the univariate result in Theorem 3.1 of \cite{shao2016cramer} to high-dimensional settings, explicitly accounting for dependence among components. When the components are uncorrelated, our result further attains the best possible convergence range.  

\begin{theorem}
\label{our_thm2_2}
Assume Conditions~\textup{(B.1)}--\textup{(B.2)} and suppose that
\begin{equation*}
    \operatorname{corr}\{h_1(X_1)\}=I_p.
\end{equation*}
Then, as $n\to\infty$,
\begin{equation*}
    \frac{\mathbb P(\max_{1\leq j\leq p}T_n^{(j)}>x)}
    {\mathbb P(\max_{1\leq j\leq p}Z_j^I>x)}\longrightarrow1
\end{equation*}
and
\begin{equation*}
    \frac{\mathbb P(\max_{1\leq j\leq p}|T_n^{(j)}|>x)}
    {\mathbb P(\max_{1\leq j\leq p}|Z_j^I|>x)}\longrightarrow1,
\end{equation*}
uniformly for $0\leq x\ll n^{a_r}$ and $p\geq1$.
\end{theorem}

The convergence range is uniform over all $p\geq 1$, and thus the result remains valid in arbitrarily high-dimensional settings. From Theorem~\ref{our_thm2_2}, we obtain
\begin{equation}
    \bigg| \mathbb{P}\Big(\max_{1 \leq j \leq p} T_n^{(j)} > x\Big) - \mathbb{P}\Big(\max_{1 \leq j \leq p} Z_j^I > x\Big) \bigg| \ll p x^{-1} e^{-\frac{x^2}{2}} \ll \Big\{ \frac{( \log p )^5}{n} \Big\}^{1/4}
    \nonumber
\end{equation}
for $x \geq (2 \log p + \frac{1}{2} \log n)^{1/2}$. This shows that the Cram\'er type result recovers a Berry-Esseen type Gaussian approximation bound of the same form as in \cite{CHENG2022} for $x \geq (2 \log p + \frac{1}{3} \log n)^{1/2}$, although \cite{CHENG2022} requires sub-Gaussian tails and focuses on the case $m=2$. In contrast, our results only require finite moment conditions. 

One difficulty in proving Theorem~\ref{our_thm2_1}-\ref{our_thm2_2} arises from the fact that the terms $h(X_{i_1}, \ldots, X_{i_m})$ in the definition of the U-statistic are generally not mutually independent, and their dependence structure typically does not satisfy the $\alpha$-mixing condition. Consequently, the results in \cite{chen2016self} cannot be directly applied to our setting.

\section{Moderate deviations for high-dimensional two-sample U-statistics}
\label{sec_two_sample_u}

Motivated by \cite{chen2010two, chen2010tests} and a series of studies on the applications of two-sample statistics \cite{charness2009incentives, TonyCai2013, chung2016asymptotically, okeh2009statistical}, we now extend the theory of one-sample U-statistics to two-sample U-statistics. We begin with a brief review of two-sample U-statistics in this section. In two-sample case, we set $n=\min\{n_1,n_2\}$,
$\bar n=(n_1,n_2)$, and $x_{1:s}=(x_1,\ldots,x_s)$.

\subsection{Brief review of two-sample U-statistics}

Let $X_i = (X_{i1}, \ldots, X_{id})^\top$ for $i = 1, \ldots, n_1$, and $Y_i = (Y_{i1}, \ldots, Y_{id})^\top$ for $i = 1, \ldots, n_2$ be i.i.d. $\mathbb{R}^d$-valued random vectors drawn from two distinct distributions, independent of each other. The $p$-dimensional two-sample kernel function is defined as
\begin{align*}
  h(x_1, \ldots, x_{s_1}; y_1, \ldots, y_{s_2}) = \big( h^{(1)}(x_{1:s_1}; y_{1:s_2}), \ldots, h^{(p)}(x_{1:s_1}; y_{1:s_2}) \big)^\top : (\mathbb{R}^{d})^{s_1} \times (\mathbb{R}^{d})^{s_2} \to \mathbb{R}^p.
\end{align*}
The two-sample U-statistic is then given by
\begin{equation*}
    U_{\bar n}
    =\binom{n_1}{s_1}^{-1}\binom{n_2}{s_2}^{-1}
    \sum_{\substack{1\leq i_1<\cdots<i_{s_1}\leq n_1\\
                      1\leq k_1<\cdots<k_{s_2}\leq n_2}}
    h(X_{i_1},\ldots,X_{i_{s_1}};Y_{k_1},\ldots,Y_{k_{s_2}}).
\end{equation*}
Let $h_1^{(j)}(x)$ and $h_2^{(j)}(y)$ be the H\'ajek projections:
\begin{equation*}
h_1^{(j)}(x) = \mathbb{E}\bigl[h^{(j)}(X_1, \ldots, X_{s_1};
Y_1, \ldots, Y_{s_2}) \bigm| X_1 = x\bigr],
\end{equation*}
\begin{equation*}
h_2^{(j)}(y) = \mathbb{E}\bigl[h^{(j)}(X_1, \ldots, X_{s_1};
Y_1, \ldots, Y_{s_2}) \bigm| Y_1 = y\bigr].
\end{equation*}
Write $h_{1i}^{(j)}=h_1^{(j)}(X_i)$ and
$h_{2i}^{(j)}=h_2^{(j)}(Y_i)$. For the Berry-Esseen bound of standardized U-statistics, see \cite{borovskikh1983asymptotics, helmersJanssen1982multivariate, chen2007normal}. Following \cite{chang2016cramer} and similarly to the one-sample case, we consider the studentized two-sample U-statistics
\begin{equation*}
T_{\bar{n}}^{(j)} = \frac{U_{\bar{n}}^{(j)} - \theta^{(j)}}{\hat{\sigma}^{(j)}_{\bar{n}}},
\end{equation*}
where $\theta^{(j)} = \mathbb{E}[ h^{(j)}( X_1, \ldots, X_{s_1}; Y_1, \ldots, Y_{s_2} )]$ and 
\begin{align*}
\hat{\sigma}^{(j)2}_{\bar{n}} &= \frac{s_1^2}{n_1} \hat{\sigma}^{(j)2}_1 + \frac{s_2^2}{n_2} \hat{\sigma}^{(j)2}_2, \\
\hat{\sigma}^{(j)2}_1 &= \frac{1}{n_1 - 1} \sum_{i=1}^{n_1} ( q_i^{(j)} - \frac{1}{n_1} \sum_{m=1}^{n_1} q_m^{(j)} )^2, \\
\hat{\sigma}^{(j)2}_2 &= \frac{1}{n_2 - 1} \sum_{i=1}^{n_2} ( p_i^{(j)} - \frac{1}{n_2} \sum_{m=1}^{n_2} p_m^{(j)} )^2,
\end{align*}
where
\begin{align*}
q_i^{(j)}
&=\frac{1}{\binom{n_1-1}{s_1-1}\binom{n_2}{s_2}}
  \sum_{\substack{1\leq i_2<\cdots<i_{s_1}\leq n_1\\
                    i\notin\{i_2,\ldots,i_{s_1}\}}}
  \sum_{1\leq k_1<\cdots<k_{s_2}\leq n_2}
  h^{(j)}(X_i,X_{i_2},\ldots,X_{i_{s_1}};
          Y_{k_1},\ldots,Y_{k_{s_2}}),\\
p_i^{(j)}
&=\frac{1}{\binom{n_1}{s_1}\binom{n_2-1}{s_2-1}}
  \sum_{1\leq i_1<\cdots<i_{s_1}\leq n_1}
  \sum_{\substack{1\leq k_2<\cdots<k_{s_2}\leq n_2\\
                    i\notin\{k_2,\ldots,k_{s_2}\}}}
  h^{(j)}(X_{i_1},\ldots,X_{i_{s_1}};
          Y_i,Y_{k_2},\ldots,Y_{k_{s_2}}),
\end{align*}
which means that $\widehat\sigma_1^{(j)2}$ and
$\widehat\sigma_2^{(j)2}$ are leave-one-out jackknife estimators of \( \sigma_1^{(j)2}=\operatorname{Var}\{h_1^{(j)}(X_1)\}\) and \( \sigma_2^{(j)2}=\operatorname{Var}\{h_2^{(j)}(Y_1)\}\). For later use, we set
\begin{align*}
 &\sigma^{(j)2}=\sigma_1^{(j)2}+\sigma_2^{(j)2}, \quad\sigma_{h^{(j)}}^2
 =\operatorname{Var}\{h^{(j)}(X_1,\ldots,X_{s_1};
                              Y_1,\ldots,Y_{s_2})\},\\
 &v_{1r}^{(j)}=\{\mathbb E|h_1^{(j)}(X_1)-\theta^{(j)}|^r\}^{1/r}, \quad
 v_{2r}^{(j)}=\{\mathbb E|h_2^{(j)}(Y_1)-\theta^{(j)}|^r\}^{1/r}.\\
\end{align*}
\subsection{Main results}
\label{sec_2_4}

We now present the moderate deviation result for high-dimensional two-sample U-statistics. Assume that, for some $2<r\leq3$, there exist constants $B_r,B,b>0$ such that
\begin{condition}{C.1}
\label{condition_c1}
\begin{aligned}
    &\max_{1\leq j\leq p}\max_{\ell=1,2}v_{\ell r}^{(j)}\leq B_r,
    \qquad
    \min_{1\leq j\leq p}\min_{\ell=1,2}\sigma_\ell^{(j)}\geq b, \qquad \max_{1\leq j\leq p}\sigma_{h^{(j)}}\leq B,
\end{aligned}
\end{condition}
and there exist constants $c\geq1$ and $\tau_0>0$ such that
\begin{condition}{C.2}
\label{condition_c2}
\begin{aligned}
    &\bigl\{h^{(j)}(x_{1:s_1};y_{1:s_2})-\theta^{(j)}\bigr\}^2 \leq c\Bigl\{\tau_0\sigma^{(j)2}
    +\sum_{i=1}^{s_1}\bigl[h_1^{(j)}(x_i)-\theta^{(j)}\bigr]^2
    +\sum_{i=1}^{s_2}\bigl[h_2^{(j)}(y_i)-\theta^{(j)}\bigr]^2\Bigr\}.
\end{aligned}
\end{condition}
Define the covariance matrix of the two-sample H\'ajek projection by
\begin{equation*}
    \Sigma_{\bar n}=\frac{s_1^2}{n_1}\operatorname{Cov}\{h_1(X_1)\}
    +\frac{s_2^2}{n_2}\operatorname{Cov}\{h_2(Y_1)\},
    \qquad
    R_{\bar n}=\operatorname{corr}(\Sigma_{\bar n})=(\rho_{\bar{n},jk})_{p \times p}.
\end{equation*}
Assume further that, uniformly in $\bar n$,
\begin{condition}{C.3}
\label{condition_c3}
    \max_{1\leq j<k\leq p}|\rho_{\bar n,jk}|\leq\rho_0<1.
\end{condition}
Conditions (C.1) and (C.2) are derived from Theorem 2.2 in \cite{chang2016cramer} and are required even for the one-dimensional result. Most commonly used two-sample U-statistics kernel functions, including the two-sample $t$-statistic, the Lehmann statistic and the Mann–Whitney test statistic, satisfy Condition (C.2). A sufficient condition for Condition (C.3) is \(
    \max_{\ell=1,2}\max_{1\leq j<k\leq p}
    \big|\operatorname{Corr}\{h_\ell^{(j)},h_\ell^{(k)}\}\big|\leq\rho_0\).

We have the following results.
\begin{theorem}
\label{our_thm2_3}
Assume Conditions~\textup{(C.1)}--\textup{(C.3)}. Then, as
$n=\min\{n_1,n_2\}\to\infty$,
\begin{equation}
\label{two_sample_U_rare_one}
    \frac{\mathbb P(\max_{1\leq j\leq p}T_{\bar n}^{(j)}>x)}
    {\mathbb P(\max_{1\leq j\leq p}Z_j^{R_{\bar n}}>x)}\longrightarrow1,
\end{equation}
and
\begin{equation}
\label{two_sample_U_rare_abs}
    \frac{\mathbb P(\max_{1\leq j\leq p}|T_{\bar n}^{(j)}|>x)}
    {\mathbb P(\max_{1\leq j\leq p}|Z_j^{R_{\bar n}}|>x)}\longrightarrow1,
\end{equation}
uniformly for \(1\ll x\ll n^{a_r}\) and \(\kappa_{\rho_0}x^2-\log p-\log(1+x)\to \infty\).
\end{theorem}

\begin{theorem}
\label{our_thm2_3_stitched}
Assume Conditions~\textup{(C.1)}--\textup{(C.3)} and let
$0\leq\varkappa<\varkappa_*(r,\rho_0)$. Then, as
$n=\min\{n_1,n_2\}\to\infty$,
\begin{align*}
    \frac{\mathbb P(\max_{1\leq j\leq p}T_{\bar n}^{(j)}>x)}
    {\mathbb P(\max_{1\leq j\leq p}Z_j^{R_{\bar n}}>x)}
    &\longrightarrow 1 ,
\end{align*}
and
\begin{align*}
    \frac{\mathbb P(\max_{1\leq j\leq p}|T_{\bar n}^{(j)}|>x)}
    {\mathbb P(\max_{1\leq j\leq p}|Z_j^{R_{\bar n}}|>x)}
    &\longrightarrow 1 ,
\end{align*}
uniformly for \(0\leq x\ll n^{a_r}\) and \(1\leq p\leq n^{\varkappa}\).
\end{theorem}

Theorem~\ref{our_thm2_3} and \ref{our_thm2_3_stitched} represent non-trivial high-dimensional extension of Theorem 2.1 in \cite{chang2016cramer}. It is important to note that results concerning Gaussian approximation for high-dimensional two-sample U-statistics are scarce.

When the components of the U-statistic are uncorrelated, we can mimic the proof of Theorem~\ref{our_thm2_2} to further improve the convergence rate, reaching the best possible result.

\begin{theorem}
\label{our_thm2_4}
Assume Conditions~\textup{(C.1)}--\textup{(C.2)} and suppose that
$R_{\bar n}=I_p$. Then, as $n=\min\{n_1,n_2\}\to\infty$,
\begin{equation*}
    \frac{\mathbb P(\max_{1\leq j\leq p}T_{\bar n}^{(j)}>x)}
    {\mathbb P(\max_{1\leq j\leq p}Z_j^I>x)}\longrightarrow1
\end{equation*}
and
\begin{equation*}
    \frac{\mathbb P(\max_{1\leq j\leq p}|T_{\bar n}^{(j)}|>x)}
    {\mathbb P(\max_{1\leq j\leq p}|Z_j^I|>x)}\longrightarrow1,
\end{equation*}
uniformly for $0\leq x\ll n^{a_r}$ and $p\geq1$.
\end{theorem}

\section{Optimal dimension range under more general correlation structure}
\label{sec_all_p_upgrades}

Theorem~\ref{our_thm2_2} and \ref{our_thm2_4} reach the optimal dimension range $p \geq 1$ when the H\'ajek projections are uncorrelated across components. We now give two sets of additional dependence conditions under which the exact-$R$ approximation holds uniformly over all dimensions and $0 \leq x \ll n^{a_r}$.

\medskip
\noindent\textbf{Condition (D).}
Correlation matrix $R$ satisfies Condition~\textup{(D)} if there exists constants $\rho_0<1$, $A_1,A_2<\infty$, and $1\leq c_0<2/(1+\rho_0)$ such that
\begin{condition}{D.1}
\label{condition_d1}
    \max_{1\leq j<k\leq p}|\rho_{jk}|\leq\rho_0,
    \qquad
    \sum_{1\leq j<k\leq p}|\rho_{jk}|\leq A_1p^{c_0},
    \qquad
    \max_{1\leq j\leq p}\sum_{k=1}^p\rho_{jk}^2\leq A_2,
\end{condition}
and for every fixed $k\geq1$, there exists constants $\lambda_{0,k},\omega_{0,k}>0$ such that, for every $k$-element index set $J$ and every diagonal sign matrix $D=\operatorname{diag}(\varepsilon_1,\ldots,\varepsilon_k)$ with $\varepsilon_\ell\in\{-1,1\}$,
\begin{condition}{D.2}
\label{condition_d2}
    \lambda_{\min}\bigl\{DR(J)D\bigr\}\geq\lambda_{0,k},
    \qquad
    \bigl\{DR(J)D\bigr\}^{-1}1_k\geq\omega_{0,k}1_k.
\end{condition}
Condition~\textup{(D)} combines the weak-dependence and local-geometry
assumptions used by Qiu et al. \cite{qiu2025self}.  Here these assumptions
are used to retain the exact Gaussian correlation matrix instead of
replacing it by $I_p$.  

\begin{theorem}
\label{our_thm_allp_Q_one}
Assume Conditions~\textup{(B.1)}--\textup{(B.2)} and suppose that $R_h$ satisfies Condition~\textup{(D)}. Then, as $n\to\infty$,
\begin{equation*}
    \frac{\mathbb P(\max_{1\leq j\leq p}T_n^{(j)}>x)}
    {\mathbb P(\max_{1\leq j\leq p}Z_j^{R_h}>x)}\longrightarrow1,
    \qquad
    \frac{\mathbb P(\max_{1\leq j\leq p}|T_n^{(j)}|>x)}
    {\mathbb P(\max_{1\leq j\leq p}|Z_j^{R_h}|>x)}\longrightarrow1,
\end{equation*}
uniformly for $0\leq x\ll n^{a_r}$ and $p\geq1$.
\end{theorem}

\begin{theorem}
\label{our_thm_allp_Q_two}
Assume Conditions~\textup{(C.1)}--\textup{(C.2)} and suppose that $R_{\bar n}$ satisfies Condition~\textup{(D)} uniformly in $\bar n$. Then, as $n=\min\{n_1,n_2\}\to\infty$,
\begin{equation*}
    \frac{\mathbb P(\max_{1\leq j\leq p}T_{\bar n}^{(j)}>x)}
    {\mathbb P(\max_{1\leq j\leq p}Z_j^{R_{\bar n}}>x)}\longrightarrow1,
    \qquad
    \frac{\mathbb P(\max_{1\leq j\leq p}|T_{\bar n}^{(j)}|>x)}
    {\mathbb P(\max_{1\leq j\leq p}|Z_j^{R_{\bar n}}|>x)}\longrightarrow1,
\end{equation*}
uniformly for $0\leq x\ll n^{a_r}$ and $p\geq1$.
\end{theorem}

\medskip
\noindent\textbf{Condition (E).}
For each $p$, assume that there is a partition
$\{1,\ldots,p\}=\mathcal I_1\cup\cdots\cup\mathcal I_{M_p}$ such that
$|\mathcal I_b|\leq b_0$ for a fixed integer $b_0$, and the relevant
correlation matrix $R$ is block diagonal with respect to this partition.
For every nonempty $J\subseteq \mathcal{I}_b$ and every diagonal sign
matrix $D=\operatorname{diag}(\varepsilon_1,\ldots,\varepsilon_{|J|})$ with $\varepsilon_\ell\in\{-1,1\}$, assume that
\begin{condition}{E.1}
\label{condition_e1}
    \lambda_{\min}\bigl\{DR(J)D\bigr\}\geq\lambda_0,
    \qquad
    \bigl\{DR(J)D\bigr\}^{-1}1_{|J|}\geq\omega_0 1_{|J|},
\end{condition}
where $b_0$, $\lambda_0$, and $\omega_0$ do not depend on $p$ or on the block. In addition, assume
\begin{equation*}
    \max_{1\leq j\ne k\leq p}|\rho_{jk}|\leq\rho_0<1.
\end{equation*}
Condition~\textup{(E)} gives a different
sufficient structure: correlations may be dense within blocks of uniformly
bounded size, subject to the stated separation and local-geometry bounds,
while distinct blocks are uncorrelated at the H\'ajek projection level.

\begin{theorem}
\label{our_thm_allp_B_one}
Assume Conditions~\textup{(B.1)}--\textup{(B.2)} and suppose that $R_h$ satisfies Condition~\textup{(E)}. Then, as $n\to\infty$,
\begin{equation*}
    \frac{\mathbb P(\max_{1\leq j\leq p}T_n^{(j)}>x)}
    {\mathbb P(\max_{1\leq j\leq p}Z_j^{R_h}>x)}\longrightarrow1,
    \qquad
    \frac{\mathbb P(\max_{1\leq j\leq p}|T_n^{(j)}|>x)}
    {\mathbb P(\max_{1\leq j\leq p}|Z_j^{R_h}|>x)}\longrightarrow1,
\end{equation*}
uniformly for $0\leq x\ll n^{a_r}$ and $p\geq1$.
\end{theorem}

\begin{theorem}
\label{our_thm_allp_B_two}
Assume Conditions~\textup{(C.1)}--\textup{(C.2)} and suppose that $R_{\bar n}$ satisfies Condition~\textup{(E)} with common constants uniformly in $\bar n$. Then, as $n=\min\{n_1,n_2\}\to\infty$,
\begin{equation*}
    \frac{\mathbb P(\max_{1\leq j\leq p}T_{\bar n}^{(j)}>x)}
    {\mathbb P(\max_{1\leq j\leq p}Z_j^{R_{\bar n}}>x)}\longrightarrow1,
    \qquad
    \frac{\mathbb P(\max_{1\leq j\leq p}|T_{\bar n}^{(j)}|>x)}
    {\mathbb P(\max_{1\leq j\leq p}|Z_j^{R_{\bar n}}|>x)}\longrightarrow1,
\end{equation*}
uniformly for $0\leq x\ll n^{a_r}$ and $p\geq1$.
\end{theorem}



\section{Application to Wilcoxon statistics}
\label{sec_4}
In this section, we apply the established theoretical results to high-dimensional one-sample and two-sample Wilcoxon tests. We consider max-type tests and simultaneous confidence intervals for rank parameters. For a covariance matrix $\Sigma$, let
\begin{equation}
\label{eq:Gaussian_exact_critical_value}
 c_\alpha(\Sigma)=\inf\bigl\{t\geq0:
 \mathbb P\bigl(\lVert Z^\Sigma\rVert_\infty\leq t\bigr)\geq1-\alpha\bigr\}.
\end{equation}

For the one-sample signed-rank problem, let
$h^{(j)}(x,y)=1\{x_j+y_j\leq0\}$ and define
\begin{equation}
\label{eq:one_sample_Wilcoxon_definition}
 U_n^{(j)}={n\choose2}^{-1}\sum_{1\leq i<k\leq n}
 h^{(j)}(X_i,X_k),
 \qquad
 \theta_j=\mathbb P(X_{1j}+X_{2j}\leq0).
\end{equation}
Let $T_{W,n}^{(j)}=\sqrt n(U_n^{(j)}-\theta_j)/(2s_{1j})$, with the
jackknife estimator defined in Section~\ref{sec_one_sample_u}. Its
H\'ajek projection is $g_j(X_1)=\mathbb P(X_{2j}\leq-X_{1j}\mid X_1)-\theta_j$. Write
$R_W=\operatorname{corr}\{g(X_1)\}$.


For the two-sample Mann--Whitney (Wilcoxon) statistic, put
\begin{equation}
    \label{eq:MW_definition}
 U_{MW,\bar n}^{(j)}=\frac1{n_1n_2}\sum_{i=1}^{n_1}\sum_{k=1}^{n_2}
   1\{X_{ij}\leq Y_{kj}\}, \quad \theta_j=\mathbb P(X_{1j}\leq Y_{1j}),
\end{equation}
and
\begin{equation}
    \label{eq:MW_studentized_definition}
     T_{MW,\bar n}^{(j)}
 =\frac{U_{MW,\bar n}^{(j)}-\theta_j}
         {\widehat\sigma_{MW,\bar n,j}}.
\end{equation}
Here $\widehat\sigma_{MW,\bar n,j}$ is the two-sample jackknife estimator in Section~\ref{sec_two_sample_u}. With
\begin{align*}
 g_{1j}(X_1)=\mathbb P(X_{1j}\leq Y_{1j}\mid X_1)-\theta_j,\quad
 g_{2j}(Y_1)=\mathbb P(X_{1j}\leq Y_{1j}\mid Y_1)-\theta_j, \quad 1 \leq j \leq p.
\end{align*}
Let $R_{MW,\bar n}$ be the correlation matrix of
$\operatorname{Cov}\{g_1(X_1)\}/n_1+
\operatorname{Cov}\{g_2(Y_1)\}/n_2$. We estimate both correlation matrices by jackknife covariance estimators. In the one-sample problem, let
\begin{equation}
\label{eq:rank_one_sample_plugin}
 \widehat g_{ij}
 =\frac1{n-1}\sum_{k\ne i}h^{(j)}(X_i,X_k)-U_n^{(j)},
 \qquad
 \widehat\Gamma_W
 =\frac{n-1}{(n-2)^2}\sum_{i=1}^n
   \widehat g_i\widehat g_i^\top,
\end{equation}
and set $\widehat R_W=\operatorname{corr}(\widehat\Gamma_W)$. In the two-sample problem, define
\begin{align}
 \widehat g_{1i,j}
 &=\frac1{n_2}\sum_{k=1}^{n_2}h^{(j)}(X_i,Y_k)
   -U_{MW,\bar n}^{(j)},
 &1\leq i&\leq n_1, \label{eq:rank_MW_g1}\\
 \widehat g_{2k,j}
 &=\frac1{n_1}\sum_{i=1}^{n_1}h^{(j)}(X_i,Y_k)
   -U_{MW,\bar n}^{(j)},
 &1\leq k&\leq n_2, \label{eq:rank_MW_g2}
\end{align}
and put
\begin{equation}
\label{eq:rank_MW_plugin}
 \widehat\Gamma_\ell
 =\frac1{n_\ell-1}\sum_{i=1}^{n_\ell}
   \widehat g_{\ell i}\widehat g_{\ell i}^\top,
 \qquad
 \widehat R_{MW,\bar n}
 =\operatorname{corr}\Biggl(
   \frac{\widehat\Gamma_1}{n_1}
  +\frac{\widehat\Gamma_2}{n_2}\Biggr).
\end{equation}

\begin{proposition}
\label{prop:wilcoxon_calibration}
For the one-sample statistic, we assume $\min_j\{\operatorname{Var}(g_j(X_1))\}^{1/2}\geq b $ for some $b > 0$; for the two-sample
statistic, we assume the corresponding lower bound separately on $g_1$ and $g_2$.
Suppose, respectively, that $R_W$ or $R_{MW,\bar n}$ satisfies either
\begin{enumerate}
\item Condition (B.3) for $R_W$ or Condition (C.3) for $R_{MW,\bar n}$, and
$p\leq n^\varkappa$ for some
$0\leq\varkappa<\varkappa_*(3,\rho_0)$; 
\item Condition~\textup{(D)} or Condition~\textup{(E)}, together with
$\log(2p)=o(n^{1/5})$.
\end{enumerate}
For a specified null vector $\theta_0$, reject the one-sample null when
\begin{equation}
\label{eq:rank_one_sample_test}
 \max_{j\leq p}
 \Biggl|\frac{\sqrt n\{U_n^{(j)}-\theta_{0j}\}}{2s_{1j}}\Biggr|
 >c_\alpha(\widehat R_W),
\end{equation}
and reject the two-sample null when
\begin{equation}
\label{eq:rank_MW_test}
 \max_{j\leq p}
 \Biggl|\frac{U_{MW,\bar n}^{(j)}-\theta_{0j}}
 {\widehat\sigma_{MW,\bar n,j}}\Biggr|
 >c_\alpha(\widehat R_{MW,\bar n}).
\end{equation}
Both tests have asymptotic level $\alpha$. The corresponding
coordinatewise intervals
\begin{equation}
\label{eq:rank_simultaneous_intervals}
 U_n^{(j)}\ \pm\ \frac{2s_{1j}}{\sqrt n}c_\alpha(\widehat R_W),
 \qquad
 U_{MW,\bar n}^{(j)}\ \pm\
 \widehat\sigma_{MW,\bar n,j}c_\alpha(\widehat R_{MW,\bar n}),
 \qquad 1\leq j\leq p,
\end{equation}
are asymptotic simultaneous confidence intervals of level 1 - $\alpha$ for their respective vectors of probabilistic indices.
\end{proposition}

If the marginal distribution of $X_{1j}$ is continuous and symmetric
about zero, then the one-sample null value is $\theta_j=1/2$.  If
$X_{1j}$ and $Y_{1j}$ have the same continuous marginal distribution,
the Mann--Whitney null value is also $1/2$.  The latter is a null
hypothesis about coordinatewise probabilistic indices, not equality of
the full multivariate distributions without further assumptions.
Proposition~\ref{prop:wilcoxon_calibration} uses the joint
high-dimensional approximation and therefore retains the dependence among
rank statistics, unlike a coordinatewise union-bound argument.

\section{Conclusion}
\label{conclusion}
In this paper, we develop Cramér-type moderate deviation theorems for high-dimensional one-sample and two-sample self-normalized U-statistics under finite moment assumptions within a unified framework. To overcome the difficulties induced by the intrinsic nonlinearity of U-statistics, we exploit the Hoeffding decomposition and investigate concentration bounds for the canonical remainder terms. As a by-product, we establish several Cramér-type moderate deviation theorems for one-sample and two-sample self-normalized sums, including a non-asymptotic bound, thereby extending the recently proposed ratio-type Gaussian approximation results for high-dimensional self-normalized sums to general correlation structure, and to the two-sample setting. We further outline application of the proposed theory to Wilcoxon statistics. In summary, the theoretical results developed in this work can be applied to many commonly used U-statistics. Our results only require that the third-order moments be uniformly bounded, making them suitable for heavy-tailed data without requiring sub-Gaussian or sub-exponential conditions. 


\section*{Acknowledgements}
Xu Guo is the corresponding author.

\bibliographystyle{plain}
\bibliography{ref}

\clearpage
\appendix
\section*{Appendices}
\noindent\textbf{Notation.}
All statistic-specific notations and conditions retain their meanings
from the article unless they are redefined below. For $v=(v_1,\ldots,v_d)^\top\in\mathbb R^d$, write $\lVert v\rVert=\lVert v\rVert_2
=(\sum_{j=1}^d v_j^2)^{1/2}$, $\lVert v\rVert_1=\sum_{j=1}^d|v_j|$, and
$\lVert v\rVert_\infty=\max_{j\leq d}|v_j|$. For a matrix
$A=(A_{jk})$, define
$\lVert A\rVert_{\mathrm{op}}
=\sup_{\lVert v\rVert=1}\lVert Av\rVert$ and
$\lVert A\rVert_{\max}=\max_{j,k}|A_{jk}|$. $\lVert A\rVert_{\mathrm{op}}$ is the Euclidean operator, or spectral norm; when $A$ is symmetric, it equals the largest absolute eigenvalue of $A$. We write $\lambda_{\min}(A)$ and $\det(A)$ for the
smallest eigenvalue and determinant of matrix $A$, respectively. If $A$ is positive
definite, $A^{1/2}$ denotes its symmetric positive square root. For an index set $J=\{j_1,\ldots,j_k\}$ ($j_1<\cdots<j_k$), $A(J)$ denotes the principal submatrix indexed by $J$, and $A(j,k)=A(\{j,k\})$. For $\varepsilon=(\varepsilon_1,\ldots,\varepsilon_k)^\top \in\{-1,1\}^k$, put
$D_\varepsilon=\operatorname{diag}
(\varepsilon_1,\ldots,\varepsilon_k)$ and
$A_{J,\varepsilon}=D_\varepsilon A(J)D_\varepsilon$. The function $\phi_d$ is the density of $N(0,I_d)$ and $\Phi_d(B)=\mathbb P(Z^{I_d}\in B)$ for a Borel set $B$.
We write $\phi=\phi_1$, $\Phi(x)=\mathbb P(Z^{I_1}\leq x)$, and
$\overline\Phi=1-\Phi$.  A subscript on $\mathbb P$, $\mathbb E$,
$\operatorname{Var}$, or $\operatorname{Cov}$ indicates the governing
probability law.  For an event $E$, $\mathbb E(Y;E)=\mathbb E\{Y\mathbf 1(E)\}$ denotes a truncated expectation.  For a vector $v$ and a real number $q$,
$v^{\circ q}=(v_1^q,\ldots,v_d^q)^\top$ whenever these powers are
defined.

For scalars $a,b$, write $a_+=\max(a,0)$ and
$a\vee b=\max(a,b)$; $\lfloor a\rfloor$ and $\lceil a\rceil$ denote
the floor and ceiling.  For a set $B$, $B^c$ and $\partial B$ denote
its complement and boundary.  For $\epsilon>0$, let
$\operatorname{dist}(x,B)=\inf_{y\in B}\lVert x-y\rVert$,
$B_\epsilon=\{x:\operatorname{dist}(x,B)<\epsilon\}$, and
$B_{-\epsilon}=\{x\in B:
\operatorname{dist}(x,B^c)>\epsilon\}$.
In characteristic-function calculations, $\widehat f(t)=\int_{\mathbb R^d}e^{it^\top x}f(x)\,dx$ denotes the Fourier transform. We use $a_n\asymp b_n$ for $0<\liminf_n a_n/b_n\leq\limsup_n a_n/b_n<\infty$. A subscript on an $O(\cdot)$ term indicates the parameters on which its implicit constant
may depend. Expressions such as $O(a_n)1_d$ and
$O(a_n)1_d1_d^\top$ denote, respectively, a vector with
$\ell_\infty$-norm $O(a_n)$ and a matrix with entrywise maximum norm
$O(a_n)$. Throughout the appendices, $C,c,C_1,c_1,\ldots$ denote positive constants whose values may change from line to line. Constants indexed by a fixed integer $k$ may depend on $k$, but never on $n$, $p$.

\section{Auxiliary lemmas}
\label{app_preliminary}

\subsection{Gaussian tail and rare-union event}

\begin{lemma}[Mills bounds]
\label{lem:Mills_bounds_exact_R}
There are absolute constants $0<c<C<\infty$ such that, for every $x\geq0$,
\begin{equation}
\label{eq:Mills_bounds_exact_R}
    \frac{c}{1+x}e^{-x^2/2}
    \leq\overline\Phi(x)
    \leq\frac{C}{1+x}e^{-x^2/2}.
\end{equation}
\end{lemma}

\begin{proof}
For $x\geq1$, integration by parts gives
\begin{equation*}
 \frac{x}{1+x^2}\phi(x)\leq\overline\Phi(x)\leq\frac{\phi(x)}x.
\end{equation*}
After changing the constants, the same inequalities hold on $[0,1]$ by
continuity and positivity of $\overline\Phi$.  This proves
\eqref{eq:Mills_bounds_exact_R}.
\end{proof}

\begin{lemma}
\label{lem:Gaussian_orthant_stability}
Let $k$ be fixed and let $R_k$ be a $k\times k$ correlation matrix.  Put
$\Omega_k=R_k^{-1}$ and assume
\begin{equation}
\label{eq:orthant_geometry_assumption}
    \lambda_{\min}(R_k)\geq\lambda_0>0,
    \qquad
    \Omega_k1_k\geq\omega_0 1_k
\end{equation}
componentwise.  If
\begin{equation*}
    G_{R_k}(x)=\mathbb P\Big(\min_{1\leq j\leq k}Z_j^{R_k}>x\Big),
\end{equation*}
then, for $x\geq1$,
\begin{equation}
\label{eq:multivariate_Mills_exact}
 c_kx^{-k}\exp\biggl\{-\frac{x^2}{2}1_k^\top\Omega_k1_k\biggr\}
 \leq G_{R_k}(x)
 \leq C_kx^{-k}\exp\biggl\{-\frac{x^2}{2}1_k^\top\Omega_k1_k\biggr\}.
\end{equation}
Moreover, whenever $x\geq0$, $x+t\geq-1$, and $|t|\leq1$,
\begin{equation}
\label{eq:multivariate_orthant_shift}
 \biggl|\log\frac{G_{R_k}(x+t)}{G_{R_k}(x)}\biggr|
 \leq C_k(1+x)|t|.
\end{equation}
The constants are uniform over matrices satisfying
\eqref{eq:orthant_geometry_assumption}.
\end{lemma}

\begin{proof}
Set $a=\Omega_k1_k$ and $b=1_k^\top\Omega_k1_k$.  With the change of
variables $z=x1_k+u/x$, the Gaussian density gives the exact identity
\begin{equation}
\label{eq:orthant_integral_identity}
G_{R_k}(x)
=\frac{e^{-bx^2/2}x^{-k}}
       {(2\pi)^{k/2}\det(R_k)^{1/2}}
 J_{R_k}(x),
\end{equation}
where
\begin{equation*}
 J_{R_k}(x)=\int_{\mathbb R_+^k}
 \exp\biggl\{-a^\top u-\frac{u^\top\Omega_ku}{2x^2}\biggr\}\,du.
\end{equation*}
Since $a_j\geq\omega_0$,
$J_{R_k}(x)\leq\omega_0^{-k}$.  On the other hand,
$\lVert\Omega_k\rVert_{\mathrm{op}}\leq\lambda_0^{-1}$ and
$\max_{1\leq j\leq k} a_j\leq k/\lambda_0$.  Restricting the integral to $[0,1]^k$
therefore yields $J_{R_k}(x)\geq c_k>0$.  Also
$\lambda_0^k\leq\det(R_k)\leq k^k$.  These facts prove
\eqref{eq:multivariate_Mills_exact}.

To prove \eqref{eq:multivariate_orthant_shift}, differentiate
\eqref{eq:orthant_integral_identity}.  Under the probability measure on
$\mathbb R_+^k$ with density proportional to the integrand defining
$J_{R_k}(x)$,
\begin{equation*}
 \frac{d}{dx}\log J_{R_k}(x)
 =\frac1{x^3}\mathbb E_x(u^\top\Omega_ku).
\end{equation*}
The domination $a_j\geq\omega_0$ implies that every second moment of
$u$ under this measure is bounded uniformly in $x\geq1$ and in $R_k$.
Thus
\begin{equation*}
 \biggl|\frac{d}{dx}\log J_{R_k}(x)\biggr|\leq C_kx^{-3}.
\end{equation*}
Since $b\leq k/\lambda_0$, differentiation of
\eqref{eq:orthant_integral_identity} gives
\begin{equation*}
 \biggl|\frac{d}{dx}\log G_{R_k}(x)\biggr|
 \leq C_k(1+x),\qquad x\geq1.
\end{equation*}
Integrating this bound between $x$ and $x+t$ proves
\eqref{eq:multivariate_orthant_shift} when both thresholds are at least
one.  If one of them is smaller than one, both lie in $[-1,2]$.  A union
bound over the $k$ boundary strips gives
\begin{equation*}
 \Bigl|G_{R_k}(x+t)-G_{R_k}(x)\Bigr|
 \leq k\sup_{u\in\mathbb R}\phi(u)|t|.
\end{equation*}
On the other hand, $G_{R_k}(2)$ is bounded below uniformly by
\eqref{eq:multivariate_Mills_exact}.  Since $G_{R_k}$ is decreasing,
division by the smaller of the two probabilities proves
\eqref{eq:multivariate_orthant_shift} on the remaining compact range.
\end{proof}

\begin{lemma}[Gaussian orthant stability]
\label{lem:Gaussian_orthant_matrix_stability}
Fix $k\geq1$. Let $R$ and $R_0$ be correlation matrices satisfying
\eqref{eq:orthant_geometry_assumption} with common constants. If
$\lVert R-R_0\rVert_{\max}\leq\delta$ and $x\geq1$, then, for sufficiently small
$\delta$,
\begin{equation}
\label{eq:Gaussian_orthant_matrix_stability}
 \biggl|\log\frac{G_R(x)}{G_{R_0}(x)}\biggr|
 \leq C_k(1+x^2)\delta.
\end{equation}
In particular, the ratio tends to one whenever
$(1+x^2)\delta\to0$.
\end{lemma}

\begin{proof}
Let $\Omega=R^{-1}$ and $\Omega_0=R_0^{-1}$. Since $k$ is fixed and
both minimum eigenvalues are at least $\lambda_0$,
\begin{equation*}
 \lVert\Omega-\Omega_0\rVert_{\mathrm{op}}
 \leq\lVert\Omega\rVert_{\mathrm{op}}
       \lVert R-R_0\rVert_{\mathrm{op}}
       \lVert\Omega_0\rVert_{\mathrm{op}}
 \leq C_k\delta.
\end{equation*}
The logarithms of the determinants, the vectors
$a=\Omega1_k$, $a_0=\Omega_01_k$, and the scalars
$b=1_k^\top\Omega1_k$, $b_0=1_k^\top\Omega_01_k$ consequently differ
by at most $C_k\delta$. In the exact identity
\eqref{eq:orthant_integral_identity}, both integrands defining $J_R(x)$
and $J_{R_0}(x)$ are dominated by
$\exp(-\omega_0\lVert u\rVert_1/2)$ when $\delta$ is small. The mean-value
theorem therefore gives
\begin{align*}
 \Bigl|J_R(x)-J_{R_0}(x)\Bigr|
 &\leq C_k\delta\int_{\mathbb R_+^k}
 e^{-\omega_0\lVert u\rVert_1/2}
 \bigl\{\lVert u\rVert+x^{-2}\lVert u\rVert^2\bigr\}\,du\\
 &\leq C_k\delta.
\end{align*}
Both integrals are bounded below uniformly, as shown in the proof of
Lemma~\ref{lem:Gaussian_orthant_stability}. Taking logarithms in
\eqref{eq:orthant_integral_identity} now gives
\eqref{eq:Gaussian_orthant_matrix_stability}.
\end{proof}

\begin{lemma}[Bivariate Gaussian upper bound]
\label{lem:bivariate_Gaussian_upper}
If $(Z_1,Z_2)$ is standard bivariate normal with correlation $\rho$ and
$|\rho|\leq\rho_0<1$, then, for every $x\geq0$ and every
$\varepsilon_1,\varepsilon_2\in\{-1,1\}$,
\begin{equation}
\label{eq:bivariate_Gaussian_upper}
 \mathbb P(\varepsilon_1Z_1>x,\varepsilon_2Z_2>x)
 \leq\exp\biggl\{-\frac{x^2}{1+\rho_0}\biggr\}.
\end{equation}
Consequently,
\begin{equation}
\label{eq:bivariate_abs_Gaussian_upper}
 \mathbb P(|Z_1|>x,|Z_2|>x)
 \leq4\exp\biggl\{-\frac{x^2}{1+\rho_0}\biggr\}.
\end{equation}
\end{lemma}

\begin{proof}
The correlation of $(\varepsilon_1Z_1,\varepsilon_2Z_2)$ is
$\widetilde\rho=\varepsilon_1\varepsilon_2\rho$.  On the event in
\eqref{eq:bivariate_Gaussian_upper},
$\varepsilon_1Z_1+\varepsilon_2Z_2>2x$.  The latter sum is normal with
variance $2(1+\widetilde\rho)\leq2(1+\rho_0)$.  The Chernoff bound for a
centered normal variable therefore gives
\begin{equation*}
 \mathbb P(\varepsilon_1Z_1+\varepsilon_2Z_2>2x)
 \leq\exp\{-x^2/(1+\widetilde\rho)\}
 \leq\exp\{-x^2/(1+\rho_0)\}.
\end{equation*}
Summing over the four sign pairs proves
\eqref{eq:bivariate_abs_Gaussian_upper}.
\end{proof}

\begin{lemma}
\label{lem:rare_union_comparison}
Let $A_1,\ldots,A_p$ and $B_1,\ldots,B_p$ be events.  Suppose that
$\mathbb P(B_j)=q>0$ for every $j$ and, for some $0\leq\delta\leq1/4$,
\begin{equation}
\label{eq:rare_union_marginal_pair_assumptions}
 \biggl|\frac{\mathbb P(A_j)}q-1\biggr|\leq\delta,
 \qquad
 \mathbb P(A_j\cap A_k)
 \leq(1+\delta)\mathbb P(B_j\cap B_k),\quad j<k.
\end{equation}
Let
\begin{equation*}
    D_B=\sum_{1\leq j<k\leq p}\mathbb P(B_j\cap B_k).
\end{equation*}
If $D_B/(pq)\leq1/4$, then
\begin{equation}
\label{eq:rare_union_comparison_conclusion}
 \Bigg|
 \frac{\mathbb P(\bigcup_{j=1}^pA_j)}
      {\mathbb P(\bigcup_{j=1}^pB_j)}-1
 \Bigg|
 \leq C\biggl\{\delta+\frac{D_B}{pq}\biggr\}.
\end{equation}
\end{lemma}

\begin{proof}
Put $S_A=\sum_{j=1}^p\mathbb P(A_j)$ and $S_B=pq$.  By
\eqref{eq:rare_union_marginal_pair_assumptions},
$|S_A/S_B-1|\leq\delta$.  The first two Bonferroni inequalities give
\begin{equation*}
 S_A-(1+\delta)D_B
 \leq\mathbb P\Big(\bigcup_jA_j\Big)\leq S_A
\end{equation*}
and
\begin{equation*}
 S_B-D_B
 \leq\mathbb P\Big(\bigcup_jB_j\Big)\leq S_B.
\end{equation*}
Since $D_B/S_B\leq1/4$, $P(\cup_jB_j)$ is at least
$3S_B/4$.  Dividing the preceding inequalities by that probability and
using $S_A=S_B\{1+O(\delta)\}$ proves
\eqref{eq:rare_union_comparison_conclusion}.
\end{proof}

\subsection{Gaussian approximation for self-normalized sums}

Throughout this subsection, we use the coordinatewise scale invariance
of $L_{n,j}$ and replace $X_{ij}$ by
$X_{ij}/(\mathbb EX_{1j}^2)^{1/2}$.  Thus, without loss of generality,
\begin{equation}
\label{eq:central_unit_variance_convention}
 \mathbb EX_{1j}^2=1,
 \qquad 1\leq j\leq p.
\end{equation}

\begin{lemma}
\label{lem:Sun_corollary_standardized}
Under Condition~\textup{(A.1)}, put
\begin{equation*}
\begin{split}
 \widetilde W_{n,j}=n^{-1/2}W_{n,j},\qquad
 M_n^{\widetilde W}=\max_{1\leq j\leq p}\widetilde W_{n,j}, \qquad
 M^Z=\max_{1\leq j\leq p}Z_j^R.
\end{split}
\end{equation*}
There are constants $C,C_r>0$, depending only on $r$ and the constant
$\gamma_r$ in Condition~\textup{(A.1)}, such that
\begin{equation}
\label{eq:Sun_corollary_bound}
    \sup_{t\in\mathbb R}
    \Bigl|\mathbb P(M_n^{\widetilde W}\leq t)
    -\mathbb P(M^Z\leq t)\Bigr|
    \leq
    C\{pn^{1-r/2}\}^{1/(r+1)}
      \{\log(2np)\}^{C_r}.
\end{equation}
Moreover,
\begin{equation}
\label{eq:Sun_corollary_abs_bound}
    \sup_{t\in\mathbb R}
    \Bigl|\mathbb P\Bigl(\max_{1\leq j\leq p}
    |\widetilde W_{n,j}|\leq t\Bigr)
    -\mathbb P\Bigl(\max_{1\leq j\leq p}|Z_j^R|\leq t\Bigr)\Bigr|
    \leq C\{2pn^{1-r/2}\}^{1/(r+1)}
    \{\log(4np)\}^{C_r}.
\end{equation}
\end{lemma}

\begin{proof}
Apply Theorem~1.1 of \cite{Sun2019Gaussian} to the independent vectors
$U_i=n^{-1/2}X_i$ and their Gaussian analogues
$G_i\sim N(0,R/n)$.  In the notation of that theorem,
\begin{align}
A_n
&:=\sum_{i=1}^n
 \mathbb E(
   \max_{1\leq j\leq p}|U_{ij}|^r
   +\max_{1\leq j\leq p}|G_{ij}|^r
 ) \notag\\
&\leq
 n^{1-r/2}
 \{\mathbb E\max_{1\leq j\leq p}|X_{1j}|^r\}
 +C_r n^{1-r/2}\{\log(2p)\}^{r/2} \notag\\
&\leq Cpn^{1-r/2},
\label{eq:Sun_An_bound}
\end{align}
where the last line uses
$\max_{1\leq j\leq p}|X_{1j}|^r\leq\sum_{j=1}^p|X_{1j}|^r$. Put
\begin{equation*}
 H_n=1+\log(2p)+\log\{1/(A_n\wedge e^{-1})\},
 \qquad
 Q_n=\max\left[2\log(2p),
       2\{\log\{1/(A_n\wedge e^{-1})\}\}^{1/2}\right],
 \end{equation*}
and choose the smoothing parameters
\begin{equation*}
    \gamma=Q_n/\delta,
    \qquad
    \delta=
    \{A_n Q_n^{(2r)/3}\{\log(2p)\}^{-1/2}\}^{1/(r+1)}.
\end{equation*}
If the displayed $\delta$ is larger than one, the conclusion is trivial
after enlarging $C$; hence assume $\delta\leq1$.  Then
$\gamma \cdot \delta = Q_n > 1$.  The explicit smoothing error in Theorem~1.1 of
\cite{Sun2019Gaussian} is
\begin{equation*}
 \varepsilon_n=Q_n\exp\{-(Q_n^2-1)/2\}
 \leq C A_n^{1/(r+1)}H_n^{C_r}.
\end{equation*}
Moreover, the soft-maximum bias is
\begin{equation*}
    \gamma^{-1}\log p\leq\delta/2.
\end{equation*}
The second branch in the quantity $L_n(\gamma,\delta,r-2)$ of that
theorem and \eqref{eq:Sun_An_bound} give
\begin{equation*}
    L_n(\gamma,\delta,r-2)
    \leq
    C A_n Q_n^{(2r)/3}\delta^{-r}.
\end{equation*}
The Gaussian anti-concentration inequality for maxima
\cite{Chernozhukov2014comparison} bounds the probability of an interval
of length $C\delta$ by
$C\delta\sqrt{\log(2p)}$.  The chosen $\delta$ balances the last two
quantities.  Consequently,
\begin{equation*}
 \sup_t\Bigl|\mathbb P(M_n^{\widetilde W}\leq t)
 -\mathbb P(M^Z\leq t)\Bigr|
 \leq C A_n^{1/(r+1)}H_n^{C_r}.
\end{equation*}
The Gaussian part of $A_n$ also gives
$A_n\geq c_r n^{1-r/2}$, because any one coordinate has variance one.
Consequently $H_n\leq C_r\log(2np)$.  This fact and
\eqref{eq:Sun_An_bound} prove
\eqref{eq:Sun_corollary_bound}.  Applying the same argument to the
$2p$-vector $(X_1,-X_1)$ proves the absolute-value version.
\end{proof}

\begin{lemma}
\label{lem:Sun_rowwise_corollary}
Fix $2<r\leq3$. Let $U_1,\ldots,U_N$ be independent, mean-zero
random vectors in $\mathbb R^p$, and let $G_1,\ldots,G_N$ be independent
Gaussian vectors, independent of the $U_i$'s, such that
\begin{equation*}
 G_i\sim N\{0,\operatorname{Cov}(U_i)\},\qquad 1\leq i\leq N.
\end{equation*}
Suppose that every coordinate of $\sum_iU_i$ has variance one, and put
\begin{equation*}
 B_r=\sum_{i=1}^N\mathbb E\Big\{
       \max_{1\leq j\leq p}|U_{ij}|^r
       +\max_{1\leq j\leq p}|G_{ij}|^r\Big\}.
\end{equation*}
Then, for constants depending only on $r$,
\begin{equation}
\label{eq:Sun_rowwise_corollary}
 \sup_{t\in\mathbb R}\bigg|
 \mathbb P\Big(\max_{1\leq j\leq p}\sum_iU_{ij}\leq t\Big)
 -\mathbb P\Big(\max_{1\leq j\leq p}\sum_iG_{ij}\leq t\Big)
 \bigg|
 \leq C B_r^{1/(r+1)}
 \big[1+\log(2p)+\log\{1/(B_r\wedge e^{-1})\}\big]^{C_r},
\end{equation}
where the right-hand side may be replaced by its minimum with one. The
same assertion holds for maxima of absolute values after replacing $p$
by $2p$.
\end{lemma}

\begin{proof}
This is an extension of Theorem~1.1 in \cite{Sun2019Gaussian}. In its Lindeberg telescoping sum, replace the $i$th row $U_i$ by $G_i$ and condition on the sum of all other rows. The first-order Taylor term vanishes because $\mathbb EU_i=\mathbb EG_i=0$, while the second-order term vanishes row by row because
\begin{equation*}
 \mathbb E(U_iU_i^\top)=\mathbb E(G_iG_i^\top).
\end{equation*}
The remainder estimate in Lemma~2.2 of \cite{Sun2019Gaussian} is already summed over
$i$ and uses the rows only through
\begin{equation*}
 \sum_i\mathbb E\left\{
 \max_j|U_{ij}|^r+\max_j|G_{ij}|^r\right\}=B_r.
\end{equation*}
Thus equations (1.1)--(1.4) there remain valid with the row-dependent
Gaussian covariances above.  Put
\begin{equation*}
 H=1+\log(2p)+\log\{1/(B_r\wedge e^{-1})\},
 \qquad
 Q=\max\big[2\log(2p),
       2\{\log\{1/(B_r\wedge e^{-1})\}\}^{1/2}\big].
\end{equation*}
Using $\gamma=Q/\delta$ and balancing
$CB_rQ^{2r/3}\delta^{-r}$ with
$C\delta\sqrt{\log(2p)}$ gives
\begin{equation*}
 \delta=\{B_rQ^{2r/3}\{\log(2p)\}^{-1/2}\}^{1/(r+1)}.
\end{equation*}
The remaining smoothing error is
$Q\exp\{-(Q^2-1)/2\}\leq CB_r^{1/(r+1)}H^{C_r}$.
These estimates prove \eqref{eq:Sun_rowwise_corollary}; if the optimized
smoothing width is larger than a fixed constant, the probability
distance is at most one and the claim follows after increasing $C$.
Applying the same argument to
$(U_i,-U_i)$ and $(G_i,-G_i)$ proves the absolute-value version.
\end{proof}

\begin{lemma}
\label{lem:quadratic_normalizers}
Under Condition~\textup{(A.1)}, let
\begin{equation*}
    Q_{n,j}=n^{-1}\sum_{i=1}^nX_{ij}^2.
\end{equation*}
For every $0<\eta<1$,
\begin{equation}
\label{eq:quadratic_normalizer_bound}
    \mathbb P\Big(\max_{1\leq j\leq p}|Q_{n,j}-1|>\eta \Big)
    \leq Cp n^{1-r/2}\eta^{-(r/2)}.
\end{equation}
\end{lemma}

\begin{proof}
Put $q=r/2\in(1,3/2]$.  Since
$\mathbb E|X_{1j}^2-1|^q\leq C$ uniformly in $j$, the
von Bahr--Esseen inequality \cite{vonBahrEsseen1965} gives
\begin{equation*}
    \mathbb E\Bigl|
      \sum_{i=1}^n(X_{ij}^2-1)
    \Bigr|^q
    \leq C\sum_{i=1}^n\mathbb E|X_{ij}^2-1|^q
    \leq Cn.
\end{equation*}
Markov's inequality followed by a union bound over $j$ proves
\eqref{eq:quadratic_normalizer_bound}.
\end{proof}

\begin{lemma}
\label{lem:central_region_relative}
Assume Condition~\textup{(A.1)} and
$p\leq n^{\varkappa}$ for some $0\leq\varkappa<r/2-1$.  Put
\begin{equation}
\label{eq:b_kappa_r}
    b=b(r,\varkappa)
      =\frac{r/2-1-\varkappa}{r+1}>0.
\end{equation}
For every fixed $d$ satisfying $0<d<2b$,
\begin{equation}
\label{eq:central_region_one}
    \sup_{0\leq x\leq\sqrt{d\log n}}
    \Bigg|
    \frac{\mathbb P(\max_{1\leq j\leq p}L_{n,j}>x)}
         {\mathbb P(\max_{1\leq j\leq p}Z_j^R>x)}-1
    \Bigg|\longrightarrow0,
\end{equation}
and
\begin{equation}
\label{eq:central_region_abs}
    \sup_{0\leq x\leq\sqrt{d\log n}}
    \Bigg|
    \frac{\mathbb P(\max_{1\leq j\leq p}|L_{n,j}|>x)}
         {\mathbb P(\max_{1\leq j\leq p}|Z_j^R|>x)}-1
    \Bigg|\longrightarrow0.
\end{equation}
\end{lemma}

\begin{proof}
Write $\lambda=r/2-1-\varkappa>0$ and
$q=r/2$.  Choose
\begin{equation}
\label{eq:eta_choice}
    s=\frac{\lambda}{q+1}
      =\frac{2(r/2-1-\varkappa)}{r+2},
    \qquad
    \eta_n=n^{-s}.
\end{equation}
By Lemma~\ref{lem:quadratic_normalizers} and
$p\leq n^{\varkappa}$,
\begin{equation}
\label{eq:normalizer_failure_rate}
    \mathbb P\Big( \max_{1\leq j\leq p}|Q_{n,j}-1|>\eta_n \Big)
    \leq n^{-s+o(1)}.
\end{equation}
On the complementary event, for every $t\geq0$,
\begin{align}
 \Big\{M_n^{\widetilde W}\leq t\sqrt{1-\eta_n} \Big\}
 &\subseteq\Big\{\max_{1\leq j\leq p}L_{n,j}\leq t \Big\}
 \subseteq
 \Big\{M_n^{\widetilde W}\leq t\sqrt{1+\eta_n} \Big\}.
\label{eq:self_normalized_sandwich}
\end{align}
For $-1\leq t<0$, multiplication by the negative number $t$ reverses
the order of the two possible thresholds, and hence
\begin{equation}
 \Big\{M_n^{\widetilde W}\leq t\sqrt{1+\eta_n}\Big\}
 \subseteq\Big\{\max_{1\leq j\leq p}L_{n,j}\leq t\Big\}
 \subseteq
 \Big\{M_n^{\widetilde W}\leq t\sqrt{1-\eta_n}\Big\}.
\label{eq:self_normalized_sandwich_negative}
\end{equation}
Lemma~\ref{lem:Sun_corollary_standardized} and
$p\leq n^{\varkappa}$ yield
\begin{equation}
\label{eq:standardized_absolute_rate}
    \sup_t
    \Bigl|\mathbb P\big(M_n^{\widetilde W}\leq t \big)
    -\mathbb P\big(M^Z\leq t\big)\Bigr|
    \leq n^{-b+o(1)}.
\end{equation}
Because $s>b$, the Gaussian anti-concentration inequality and
\eqref{eq:self_normalized_sandwich}--
\eqref{eq:self_normalized_sandwich_negative} imply, uniformly for
$-1\leq t\leq\sqrt{d\log n}+1$,
\begin{equation}
\label{eq:self_normalized_absolute_rate}
    \Bigl|
      \mathbb P\Big(\max_{1\leq j\leq p}L_{n,j}\leq t\Big)-\mathbb P\Big(M^Z\leq t\Big) \Bigr|
    \leq n^{-b+o(1)}.
\end{equation}
Indeed, the absolute threshold displacement is at most
$C(1+|t|)\eta_n$, and its Gaussian anti-concentration contribution is bounded
by
\begin{equation*}
    C(1+|t|)\eta_n\sqrt{\log(2p)}=n^{-s+o(1)}.
\end{equation*}
For every $t\geq0$,
\begin{equation}
\label{eq:single_coordinate_lower}
    \mathbb P(M^Z>t)\geq\overline\Phi(t).
\end{equation}
Mills' inequality therefore gives, uniformly for
$t\leq\sqrt{d\log n}$,
\begin{equation*}
    \mathbb P(M^Z>t)
    \geq n^{-d/2+o(1)}.
\end{equation*}
Dividing \eqref{eq:self_normalized_absolute_rate} by this lower bound and
using $d/2<b$ proves \eqref{eq:central_region_one}.  Apply the same
argument to the $2p$ signed coordinates to obtain the absolute-value
assertion.
\end{proof}

\begin{lemma}[Non-asymptotic bound for one-sample self-normalized sums]
\label{lem:rare_region_exact_R}
Assume Conditions~\textup{(A.1)}--\textup{(A.2)}. There are constants
$c,C>0$, depending only on $(r,\gamma_r,\rho_0)$, such that, whenever
$1\leq x\leq cn^{a_r}$ and
$\Delta_{n,r}(x)+\eta_{p,\rho_0}(x)\leq c$,
\begin{align}
\Bigg|
 \frac{\mathbb P(\max_{1\leq j\leq p}L_{n,j}>x)}
      {\mathbb P(\max_{1\leq j\leq p}Z_j^R>x)}-1
\Bigg|
&\leq C\{
 \Delta_{n,r}(x)
 +p(1+x)e^{-\kappa_{\rho_0}x^2}
\},
\label{eq:rare_region_one_bound}\\
\Bigg|
 \frac{\mathbb P(\max_{1\leq j\leq p}|L_{n,j}|>x)}
      {\mathbb P(\max_{1\leq j\leq p}|Z_j^R|>x)}-1
\Bigg|
&\leq C\{
 \Delta_{n,r}(x)
 +p(1+x)e^{-\kappa_{\rho_0}x^2}
\},
\label{eq:rare_region_abs_bound}
\end{align}
\end{lemma}

\begin{proof}
We prove the one-sided assertion; the signed-coordinate argument for the
absolute-value version is identical. Put
$A_j=\{L_{n,j}>x\}$, $B_j=\{Z_j^R>x\}$, and
$q_x=\overline\Phi(x)$. For $k\in\{1,2\}$, selected indices
$j_1<\cdots<j_k$, and signs $\varepsilon_1,\ldots,\varepsilon_k$, set
\begin{equation*}
 \xi_{i\ell}=\frac{\varepsilon_\ell X_{ij_\ell}}
 {\sqrt{n\mathbb EX_{1j_\ell}^2}},
 \qquad 1\leq i\leq n,\quad 1\leq\ell\leq k.
\end{equation*}
Then the covariance matrix of $\sum_i\xi_i$ is the corresponding signed
principal submatrix of $R$, and Condition~\textup{(A.1)} gives
\begin{equation*}
 \beta_n:=\max_{\ell\leq k}\sum_{i=1}^n
       \mathbb E|\xi_{i\ell}|^r
 \leq\gamma_r n^{1-r/2}.
\end{equation*}
For $k=2$, writing the signed correlation as $\widetilde\rho$, the
selected covariance matrix has minimum eigenvalue at least $1-\rho_0$
and
\begin{equation*}
 \begin{pmatrix}1&\widetilde\rho\\
                 \widetilde\rho&1\end{pmatrix}^{-1}1_2
 =\frac1{1+\widetilde\rho}1_2
 \geq\frac1{1+\rho_0}1_2;
\end{equation*}
the $k=1$ geometry is immediate.
Lemma~\ref{lem:fixed_dim_triangular_array}, first with $k=1$ and then
with $k=2$, therefore yields, uniformly in $j<k$,
\begin{align}
    \mathbb P(A_j)&=q_x\{1+O(\Delta_{n,r}(x))\},
\label{eq:rare_marginal_md}\\
    \mathbb P(A_j\cap A_k)
    &=\mathbb P(B_j\cap B_k)
      \{1+O(\Delta_{n,r}(x))\}.
\label{eq:rare_pair_md}
\end{align}
Indeed, in the two-sided version one applies the same conclusion to all
two or four sign choices and uses that the resulting signed events are
disjoint for $x>0$.

For a bivariate standard Gaussian vector with correlation $\rho$, the
event $\{Z_1>x,Z_2>x\}$ implies
\begin{equation*}
    \frac{Z_1+Z_2}{\sqrt{2(1+\rho)}}
    >x\sqrt{\frac{2}{1+\rho}}.
\end{equation*}
Consequently, uniformly for $|\rho|\leq\rho_0$ and $x\geq1$,
\begin{equation}
\label{eq:bivariate_gaussian_pair}
    \mathbb P(Z_1>x,Z_2>x)
    \leq Cq_x(1+x)e^{-\kappa_{\rho_0}x^2}.
\end{equation}
It follows that
\begin{equation}
\label{eq:pair_sum_relative}
    \sum_{1\leq j<k\leq p}\mathbb P(B_j\cap B_k)
    \leq Cp q_x\,
       \{p(1+x)e^{-\kappa_{\rho_0}x^2}\}.
\end{equation}

Let $S_1^A=\sum_{j=1}^p\mathbb P(A_j)$,
$S_2^A=\sum_{1\leq j<k\leq p}\mathbb P(A_j\cap A_k)$, and define
$S_1^B,S_2^B$ analogously.  Bonferroni's inequalities give
\begin{equation*}
    S_1^A-S_2^A\leq\mathbb P(\cup_jA_j)\leq S_1^A,
    \qquad
    S_1^B-S_2^B\leq\mathbb P(\cup_jB_j)\leq S_1^B.
\end{equation*}
Equations \eqref{eq:rare_marginal_md}--\eqref{eq:pair_sum_relative}
therefore imply
\begin{equation*}
 \Bigl|\mathbb P(\cup_jA_j)-\mathbb P(\cup_jB_j)\Bigr|
 \leq Cp q_x\Bigl\{
   \Delta_{n,r}(x)
   +p(1+x)e^{-\kappa_{\rho_0}x^2}
 \Bigr\}.
\end{equation*}
The same estimates show
\begin{equation*}
    \mathbb P(\cup_jB_j)
    \geq pq_x\{1-Cp(1+x)e^{-\kappa_{\rho_0}x^2}\}.
\end{equation*}
Division proves \eqref{eq:rare_region_one_bound}.  For the absolute-value
case, apply the argument to the signed events
$\{\epsilon L_{n,j}>x\}$, $\epsilon\in\{-1,1\}$; the correlation between
any two signed, distinct coordinates still has absolute value at most
$\rho_0$, while the two opposite events belonging to the same coordinate
are disjoint.  This proves \eqref{eq:rare_region_abs_bound}.
\end{proof}

For the following lemma, recall
\begin{equation*}
    b(r,\varkappa)=\frac{r/2-1-\varkappa}{r+1}.
\end{equation*}
\begin{lemma}
\label{lem:central_two_sample_relative}
Assume Condition~\textup{(A.3)}, and suppose that
$p\leq n^{\varkappa}$ for some $0\leq\varkappa<r/2-1$,
where $n=\min\{n_1,n_2\}$. For every fixed
$0<d<2b(r,\varkappa)$,
\begin{equation}
\label{eq:central_two_sample_relative}
\sup_{0\leq x\leq\sqrt{d\log n}}
\Bigg|
\frac{\mathbb P(\max_{1\leq j\leq p}L_{\bar n,j}>x)}
     {\mathbb P(\max_{1\leq j\leq p}Z_j^{\widetilde R_{\bar n}}>x)}-1
\Bigg|\longrightarrow0.
\end{equation}
Moreover,
\begin{equation}
\label{eq:central_two_sample_relative_abs}
\sup_{0\leq x\leq\sqrt{d\log n}}
\Bigg|
\frac{\mathbb P(\max_{1\leq j\leq p}|L_{\bar n,j}|>x)}
     {\mathbb P(\max_{1\leq j\leq p}|Z_j^{\widetilde R_{\bar n}}|>x)}-1
\Bigg|\longrightarrow0.
\end{equation}
\end{lemma}

\begin{proof}
For each coordinate, put
\begin{equation*}
    b_{\bar n,j}^2=n_1\mathbb EX_{1j}^2+n_2\mathbb EY_{1j}^2
\end{equation*}
and define the independent triangular array
\begin{equation*}
 \xi_{i,j}=\begin{cases}
 X_{ij}/b_{\bar n,j},&1\leq i\leq n_1,\\
 Y_{i-n_1,j}/b_{\bar n,j},&n_1<i\leq n_1+n_2.
 \end{cases}
\end{equation*}
Then $\sum_i\mathbb E\xi_{i,j}^2=1$, and the correlation matrix of
$\sum_i\xi_i$ is $\widetilde R_{\bar n}$. Condition~\textup{(A.3)} gives
\begin{align}
\label{eq:two_sample_array_moment_sum}
 \max_{1\leq j\leq p}\sum_i\mathbb E|\xi_{i,j}|^r
 &\leq C\max_{1\leq j\leq p}\Biggl\{
 \frac{n_1(\mathbb EX_{1j}^2)^{r/2}}
      {b_{\bar n,j}^r}
 +\frac{n_2(\mathbb EY_{1j}^2)^{r/2}}
      {b_{\bar n,j}^r}\Biggr\} \notag\\
 &\leq C\bigl\{n_1^{1-r/2}+n_2^{1-r/2}\bigr\}
 \leq Cn^{1-r/2}.
\end{align}
Moreover, by summing over the coordinates,
\begin{equation*}
 \sum_i\mathbb E\max_{1\leq j\leq p}|\xi_{i,j}|^r
 \leq Cp n^{1-r/2}.
\end{equation*}
Let $G_i\sim N\{0,\operatorname{Cov}(\xi_i)\}$ be independent. The
Gaussian moment bound and the coordinatewise variance normalization give
\begin{equation*}
 \sum_i\mathbb E\max_{1\leq j\leq p}|G_{i,j}|^r
 \leq C_r\{\log(2p)\}^{r/2}
       \sum_i\max_{1\leq j\leq p}
       \{\mathbb E\xi_{i,j}^2\}^{r/2}
 \leq Cp n^{1-r/2}\{\log(2p)\}^{r/2}.
\end{equation*}
Thus the aggregate $B_r$ in Lemma~\ref{lem:Sun_rowwise_corollary} is at
most
$U_n=Cpn^{1-r/2}\{\log(2p)\}^{r/2}=n^{-\lambda+o(1)}$, where
$\lambda=r/2-1-\varkappa>0$.  For every fixed $C_r$, the function
\begin{equation*}
 z^{1/(r+1)}
 \big[1+\log(2p)+\log\{1/(z\wedge e^{-1})\}\big]^{C_r}
\end{equation*}
is increasing on $0<z\leq U_n$ for all sufficiently large $n$.
Consequently the same expression with $z=B_r$ is bounded by its value
at $U_n$.  Lemma~\ref{lem:Sun_rowwise_corollary}, with the remaining
logarithmic factors absorbed into $n^{o(1)}$, therefore yields
\begin{equation}
\label{eq:two_sample_standardized_absolute}
 \sup_{t\in\mathbb R}\Bigl|
 \mathbb P\Big(\max_{1\leq j\leq p}\sum_i\xi_{i,j}\leq t\Big)
 -\mathbb P\Big(\max_{1\leq j\leq p}Z_j^{\widetilde R_{\bar n}}\leq t\Big)
 \Bigr|
 \leq n^{-b(r,\varkappa)+o(1)}.
\end{equation}

Set $Q_{\bar n,j}=\sum_i\xi_{i,j}^2$. Since
$q=r/2\in(1,3/2]$, the von Bahr--Esseen inequality \cite{vonBahrEsseen1965} and
\eqref{eq:two_sample_array_moment_sum} imply
\begin{equation*}
 \mathbb E|Q_{\bar n,j}-1|^q
 \leq C\sum_i\mathbb E|\xi_{i,j}|^{2q}
 \leq Cn^{1-r/2}.
\end{equation*}
Consequently, for every $0<\eta<1$,
\begin{equation}
\label{eq:two_sample_normalizer_union}
 \mathbb P\Big(\max_{1\leq j\leq p}|Q_{\bar n,j}-1|>\eta\Big)
 \leq Cp n^{1-r/2}\eta^{-q}.
\end{equation}
Choose
\begin{equation*}
 s=\frac{r/2-1-\varkappa}{q+1},\qquad \eta_n=n^{-s}.
\end{equation*}
Then $s>b(r,\varkappa)$ and the right-hand side of
\eqref{eq:two_sample_normalizer_union} is $n^{-s+o(1)}$. On the
complementary event, the standardized maximum and the self-normalized
maximum are sandwiched at thresholds $t\sqrt{1\pm\eta_n}$; when $t<0$,
the two square roots are interchanged, exactly as in
\eqref{eq:self_normalized_sandwich_negative}. Gaussian
anti-concentration for maxima, together with
\eqref{eq:two_sample_standardized_absolute}, therefore gives
\begin{equation}
\label{eq:two_sample_self_normalized_absolute_rate}
 \sup_{-1\leq t\leq\sqrt{d\log n}+1}
 \Bigl|\mathbb P\Big(\max_{1\leq j\leq p}L_{\bar n,j}
 \leq t \Big)
 -\mathbb P\Big(\max_{1\leq j\leq p}Z_j^{\widetilde R_{\bar n}}\leq t \Big)
 \Bigr|
 \leq n^{-b(r,\varkappa)+o(1)}.
\end{equation}
The Gaussian upper-tail probability is at least $\overline\Phi(t)$ and
hence at least $n^{-d/2+o(1)}$ uniformly over the stated interval. Since
$d/2<b(r,\varkappa)$, division proves \eqref{eq:central_two_sample_relative}. The absolute-value assertion follows by applying the argument to the $2p$-vector of signed coordinates.
\end{proof}

\subsection{Gaussian approximation for Studentized U-statistic}
\begin{lemma}[An integral Berry--Esseen bound for independent sums]
\label{lem:independent_row_integral_BE}
Fix $k\geq1$ and $2<r\leq3$. Let $Y_1,\ldots,Y_N$ be independent,
mean-zero random vectors in $\mathbb R^k$ such that
$\operatorname{Cov}(\sum_iY_i)=I_k$. Put
\begin{equation*}
 L=\sum_{i=1}^N\mathbb E\lVert Y_i\rVert^r,
 \qquad
 \delta=\max_{1\leq i\leq N}
          \bigl\{\mathbb E\lVert Y_i\rVert^r\bigr\}^{1/r},
 \qquad
 h=\delta+L^{1/(r-2)}.
\end{equation*}
There are constants $c,C>0$, depending only on $(k,r)$, such that, if
$L\leq c$, then every bounded convex body $B\subset\mathbb R^k$
satisfies
\begin{equation}
\label{eq:independent_row_integral_BE}
 \Bigl|\mathbb P\Bigl(\sum_iY_i\in B\Bigr)-\Phi_k(B)\Bigr|
 \leq C\bigl\{hS(B_{Ch})+L V(B_{Ch})\bigr\}.
\end{equation}
Here $B_\epsilon=\{y:\inf_{z\in B}\lVert y-z\rVert<\epsilon\}$, while $S$ and
$V$ denote the $(k-1)$-dimensional Hausdorff measure of the boundary
and the $k$-dimensional Euclidean volume. If instead
$\operatorname{Cov}(\sum_iY_i)=\Sigma$ and the eigenvalues of $\Sigma$
belong to a fixed compact subset of $(0,\infty)$, the same conclusion
holds, with $\Phi_k(B)$ replaced by the probability of $B$ under
$N(0,\Sigma)$ and with a different constant.
\end{lemma}

\begin{proof}
We include the argument because Theorem~4 of \cite{vonBahr1967multi},
which is used in the i.i.d. proof of \cite{qiu2025self}, is stated only for identically distributed summands. The smoothing part of von Bahr's proof is distribution-free, only its characteristic-function estimation has to be checked for an independent row.

Write $f(t)=\mathbb E\exp\{it^\top\sum_iY_i\}$ and
$f_i(t)=\mathbb E\exp(it^\top Y_i)$. Taylor's inequality, valid for
$2<r\leq3$, gives
\begin{equation}
\label{eq:row_cf_factor}
 f_i(t)=1-a_i(t)+b_i(t),\qquad
 a_i(t)=\frac12\mathbb E(t^\top Y_i)^2,\qquad
 \lvert b_i(t)\rvert\leq C\mathbb E\lvert t^\top Y_i\rvert^r.
\end{equation}
Since $\sum_i a_i(t)=\lVert t\rVert^2/2$, the definitions of $L$ and $\delta$
imply, whenever $\lVert t\rVert\leq c/h$,
\begin{align*}
 \max_i a_i(t)&\leq C\lVert t\rVert^2\delta^2\leq c,\\
 \sum_i\lvert b_i(t)\rvert&\leq C L\lVert t\rVert^r\leq c\lVert t\rVert^2,\\
 \sum_i a_i(t)^2
 &\leq C\sum_i\{\mathbb E|t^\top Y_i|^r\}^{4/r}\\
 &\leq C\max_i\{\mathbb E|t^\top Y_i|^r\}^{(4-r)/r}
             \sum_i\mathbb E|t^\top Y_i|^r\\
 &\leq CL\lVert t\rVert^r(\lVert t\rVert\delta)^{4-r}
 \leq CL\lVert t\rVert^r.
\end{align*}
Moreover, $\max_i|b_i(t)|\leq c$ and hence
\begin{equation*}
 \sum_i\lvert b_i(t)\rvert^2
 \leq\max_i\lvert b_i(t)\rvert\sum_i\lvert b_i(t)\rvert
 \leq C L\lVert t\rVert^r.
\end{equation*}
Put $z_i=-a_i(t)+b_i(t)$. Reducing the numerical constant in
$\lVert t\rVert\leq c/h$ if needed makes $|z_i|\leq1/2$. The principal branch
of the logarithm and
$|\log(1+z)-z|\leq C|z|^2$ give
\begin{equation*}
 \sum_i\log f_i(t)=-\frac12\lVert t\rVert^2+E(t),
 \qquad \lvert E(t)\rvert\leq C L\lVert t\rVert^r.
\end{equation*}
Since $h\geq L^{1/(r-2)}$, the constant can also be chosen so that
$|E(t)|\leq\lVert t\rVert^2/4$. Therefore
\begin{equation}
\label{eq:row_cf_bound}
 \Bigl|f(t)-e^{-\lVert t\rVert^2/2}\Bigr|
 =e^{-\lVert t\rVert^2/2}\bigl|e^{E(t)}-1\bigr|
 \leq C L\lVert t\rVert^r e^{-c\lVert t\rVert^2},
 \qquad \lVert t\rVert\leq c/h.
\end{equation}
Note that no identical-distribution step is used in \eqref{eq:row_cf_bound}.

We now retain the signed-measure recursion in the smoothing argument.
Let $Q\geq0$ be the radial probability density used in Section~8 of
\cite{vonBahr1967multi}; its Fourier transform $q$ vanishes outside the
unit ball. Let $H$ be the signed measure equal to the law of
$\sum_iY_i - N(0,I_k)$, and define
\begin{equation*}
 H_T(A)=\int_{\mathbb R^k}Q(y)H(A+y/T)\,dy,
 \qquad d_T(A)=\sup_{z\in\mathbb R^k}\lvert H_T(A+z)\rvert,
 \qquad T=c/h.
\end{equation*}
Choose the constant $a>0$ in Lemma~6 of \cite{vonBahr1967multi}, and form the
parallel-set sequence $B^v$, $v\in\mathbb Z$, defined immediately after
equations~(9)--(10) there. In the notation of \cite{vonBahr1967multi},
$|H(B)|\leq\max\{a(B),b(B)\}$. Applying equations~(11)--(12) separately
to these positive and negative deviation functionals gives
\begin{equation}
\label{eq:row_smoothing_decomposition}
 \lvert H(B)\rvert\leq C\alpha(B,3a/T)
       +C\sum_{v\in\mathbb Z\setminus\{0\}}2^{-|v|}d_T(B^v),
\end{equation}
where
\begin{equation*}
 \alpha(B,e)=\sup_z\int_{(\partial B)_e}\phi_k(y+z)\,dy.
\end{equation*}
All $B^v$ are convex and lie between the inner and outer parallel sets
$B_{-a/T}$ and $B_{a/T}$; in particular,
$V(B^v)\leq V(B_{a/T})$. The convex parallel-set estimate in
Sections~9--10 of \cite{vonBahr1967multi} gives
\begin{equation*}
 \alpha(B,3a/T)\leq C T^{-1}S(B_{C/T}).
\end{equation*}

For a bounded Borel set $A$, Parseval's identity gives
\begin{equation*}
 H_T(A+z)=(2\pi)^{-k}\int_{\lVert t\rVert\leq T}
 \widehat{1_{A+z}}(-t)q(-t/T)
 \bigl\{f(t)-e^{-\lVert t\rVert^2/2}\bigr\}\,dt.
\end{equation*}
Since $|q|\leq1$, $|\widehat{1_{A+z}}(t)|\leq V(A)$, and
\eqref{eq:row_cf_bound} holds throughout the integration domain,
\begin{align*}
 \lvert H_T(A+z)\rvert
 &\leq C V(A)\int_{\lVert t\rVert\leq T}
       \Bigl|f(t)-e^{-\lVert t\rVert^2/2}\Bigr|\,dt\\
 &\leq C L V(A)
       \int_{\mathbb R^k}\lVert t\rVert^r e^{-c\lVert t\rVert^2}\,dt
 \leq C L V(A).
\end{align*}
Apply this bound to every $B^v$ in
\eqref{eq:row_smoothing_decomposition} and sum the geometric series.
Since $T^{-1}=C h$, this proves
\eqref{eq:independent_row_integral_BE}. For a covariance matrix
$\Sigma$ with eigenvalues bounded above and below, apply the result to
$\Sigma^{-1/2}Y_i$ and the transformed body $\Sigma^{-1/2}B$. The
comparison law becomes $N(0,\Sigma)$.  The singular values of
$\Sigma^{1/2}$ and $\Sigma^{-1/2}$ are bounded uniformly, so
\begin{equation*}
 (\Sigma^{-1/2}B)_\epsilon
 \subseteq\Sigma^{-1/2}(B_{C\epsilon}).
\end{equation*}
For convex bodies, surface area is monotone under inclusion; hence the
surface area of the set on the left is no larger than that of the set on
the right.  The area formula for a nonsingular linear map then bounds
the latter Hausdorff surface measure, and also the transformed volume,
by fixed multiples of their untransformed counterparts.  Thus the same
surface-plus-volume bound holds, with constants depending additionally
on the eigenvalue bounds.
\end{proof}

\begin{lemma}
\label{lem:uniform_quadratic_tilt}
Fix $k\geq1$ and constants $0<c_0<C_0<\infty$.  Let $X$ be a
mean-zero random vector in $\mathbb R^k$, and let
$\lambda,\theta\in[c_0,C_0]^k$.  Put
\begin{equation*}
 G=\lambda^\top X-\theta^\top X^{\circ2},
 \qquad Q_\ell=X_\ell^2-\mathbb EX_\ell^2,
\end{equation*}
and
\begin{equation*}
 d(X)=\mathbb E(\lVert X\rVert_\infty^2;
                     \lVert X\rVert_\infty>1)
     +\mathbb E(\lVert X\rVert_\infty^3;
                     \lVert X\rVert_\infty\leq1).
\end{equation*}
If $d(X)\leq1$, then, uniformly in $1\leq\ell\leq k$,
\begin{equation}
\label{eq:uniform_quadratic_tilt}
 |\mathbb E(Q_\ell e^G)|\leq Cd(X),
 \qquad
 \mathbb E(Q_\ell^2e^G)\leq Cd(X)\{1+d(X)\},
\end{equation}
where $C$ depends only on $(k,c_0,C_0)$.
\end{lemma}

\begin{proof}
Write $U=\lVert X\rVert_\infty$ and $A=\{U\leq1\}$.  Completing the
square coordinatewise gives
\begin{equation*}
 G\leq\sum_{j=1}^k\frac{\lambda_j^2}{4\theta_j}\leq C.
\end{equation*}
On $A$, $|G|\leq CU$ and therefore $|e^G-1|\leq CU$; on $A^c$,
$|e^G-1|\leq C$.  Let $m_2=\mathbb EX_\ell^2\leq\mathbb EU^2$.
Since $\mathbb EQ_\ell=0$,
\begin{align*}
 |\mathbb E(Q_\ell e^G)|
 &\leq C\mathbb E\{(X_\ell^2+m_2)U;A\}
      +C\mathbb E(X_\ell^2+m_2;A^c).
\end{align*}
For $W=U1_A$, the covariance of the two increasing functions $W$ and
$W^2$ is nonnegative, whence
$\mathbb EW\,\mathbb EW^2\leq\mathbb EW^3$.  Also, if
$p=\mathbb P(A^c)$, then
\begin{equation*}
 m_2p\leq\mathbb EU^2p
 \leq2\mathbb E(U^2;A^c),
\end{equation*}
because $\mathbb E(U^2;A)\leq1-p$, $p(1-p)\leq p$, and
$p\leq\mathbb E(U^2;A^c)$.  These observations bound the preceding
display by $Cd(X)$ and prove the first assertion.

For the second assertion, $Q_\ell^2\leq2X_\ell^4+2m_2^2$.  On $A$,
$U^4\leq U^3$.  On $A^c$, the functions
$|x_\ell|^4\exp(\lambda^\top x-\theta^\top x^{\circ2})$ are bounded
uniformly over the stated compact parameter set.  Finally, writing
$a=\mathbb E(U^2;A^c)$ and $b=\mathbb E(U^2;A)$, Lyapunov's inequality
gives
\begin{equation*}
 m_2^2\leq(a+b)^2
 \leq2a^2+2\{\mathbb E(U^3;A)\}^{4/3}
 \leq C d(X)\{1+d(X)\}.
\end{equation*}
Combining the bounds on $A$ and $A^c$ proves the second assertion.
\end{proof}

\begin{lemma}[Non-asymptotic bound for self-normalized triangular arrays]
\label{lem:fixed_dim_triangular_array}
Fix $k\geq1$ and $2<r\leq3$.  For each $n$, let
$\xi_{n1},\ldots,\xi_{nN_n}$ be independent, mean-zero random vectors in
$\mathbb R^k$.  Suppose that
\begin{equation}
\label{eq:triangular_array_variance}
 \sum_{i=1}^{N_n}\mathbb E\xi_{ni\ell}^2=1,
 \qquad 1\leq\ell\leq k,
\end{equation}
and put
\begin{equation}
\label{eq:triangular_array_beta}
 \beta_n=\max_{1\leq\ell\leq k}
 \sum_{i=1}^{N_n}\mathbb E|\xi_{ni\ell}|^r.
\end{equation}
Let $R_n=\operatorname{Cov}(\sum_i\xi_{ni})$, and assume
\begin{equation}
\label{eq:triangular_array_geometry}
 \lambda_{\min}(R_n)\geq\lambda_0>0,
 \qquad R_n^{-1}1_k\geq\omega_0 1_k.
\end{equation}
Define
\begin{equation*}
 S_{n\ell}=\sum_{i=1}^{N_n}\xi_{ni\ell},\qquad
 V_{n\ell}^2=\sum_{i=1}^{N_n}\xi_{ni\ell}^2,\qquad
 L_{n\ell}=S_{n\ell}/V_{n\ell}.
\end{equation*}
We set $L_{n\ell}=0$ on $\{V_{n\ell}=0\}$.
Put $\alpha_{k,r}=2/(k+r+2)$. 
There are constants $c,C>0$, depending only on
$(k,r,\lambda_0,\omega_0)$, such that, for $x\geq0$, if
$\beta_n\leq c$ and
\begin{equation}
\label{eq:triangular_array_smallness}
 (1+x)^r\beta_n\leq c,
\end{equation}
then
\begin{equation}
\label{eq:triangular_array_fixed_dim_bound}
 \Bigg|
 \frac{\mathbb P(\min_{1\leq\ell\leq k}L_{n\ell}>x)}
      {\mathbb P(\min_{1\leq\ell\leq k}Z_\ell^{R_n}>x)}-1
 \Bigg|
 \leq C\Bigl\{(1+x)^r\beta_n
             +(1+x)\beta_n^{1/r}+\beta_n^{\alpha_{k,r}}\Bigr\}.
\end{equation}
Consequently, if $\beta_n=O(n^{1-r/2})$, then, for every sequence
$x_n=o(n^{1/2-1/r})$,
\begin{equation}
\label{eq:triangular_array_fixed_dim_extended}
 \sup_{-1\leq x\leq x_n}
 \Bigg|
 \frac{\mathbb P(\min_{1\leq\ell\leq k}L_{n\ell}>x)}
      {\mathbb P(\min_{1\leq\ell\leq k}Z_\ell^{R_n}>x)}-1
 \Bigg|\longrightarrow0.
\end{equation}
\end{lemma}

\begin{proof}
Suppress the first subscript $n$, write $\tau=r-2$, and put
$\lambda=R_n^{-1}1_k$.  From \eqref{eq:triangular_array_geometry},
\begin{equation}
\label{eq:triangular_lambda_bounds}
 \omega_0\leq\lambda_\ell\leq k/\lambda_0,
 \qquad
 \lVert\lambda\rVert_1+\lVert\lambda^{\circ(-1)}\rVert_\infty\leq C.
\end{equation}
Moreover,
\begin{equation}
\label{eq:triangular_vector_moment}
\sum_i\mathbb E\lVert\xi_{ni}\rVert_\infty^r
 \leq\sum_{\ell=1}^k\sum_i\mathbb E|\xi_{ni\ell}|^r
\leq k\beta_n.
\end{equation}
For later use, set
\begin{equation*}
 q_i=\mathbb E\lVert\xi_{ni}\rVert_\infty^r,
 \qquad m_i=\mathbb E\lVert\xi_{ni}\rVert_\infty^2,
 \qquad \kappa_n=\sum_i m_i^2.
\end{equation*}
By Lyapunov's inequality and the coordinatewise variance normalization,
\begin{equation}
\label{eq:triangular_kappa_bound}
 \sum_iq_i\leq k\beta_n,
 \qquad \sum_im_i\leq k,
 \qquad
 \kappa_n\leq\sum_iq_i^{4/r}
 \leq\left(\sum_iq_i\right)^{4/r}
 \leq C_k\beta_n^{4/r}.
\end{equation}
The last inequality uses $4/r>1$. 
Consider first $x\geq C_0$.  Set $\zeta_i=x\xi_{ni}$,
$\eta_i=\zeta_i-\zeta_i^{\circ2}/2$, and
\begin{equation*}
 d_i=\mathbb E\bigl(\lVert\zeta_i\rVert_\infty^2;
                     \lVert\zeta_i\rVert_\infty>1\bigr)
     +\mathbb E\bigl(\lVert\zeta_i\rVert_\infty^3;
                     \lVert\zeta_i\rVert_\infty\leq1\bigr).
\end{equation*}
Since $2<r\leq3$,
\begin{equation}
\label{eq:triangular_di_sum}
 d_i\leq x^rq_i,\qquad d_i\leq x^2m_i,
 \qquad
 \sum_i d_i\leq
 \sum_i\mathbb E\lVert\zeta_i\rVert_\infty^r
 \leq kx^r\beta_n.
\end{equation}
Lemmas~6.1--6.3 of \cite{qiu2025self} are pointwise inequalities for one
random vector and apply to each $\zeta_i$.  With
\begin{equation*}
 a_i=\frac12\mathbb E\bigl\{(\lambda^\top\zeta_i)^2
                 -\lambda^\top\zeta_i^{\circ2}\bigr\},
 \qquad M_i=\mathbb E e^{\lambda^\top\eta_i},
\end{equation*}
they give $M_i=1+a_i+O(d_i)$.  The normalization and
$R_n\lambda=1_k$ imply the exact cancellation
\begin{equation}
\label{eq:triangular_ai_cancel}
 \sum_i a_i
 =\frac{x^2}{2}\bigl\{\lambda^\top R_n\lambda
                         -\lambda^\top1_k\bigr\}=0.
\end{equation}
Also,
\begin{equation}
\label{eq:triangular_ai_square}
 |a_i|\leq Cx^2\mathbb E\lVert\xi_{ni}\rVert_\infty^2,
 \qquad
 \sum_i(|a_i|+d_i)^2
 \leq Cx^4\kappa_n\leq Cx^r\beta_n,
\end{equation}
where the last inequality follows from
\eqref{eq:triangular_kappa_bound} and
$x^4\beta_n^{4/r}=(x^r\beta_n)^{4/r}\leq x^r\beta_n$.
Equations \eqref{eq:triangular_di_sum}--\eqref{eq:triangular_ai_square},
the expansion $\log(1+s)=s+O(s^2)$, and
\eqref{eq:triangular_array_smallness} yield
\begin{equation}
\label{eq:triangular_tilt_mgf}
 \prod_iM_i=\exp\{O(A_n(x))\},
 \qquad A_n(x)=x^r\beta_n.
\end{equation}

Tilt the variables independently, with the $i$th tilted law having
density $e^{\lambda^\top\eta_i}/M_i$.  The first- and second-moment
parts of Lemma~6.2 in \cite{qiu2025self} apply separately to every row.
Moreover, the preceding bounds and the smallness assumption imply
\begin{equation*}
 M_i^{-1}=1+O(|a_i|+d_i),
 \qquad \frac12\leq M_i\leq\frac32.
\end{equation*}
Consequently,
\begin{align}
 \widehat\mu_n
 &:=\sum_i\mathbb E_{\!\widehat{\mathbb P}}\eta_i
   =\frac{x^2}{2}1_k+O\{A_n(x)\}1_k,
 \label{eq:triangular_tilt_mean}\\
 \widehat\Sigma_n
 &:=\sum_i\operatorname{Var}_{\!\widehat{\mathbb P}}(\eta_i)
   =x^2R_n+O\{A_n(x)\}1_k1_k^\top.
 \label{eq:triangular_tilt_covariance}
\end{align}
For the first display, the leading terms before division by $M_i$ sum
exactly to
\begin{equation*}
 x^2\bigl\{R_n\lambda-1_k/2\bigr\}=x^2 1_k/2.
\end{equation*}
Indeed, the error in the tilted mean caused by division by $M_i$ is at most
\begin{equation*}
 C\sum_i(x^2m_i+d_i)(|a_i|+d_i)+C\sum_i d_i
 \leq C\Big(x^4\kappa_n+\sum_i d_i\Big)
 \leq C A_n(x).
\end{equation*}
For the second moment, equation~(6.3) of \cite{qiu2025self} gives the leading
sum $x^2R_n$, and the identical denominator calculation gives an
$O\{A_n(x)\}$ entrywise remainder.  Equation~(6.5), summed over $i$,
shows that the outer products of the individual tilted means have total
operator norm at most $C\sum_i d_i\leq CA_n(x)$.  Subtracting these
outer products proves \eqref{eq:triangular_tilt_covariance}.

Finally, split according to $\lVert\zeta_i\rVert_\infty\leq1$.  On this
event, $\lVert\eta_i\rVert_\infty^r e^{\lambda^\top\eta_i}
\leq C\lVert\zeta_i\rVert_\infty^r$; on its complement, the negative
quadratic term makes the exponential times every fixed polynomial
bounded, and its expectation is at most
$C\mathbb P(\lVert\zeta_i\rVert_\infty>1)\leq Cx^rq_i$.
Since $M_i\geq1/2$, Jensen's inequality then gives
\begin{equation}
\label{eq:triangular_tilt_lyapunov}
 \sum_i\mathbb E_{\!\widehat{\mathbb P}}
 \lVert\eta_i-\mathbb E_{\!\widehat{\mathbb P}}\eta_i\rVert_\infty^r
 \leq Cx^r\beta_n.
\end{equation}

We next supply the conjugate-integral step explicitly.  Fix
$0\leq e\leq1/4$, put $a=x^2/2-e$, and write
\begin{equation*}
 \iota=a1_k-\widehat\mu_n,
 \qquad B_n(x,e)=A_n(x)+e.
\end{equation*}
By \eqref{eq:triangular_tilt_mean},
$\lVert\iota\rVert_\infty\leq CB_n(x,e)$.  Let $\widehat F$ denote the
law of
\begin{equation*}
 \sum_i\{\eta_i-\mathbb E_{\!\widehat{\mathbb P}}\eta_i\},
\end{equation*}
and let $\widehat G=N(0,\widehat\Sigma_n)$.  Independence under the
product tilted law gives the identity
\begin{align}
 &\mathbb P\Bigl(\min_{\ell\leq k}\sum_i\eta_{i\ell}>a\Bigr)
  =\Big(\prod_iM_i\Big)e^{-\lambda^\top\widehat\mu_n}(I+J),
 \label{eq:triangular_change_measure}\\
 I&=\int_{t>\iota}e^{-\lambda^\top t}\widehat G(dt),
 \qquad
 J=\int_{t>\iota}e^{-\lambda^\top t}
                  (\widehat F-\widehat G)(dt).
 \label{eq:triangular_I_J}
\end{align}
To evaluate the main term, put $\Sigma_0=x^2R_n$ and
\begin{equation*}
 I_0=\int_{t>0}e^{-\lambda^\top t}N(0,\Sigma_0)(dt).
\end{equation*}
Completing the square and using $R_n\lambda=1_k$ yield
\begin{equation}
\label{eq:triangular_ideal_conjugate_identity}
 e^{-x^2\lambda^\top1_k/2}I_0
 =\mathbb P\Big(\min_{\ell\leq k}Z_\ell^{R_n}>x\Big).
\end{equation}
Equivalently,
\begin{equation*}
 I_0=\frac1{(2\pi)^{k/2}x^k\det(R_n)^{1/2}}
 \int_{\mathbb R_+^k}
 e^{-\lambda^\top u-u^\top R_n^{-1}u/(2x^2)}\,du,
\end{equation*}
and hence $c x^{-k}\leq I_0\leq Cx^{-k}$.

Write $E_n=\widehat\Sigma_n-x^2R_n$.  Since
$\lVert E_n\rVert_{\mathrm{op}}\leq CA_n(x)$ and $x\geq C_0$,
the resolvent identity and the mean-value formula for the determinant
give
\begin{equation*}
 \lVert\widehat\Sigma_n^{-1}-\Sigma_0^{-1}\rVert_{\mathrm{op}}
 \leq CA_n(x)x^{-4},
 \qquad
 \bigg|\frac{\det(\widehat\Sigma_n)}{\det(\Sigma_0)}-1\bigg|
 \leq CA_n(x)x^{-2}.
\end{equation*}
We compare the integrals by differentiating along a positive-definite
path, which avoids exponentiating an absolute quadratic perturbation. For $0\leq s\leq1$, set
\begin{equation*}
 \Sigma_s=\Sigma_0+sE_n,\qquad \iota_s=s\iota,
\end{equation*}
and, after the change of variables $t=\iota_s+u$, define
\begin{equation*}
 F(s)=\int_{u>0}e^{-\lambda^\top(\iota_s+u)}
       \phi_{\Sigma_s}(\iota_s+u)\,du.
\end{equation*}
Thus $F(0)=I_0$ and $F(1)=I$.  If the smallness constant is chosen
appropriately, every eigenvalue of $\Sigma_s$ lies between $cx^2$ and
$Cx^2$.  Logarithmic differentiation of the integrand gives
\begin{align*}
 -\lambda^\top\iota
 -\frac12\operatorname{tr}(\Sigma_s^{-1}E_n)
 -\iota^\top\Sigma_s^{-1}(u+s\iota)
 +\frac12(u+s\iota)^\top
   \Sigma_s^{-1}E_n\Sigma_s^{-1}(u+s\iota).
\end{align*}
Its absolute value is at most
\begin{equation*}
 C\left[B_n(x,e)+A_n(x)x^{-2}
   +B_n(x,e)x^{-2}\{\lVert u\rVert+B_n(x,e)\}
   +A_n(x)x^{-4}\{\lVert u\rVert+B_n(x,e)\}^2\right].
\end{equation*}
Moreover, the undifferentiated integrand is bounded by
$Cx^{-k}\exp(-\omega_0\lVert u\rVert_1)$, because its Gaussian
exponential is at most one and $e^{-\lambda^\top\iota_s}\leq C$. The resulting polynomial envelope is integrable on $\mathbb R_+^k$.  Differentiation under the integral and integration over $s\in[0,1]$ therefore give
$|I-I_0|\leq Cx^{-k}B_n(x,e)$.  Since $I_0\asymp x^{-k}$, we obtain
\begin{equation}
\label{eq:triangular_I_perturbation}
 I=I_0\{1+O(B_n(x,e))\}.
\end{equation}
Combining \eqref{eq:triangular_tilt_mgf},
\eqref{eq:triangular_tilt_mean},
\eqref{eq:triangular_ideal_conjugate_identity}, and
\eqref{eq:triangular_I_perturbation}, the contribution of $I$ to
\eqref{eq:triangular_change_measure} equals the Gaussian orthant
probability times $1+O\{A_n(x)+e\}$.

It remains to bound $J$.  Put $s_0=\lambda^\top\iota$, and, for
$s\geq s_0$, define the bounded simplex
\begin{equation*}
 \mathcal S_s=\{y\in\mathbb R^k:y>\iota/x,
                         \ \lambda^\top y\leq s/x\}.
\end{equation*}
The layer-cake identity
$e^{-\lambda^\top t}=\int_{\lambda^\top t}^{\infty}e^{-s}\,ds$
and Fubini's theorem for the finite signed measure
$\widehat F-\widehat G$ give
\begin{equation}
\label{eq:triangular_layer_cake}
 J=\int_{s_0}^{\infty}e^{-s}
 \{\widehat F(x\mathcal S_s)-\widehat G(x\mathcal S_s)\}\,ds.
\end{equation}
Apply Lemma~\ref{lem:independent_row_integral_BE} to the centered
tilted sum divided by $x$.  By
\eqref{eq:triangular_tilt_lyapunov}, its Lyapunov quantity is at most
$C\beta_n$, and its smoothing width is at most
\begin{equation*}
 C\{\beta_n^{1/r}+\beta_n^{1/(r-2)}\}
 \leq C\beta_n^{1/r}=:h_n.
\end{equation*}
Here the eigenvalues of $\widehat\Sigma_n/x^2$ are bounded above and
below uniformly, and
$xh_n\leq Cx\beta_n^{1/r}\leq Cc^{1/r}$.  After translating
$\mathcal S_s$ by $-\iota/x$, its axial edge lengths are
$(s-s_0)/(x\lambda_j)$.  Therefore its $Ch_n$-parallel set satisfies
\begin{align*}
 S\{(\mathcal S_s)_{Ch_n}\}
 &\leq Cx^{-(k-1)}(1+s-s_0)^{k-1},\\
 V\{(\mathcal S_s)_{Ch_n}\}
 &\leq Cx^{-k}(1+s-s_0)^k.
\end{align*}
Inserting these bounds into
\eqref{eq:independent_row_integral_BE} and then
\eqref{eq:triangular_layer_cake}, and using
$|s_0|\leq CB_n(x,e)$, yields
\begin{equation*}
 |J|\leq C\{\beta_n^{1/r}x^{-(k-1)}+\beta_nx^{-k}\}.
\end{equation*}
Since $I_0\asymp x^{-k}$, the relative contribution of $J$ is at most
$C\{x\beta_n^{1/r}+\beta_n\}$.  We have proved
\begin{equation}
\label{eq:triangular_conjugate_bound}
 \Bigg|
 \frac{\mathbb P\bigl(\min_\ell\sum_i\eta_{i\ell}>x^2/2-e\bigr)}
      {\mathbb P\big(\min_\ell Z_\ell^{R_n}>x\big)}-1
 \Bigg|
 \leq C\bigl\{A_n(x)+x\beta_n^{1/r}+e\bigr\},
\end{equation}
all constants are uniform by \eqref{eq:triangular_lambda_bounds} and the eigenvalue lower bound. It remains to pass from the quadratic conjugate statistic to the
self-normalized vector. Put $D_{n\ell}=x^2(V_{n\ell}^2-1)^2$ and
$e_n=\beta_n^{\alpha_{k,r}}/4$.  Since
\begin{equation*}
 V\leq\frac{1+V^2}{2},
 \qquad
 V\geq1+\frac{V^2-1}{2}-(V^2-1)^2,
 \qquad V\geq0,
\end{equation*}
the identity
$\sum_i\eta_{i\ell}=xS_{n\ell}-x^2V_{n\ell}^2/2$ gives the
coordinatewise inclusions
\begin{equation}
\label{eq:triangular_deterministic_quadratic_inclusions}
 \bigg\{\sum_i\eta_{i\ell}>\frac{x^2}{2}\bigg\}
 \subseteq\{L_{n\ell}>x\}
 \subseteq
 \bigg\{\sum_i\eta_{i\ell}+D_{n\ell}>\frac{x^2}{2}\bigg\}.
\end{equation}
Indeed, the first inequality above turns the left event into
$S_{n\ell}>x(1+V_{n\ell}^2)/2\geq xV_{n\ell}$; the second inequality
gives the reverse implication with the additive $D_{n\ell}$ term.
These are the inclusions (5.1), (5.4), and (5.6) of
\cite{qiu2025self}, now written in the present rowwise notation. Also, the
von Bahr--Esseen inequality gives
\begin{equation}
\label{eq:triangular_quadratic_moment}
 \mathbb E\Bigl|\sum_i
   (\xi_{ni\ell}^2-\mathbb E\xi_{ni\ell}^2)\Bigr|^{r/2}
 \leq C\sum_i\mathbb E|\xi_{ni\ell}|^r
 \leq C\beta_n.
\end{equation}
We next give the details for controlling the normalizer $V_{nl}$. They
are needed because Propositions~5.3--5.4 of \cite{qiu2025self} are
written only for i.i.d. summands.  Fix $M=4(k/\lambda_0)^{1/2}$. For a partition
$\mathcal J=(J_0,J_1,J_2)$ of $\{1,\ldots,k\}$, let
\begin{equation*}
 \theta_\ell=\frac{\lambda_\ell}{2}
 \{1_{\{\ell\in J_0\}}+M^{-1}1_{\{\ell\in J_1\}}
                      +4 \cdot 1_{\{\ell\in J_2\}}\},
\end{equation*}
as in equation~(6.19) of \cite{qiu2025self}, and put
$G_i=\lambda^\top\zeta_i-\theta^\top\zeta_i^{\circ2}$,
$K_i=\mathbb Ee^{G_i}$, and
$Q_{i\ell}=\zeta_{i\ell}^2-\mathbb E\zeta_{i\ell}^2$.
Lemma~6.1 of \cite{qiu2025self} and
Lemma~\ref{lem:uniform_quadratic_tilt} give
\begin{align}
 &\prod_iK_i
 =\exp\Biggl[x^2\biggl\{\frac12\lambda^\top R_n\lambda
                         -\theta^\top1_k\biggr\}+O\{A_n(x)\}\Biggr],
 \label{eq:triangular_theta_product}\\
 &\sum_i\frac{\mathbb E(Q_{i\ell}^2e^{G_i})}{K_i}
 +\Biggl\{\sum_i\frac{\mathbb E(Q_{i\ell}e^{G_i})}{K_i}\Biggr\}^2
 \leq Cx^r\beta_n.
 \label{eq:triangular_tilted_Q_bound}
\end{align}
Indeed, the leading quadratic terms in the logarithm in the first
display sum exactly to the displayed exponent, the sum of their
squares is at most $Cx^4\kappa_n\leq CA_n(x)$ by the argument in
\eqref{eq:triangular_ai_square}, and all truncated remainders sum to
$Cx^r\beta_n$ by \eqref{eq:triangular_di_sum}. For the second display,
notice that the possible coordinates of $\theta$ are
$\lambda_\ell/2$, $\lambda_\ell/(2M)$, and $2\lambda_\ell$; they lie,
together with the coordinates of $\lambda$, in fixed compact subsets
of $(0,\infty)$.  Also $d_i\leq1$ after the constant in
\eqref{eq:triangular_array_smallness} is decreased.  Hence
Lemma~\ref{lem:uniform_quadratic_tilt}, $K_i\geq1/2$, and
$\sum_i d_i\leq CA_n(x)$ imply
\begin{equation*}
 \sum_i\frac{\mathbb E(Q_{i\ell}^2e^{G_i})}{K_i}
 \leq CA_n(x),
 \qquad
 \left|\sum_i\frac{\mathbb E(Q_{i\ell}e^{G_i})}{K_i}\right|^2
 \leq C A_n(x)^2\leq CA_n(x).
\end{equation*}
Thus
\begin{equation*}
 \frac{\mathbb E\bigl[(\sum_iQ_{i\ell})^2e^{\sum_iG_i}\bigr]}
      {\mathbb Ee^{\sum_iG_i}}
 \leq Cx^r\beta_n.
\end{equation*}

Partition according to whether each $V_{n\ell}$ lies in
\begin{equation*}
 I_0=[v_-,v_+],\qquad I_1=(v_+,M],\qquad I_2=(0,v_-),
 \qquad v_\pm=(1\pm e_n^{1/2}/x)^{1/2},
\end{equation*}
at least one coordinate is outside $I_0$ on
$\max_\ell D_{n\ell}>e_n$. Fix one such coordinate $\ell$ and one
partition event $V_{nj}\in I_s$ for $j\in J_s$.  Since
$\min_jL_{nj}>x$ implies
$\sum_i\zeta_{ij}>x^2V_{nj}$, on this event
\begin{equation*}
 \sum_iG_i
 >x^2\sum_{s=0}^2\sum_{j\in J_s}
       \inf_{v\in I_s}(\lambda_jv-\theta_jv^2).
\end{equation*}
Moreover, $D_{n\ell}>e_n$ is equivalent to
$(\sum_iQ_{i\ell})^2>x^2e_n$.  Exponential Markov's inequality,
\eqref{eq:triangular_theta_product}, and
\eqref{eq:triangular_tilted_Q_bound} therefore show that the probability
of this partition event is at most
\begin{equation*}
 C\frac{\beta_n}{e_n}x^{r-2}
 \exp\biggl\{-\frac{x^2}{2}1_k^\top R_n^{-1}1_k
                    -cx e_n^{1/2}
                    +CA_n(x)\biggr\},
\end{equation*}
once the endpoint exponents below are inserted. Notice that
$x^2D_{n\ell}=(\sum_iQ_{i\ell})^2$, which explains the factor
$x^{r-2}\beta_n/e_n$. 
For a coordinate $j\in J_s$, let
\begin{equation*}
 E_{j,s}=x^2\biggl\{\frac{\lambda_j}{2}-\theta_j
 -\inf_{v\in I_s}(\lambda_jv-\theta_jv^2)\biggr\}.
\end{equation*}
The infimum over the numerator $u$ subject to $u/v>x$ is attained in
the limit at $u=xv$, which gives this expression. Uniformly in $j$,
the expansions $v_\pm=1\pm e_n^{1/2}/(2x)+O(e_n/x^2)$ yield
\begin{align*}
 E_{j,0}&\leq-\frac{\lambda_jx^2}{2}+Ce_n,\\
 E_{j,1}&\leq-\frac{\lambda_jx^2}{2}
             -cxe_n^{1/2}+Ce_n,\\
 E_{j,2}&\leq-\frac{\lambda_jx^2}{2}
             -cxe_n^{1/2}+Ce_n.
\end{align*}
For example,
\begin{equation*}
 v_+-\frac{v_+^2}{2M}
 =1-\frac1{2M}+\frac{M-1}{2M}\frac{e_n^{1/2}}x
   +O(e_n/x^2),
\end{equation*}
while
\begin{equation*}
 -\frac32-v_-+2v_-^2
 =-\frac12-\frac{3e_n^{1/2}}{2x}+O(e_n/x^2).
\end{equation*}
Since some $J_1$ or $J_2$ is nonempty and
\eqref{eq:triangular_lambda_bounds} holds, summation gives the Gaussian
exponent $-x^2 1_k^\top R_n^{-1}1_k/2$ together with the additional
term $-cxe_n^{1/2}+Ce_n$. Increasing $C_0$ absorbs the last term into
the negative penalty. Thus the additional exponent is $-cxe_n^{1/2}$, this is the step for which the cutoff $e_n$ is chosen below. The orthant Mills
lower bound in Lemma~\ref{lem:Gaussian_orthant_stability} is a constant
multiple of $x^{-k}$ times
$\exp\{-x^2 1_k^\top R_n^{-1}1_k/2\}$, and
with $D=k+r-2$,
\begin{align*}
 \sup_{x\geq C_0}
 \frac{\beta_n}{e_n}x^D e^{-cxe_n^{1/2}}
 &\leq C\beta_ne_n^{-1-D/2}\\
 &=C\beta_n^{1-\alpha_{k,r}(k+r)/2}\\
 &=C\beta_n^{\alpha_{k,r}}.
\end{align*}
Summing the finitely many partitions proves the first bound \eqref{eq:triangular_bad_normalizer} below.

For the second bound, fix $\ell$ and use the truncations
\begin{equation*}
 \widetilde W_\ell=\sum_i\xi_{ni\ell}1_{\{x\xi_{ni\ell}\leq m\}},
 \qquad
 \overline V_\ell^2=\sum_i\xi_{ni\ell}^2
                         1_{\{|x\xi_{ni\ell}|\leq1\}},
\end{equation*}
where $2\log(m/2)=1+M^2/2$. Cauchy--Schwarz gives exactly the three-event
decomposition in equation~(6.26) of \cite{qiu2025self}. Taylor's
inequality and the row normalizations give, with
$z_i=x\xi_{ni\ell}$,
\begin{equation*}
 \mathbb E\exp\{(Mx/2)\widetilde W_\ell\}
 =\prod_i\mathbb E\exp\{(M/2)z_i1_{\{z_i\leq m\}}\}
 \leq\exp\{M^2x^2/8+Cx^r\beta_n\}.
\end{equation*}
Here the linear Taylor terms are nonpositive because
$\mathbb E\{z_i1_{\{z_i\leq m\}}\}
=-\mathbb E\{z_i1_{\{z_i>m\}}\}\leq0$, while the remainders sum to
$C\sum_i\mathbb E|z_i|^r\leq Cx^r\beta_n$. For completeness, write
\begin{equation*}
 H_i=\exp\{(M/2)z_i1_{\{z_i\leq m\}}\},\qquad
 K_i^{(m)}=\mathbb EH_i,
\end{equation*}
and put
\begin{equation*}
 B_i=\xi_{ni\ell}^2 1_{\{|z_i|\leq1\}},\qquad
 \mu_i=\mathbb EB_i.
\end{equation*}
Since $\mathbb Ez_i=0$, the inequality $e^u\geq1+u$ gives
\begin{equation*}
 K_i^{(m)}\geq1+\frac M2\mathbb E\{z_i1_{\{z_i\leq m\}}\}
 =1-\frac M2\mathbb E\{z_i1_{\{z_i>m\}}\}
 \geq1-C\mathbb E|z_i|^r\geq\frac12,
\end{equation*}
after decreasing the constant in
\eqref{eq:triangular_array_smallness}; also
$K_i^{(m)}\leq e^{Mm/2}$.  On $\{|z_i|\leq1\}$,
$|H_i-1|\leq C|z_i|$, whereas on its complement $|H_i-1|\leq C$.
If $W_i=|z_i|1_{\{|z_i|\leq1\}}$, the covariance inequality for the
increasing functions $W_i$ and $W_i^2$ gives
$\mathbb EW_i\,\mathbb EW_i^2\leq\mathbb EW_i^3$.  Consequently,
\begin{align*}
 \Bigg|\frac{\mathbb E\{(B_i-\mu_i)H_i\}}{K_i^{(m)}}\Bigg|
 &=\Bigg|\frac{\mathbb E\{(B_i-\mu_i)(H_i-1)\}}{K_i^{(m)}}\Bigg|
 \leq Cx^{-2}\mathbb E|z_i|^r,\\
 \frac{\mathbb E\{(B_i-\mu_i)^2H_i\}}{K_i^{(m)}}
 &\leq Cx^{-4}\mathbb E|z_i|^r.
\end{align*}
Here the second bound also uses
$(\mathbb EW_i^2)^2\leq\mathbb EW_i^4\leq\mathbb E|z_i|^r$.
Independence now yields
\begin{align*}
 &\mathbb E\bigg[\Big\{\sum_i(B_i-\mu_i)\Big\}^2
                         \prod_iH_i\bigg]\\
 &\quad\leq\bigg(\prod_iK_i^{(m)}\bigg)
 \bigg[ Cx^{-4}\sum_i\mathbb E|z_i|^r
       +C\Big\{x^{-2}\sum_i\mathbb E|z_i|^r\Big\}^2\bigg]\\
 &\quad\leq Cx^{r-4}\beta_n
       \exp\{M^2x^2/8+Cx^r\beta_n\},
\end{align*}
where the last step uses $x^r\beta_n\leq c$.

For the first event in (6.26) of \cite{qiu2025self}, center each term in
$\overline V_\ell^2$.  Expanding the squared centered sum under the
product exponential weight, using independence, gives
\begin{equation*}
 \mathbb E\bigg[\{\overline V_\ell^2-
             \mathbb E\overline V_\ell^2\}^2
             e^{(Mx/2)\widetilde W_\ell}\bigg]
 \leq Cx^{r-4}\beta_n
       e^{M^2x^2/8+Cx^r\beta_n}.
\end{equation*}
Since $\mathbb E\overline V_\ell^2\leq1$, exponential Markov's
inequality gives the first probability below.  For the second event, the same
weighted Markov argument uses
\begin{equation*}
 \sum_i\mathbb E\{\xi_{ni\ell}^2; |z_i|>1\}
 \leq x^{r-2}\beta_n.
\end{equation*}

For the third event, Cauchy--Schwarz reduces it to
$\sum_i1_{\{z_i>m\}}>x^2/4$.  For any $s>0$, differentiating the
product moment generating function of these indicators gives
\begin{align*}
 \mathbb P\bigg(\sum_i1_{\{z_i>m\}}>x^2/4\bigg)
 &\leq \frac{4e^s}{x^2e^{sx^2/4}}
       \sum_i\mathbb P(z_i>m)
       \prod_{j\ne i}\{1+(e^s-1)\mathbb P(z_j>m)\}\\
 &\leq Cx^{r-2}\beta_n
       \exp\{s+e^sx^r\beta_n/m^r-sx^2/4\}.
\end{align*}
Taking $s=2\log(m/2)=1+M^2/2$ and decreasing the smallness constant
if needed yields the third probability.  Altogether, the three terms
in (6.26) are bounded, respectively, by
\begin{equation*}
 Cx^{r-4}\beta_ne^{-M^2x^2/8+Cx^r\beta_n},\qquad
 Cx^{r-2}\beta_ne^{-M^2x^2/8+Cx^r\beta_n},\qquad
 Cx^{r-2}\beta_ne^{-M^2x^2/8}.
\end{equation*}
These are equations~(6.27)--(6.29) of \cite{qiu2025self} with each identical-row moment sum replaced by its independent-row counterpart, every factorization used
above follows from independence alone. A union bound over $\ell$, the same Gaussian Mills lower bound, and $M=4(k/\lambda_0)^{1/2}$ prove the second bound \eqref{eq:triangular_large_normalizer} below:
\begin{align}
 \frac{\mathbb P(\min_\ell L_{n\ell}>x,
        \max_\ell D_{n\ell}>e_n,
        \max_\ell V_{n\ell}\leq M)}
      {\mathbb P(\min_\ell Z_\ell^{R_n}>x)}
 &\leq C\bigl\{A_n(x)+\beta_n^{\alpha_{k,r}}\bigr\},
 \label{eq:triangular_bad_normalizer}\\
 \frac{\mathbb P(\min_\ell L_{n\ell}>x,
        \max_\ell V_{n\ell}>M)}
      {\mathbb P(\min_\ell Z_\ell^{R_n}>x)}
 &\leq C\bigl\{A_n(x)+\beta_n\bigr\},
 \label{eq:triangular_large_normalizer}
\end{align}
where $M=4(k/\lambda_0)^{1/2}$. Combining these estimates with
\eqref{eq:triangular_conjugate_bound}, used with
$e=e_n=\beta_n^{\alpha_{k,r}}/4$, proves
\eqref{eq:triangular_array_fixed_dim_bound} for $x\geq C_0$.

It remains to treat the compact interval $-1\leq x\leq C_0$. Put
$Q_{n\ell}=V_{n\ell}^2-1$, $\epsilon_n=\beta_n^{1/r}$, and
$v_{n,\pm}=(1\pm\epsilon_n)^{1/2}$. By
\eqref{eq:triangular_quadratic_moment}
and Markov's inequality,
\begin{equation*}
 \mathbb P\Big(\max_{\ell\leq k}|Q_{n\ell}|>\epsilon_n\Big)
 \leq C\beta_n\epsilon_n^{-r/2}=C\beta_n^{1/2}.
\end{equation*}
On the complementary event, if $0\leq x\leq C_0$, then
\begin{align*}
 \big\{\min_\ell S_{n\ell}>xv_{n,+}\big\}
 \subseteq\big\{\min_\ell L_{n\ell}>x\big\}, \qquad \big\{\min_\ell L_{n\ell}>x\big\}
 \subseteq\big\{\min_\ell S_{n\ell}>xv_{n,-}\big\}.
\end{align*}
If $-1\leq x<0$, multiplication by $x$ reverses the two thresholds and
gives
\begin{equation*}
 \{\min_\ell S_{n\ell}>xv_{n,-}\}
 \subseteq\{\min_\ell L_{n\ell}>x\}
 \subseteq\{\min_\ell S_{n\ell}>xv_{n,+}\}.
\end{equation*}
In both cases, the two thresholds differ from $x$ by at most
$C\epsilon_n$. We next verify the fixed-dimensional Lyapunov bound for rectangles:
\begin{equation*}
 \sup_{t\in\mathbb R^k}
 \Bigl|\mathbb P(S_n\leq t)-\mathbb P(Z^{R_n}\leq t)\Bigr|
 \leq C\beta_n.
\end{equation*}
For this purpose, set
\begin{equation*}
 U_i=\xi_{ni}1_{\{\lVert\xi_{ni}\rVert_\infty\leq1\}},
 \qquad b_i=\mathbb EU_i,
 \qquad X_i^*=U_i-b_i.
\end{equation*}
The probability that any row is truncated and the deterministic shift
$b=\sum_i b_i$ are bounded by
\begin{equation*}
 \sum_i\mathbb P(\lVert\xi_{ni}\rVert_\infty>1)\leq C\beta_n,
 \qquad \lVert b\rVert\leq C\beta_n.
\end{equation*}
If $R_n^*=\sum_i\operatorname{Cov}(X_i^*)$, then direct expansion gives
\begin{equation*}
 \lVert R_n^*-R_n\rVert_{\mathrm{op}}\leq C\beta_n,
 \qquad
 \sum_i\mathbb E\lVert X_i^*\rVert^3\leq C\beta_n.
\end{equation*}
Indeed, on the truncation set the second moments are bounded by the
$r$th moments, while on its complement
$\lVert\xi_{ni}\rVert^3\leq C_k\lVert\xi_{ni}\rVert_\infty^r$;
the centering terms are controlled by Jensen's inequality. For small
$\beta_n$, $\lambda_{\min}(R_n^*)\geq\lambda_0/2$. Apply
Theorem~1.1 of \cite{raic2019multivariate} to
$(R_n^*)^{-1/2}X_i^*$ and convex orthants, it gives an $O(\beta_n)$
comparison with $N(0,R_n^*)$. Finally, the explicit Gaussian
Kullback--Leibler formula and Pinsker's inequality show that
$N(b,R_n^*)$ and $N(0,R_n)$ have total-variation distance
$O(\beta_n)$, because $\lVert b\rVert$ and
$\lVert R_n^*-R_n\rVert_{\mathrm{op}}$ are $O(\beta_n)$ and both
covariance matrices have eigenvalues uniformly bounded away from zero.
This proves the displayed rectangle bound.

A union bound over the $k$ Gaussian boundary strips bounds either
threshold shift by $C \cdot \epsilon_n$. Hence the absolute error is at most
$C(\beta_n^{1/r}+\beta_n^{1/2}+\beta_n)$, and the Gaussian orthant
probability is bounded below uniformly on $[-1,C_0]$ by
Lemma~\ref{lem:Gaussian_orthant_stability} and monotonicity. This proves
the relative bound on the compact interval because
$\alpha_{k,r}\leq1/r<1/2$. Finally, if
$\beta_n=O(n^{1-r/2})$, then all terms on the right-hand side of
\eqref{eq:triangular_array_fixed_dim_bound} vanish uniformly for
$0\leq x\leq x_n=o(n^{1/2-1/r})$, and the compact argument just given also
covers $-1\leq x<0$. This proves
\eqref{eq:triangular_array_fixed_dim_extended}.
\end{proof}

\begin{lemma}[One-sample U-statistic approximation]
\label{lem:fixed_dim_one_sample_U_general_R}
Assume Conditions~\textup{(B.1)}--\textup{(B.2)}.  Fix $k\geq1$ and
indices $j_1<\cdots<j_k$.  For signs
$\varepsilon_1,\ldots,\varepsilon_k$, let
\begin{equation*}
 R_{J,\varepsilon}
 =D_\varepsilon R_h(J)D_\varepsilon,
 \qquad
 D_\varepsilon=\operatorname{diag}(\varepsilon_1,\ldots,\varepsilon_k).
\end{equation*}
Assume that, uniformly over the selected indices and signs,
\begin{equation}
\label{eq:fixed_dim_one_sample_geometry}
 \lambda_{\min}(R_{J,\varepsilon})\geq\lambda_0>0,
 \qquad
 R_{J,\varepsilon}^{-1}1_k\geq\omega_0 1_k.
\end{equation}
Then
\begin{equation}
\label{eq:fixed_dim_one_sample_U_general_R}
\Bigg|
\frac{\mathbb P(\min_{1\leq\ell\leq k}
       \varepsilon_\ell T_n^{(j_\ell)}>x)}
     {\mathbb P(\min_{1\leq\ell\leq k}
       Z_\ell^{R_{J,\varepsilon}}>x)}-1
\Bigg|\longrightarrow0
\end{equation}
uniformly for $0\leq x\ll n^{a_r}$ and uniformly over the selected coordinates and signs.
\end{lemma}

\begin{proof}
By scale invariance, replace each selected kernel by
$(h^{(j)}-\theta^{(j)})/\sigma^{(j)}$.  Conditions~\textup{(B.1)} and
\textup{(B.2)} remain uniform, and hence we may assume
$\mathbb Eh_1^{(j)}(X_1)=0$ and
$\mathbb E\{h_1^{(j)}(X_1)\}^2=1$.
For the selected signed projection, set
\begin{equation*}
 \xi_{i\ell}=n^{-1/2}\varepsilon_\ell
 h_1^{(j_\ell)}(X_i),\qquad 1\leq\ell\leq k.
\end{equation*}
Condition~\textup{(B.1)} implies
\begin{equation*}
 \max_{\ell\leq k}\sum_{i=1}^n\mathbb E|\xi_{i\ell}|^r
 \leq Cn^{1-r/2}.
\end{equation*}
Lemma~\ref{lem:fixed_dim_triangular_array} and
\eqref{eq:fixed_dim_one_sample_geometry} therefore give, for every
$x_n=o(n^{a_r})$,
\begin{equation}
\label{eq:one_sample_linear_fixed_dim_Qiu}
 \sup_{-1\leq y\leq x_n+1}
 \Bigg|
 \frac{\mathbb P(\min_{\ell\leq k}
  \varepsilon_\ell L_n^{(j_\ell)}>y)}
 {\mathbb P(\min_{\ell\leq k}Z_\ell^{R_{J,\varepsilon}}>y)}-1
 \Bigg|\longrightarrow0.
\end{equation}
Use the decomposition in Section~6 of \cite{shao2016cramer}:
\begin{equation}
\label{eq:one_sample_U_intermediate_general_R}
 T_n^{*(j)}
 =\frac{W_{n,j}+D_{1n}^{(j)}}
        {V_{n,j}\{1+D_{2n}^{(j)}\}^{1/2}},
 \qquad
 L_{n,j}=\frac{W_{n,j}}{V_{n,j}}.
\end{equation}
We spell out the good event extracted from that proof.  Let
$\mathcal G_{n,u}^{(j)}$ be the event in (6.15) of
\cite{shao2016cramer}, with $x=u$, and set
\begin{align*}
 \mathcal E_{n,u}^{(j)}=\mathcal G_{n,u}^{(j)}\cap
   \{|D_{1n}^{(j)}|/V_{n,j}\leq(4u)^{-1}\}, \qquad
 \mathcal A_{n,u}^{(j)} =\mathcal E_{n,u}^{(j)}\cap
   \{|D_{2n}^{(j)}|\leq(4u^2)^{-1}\}.
\end{align*}
Equation~(6.16) and Proposition~6.1, equation~(6.25) of \cite{shao2016cramer} give,
uniformly under Conditions~\textup{(B.1)}--\textup{(B.2)},
\begin{align*}
 &\mathbb P\{(\mathcal G_{n,u}^{(j)})^c\}
 \leq C(1+u)n^{1-r/2}\overline\Phi(u), \qquad\mathbb P\{\mathcal G_{n,u}^{(j)}\setminus
                   \mathcal E_{n,u}^{(j)}\}
 +\mathbb P\{\mathcal E_{n,u}^{(j)}\setminus
                   \mathcal A_{n,u}^{(j)}\}
 \leq Cu^2n^{-1/2}\overline\Phi(u).
\end{align*}
Consequently, there are constants $c,C>0$ such that, for
$1\leq u\leq cn^{a_r}$,
\begin{equation}
\label{eq:one_sample_U_bad_event}
 \mathbb P\{(\mathcal A_{n,u}^{(j)})^c\}
 \leq C\epsilon_n(u)\overline\Phi(u),
 \qquad
 \epsilon_n(u)
 =(1+u)^rn^{1-r/2}+(1+u)^3n^{-1/2}.
\end{equation}
On $\mathcal A_{n,u}^{(j)}$, its definition gives
\begin{equation}
\label{eq:one_sample_U_deterministic_sandwich_general_R}
 \{L_{n,j}>x+C/u\}
 \subseteq\{T_n^{*(j)}>x\}
 \subseteq\{L_{n,j}>x-C/u\}
\end{equation}
whenever $u\geq1+x$.  Indeed,
write $a=D_{1n}^{(j)}/V_{n,j}$ and $b=D_{2n}^{(j)}$.  Then
$T_n^{*(j)}>x$ is equivalent to
\begin{equation*}
 L_{n,j}>q:=x\sqrt{1+b}-a.
\end{equation*}
On $\mathcal A_{n,u}^{(j)}$, $|a|\leq(4u)^{-1}$ and
$|b|\leq(4u^2)^{-1}$.  Since $b>-1$ and $u\geq1+x$,
\begin{equation*}
 |q-x|
 \leq \frac{x|b|}{\sqrt{1+b}+1}+|a|
 \leq \frac{x}{4u^2}+\frac1{4u}
 \leq \frac1{2u}.
\end{equation*}
After increasing the fixed numerical constant $C$, this proves both
inclusions in \eqref{eq:one_sample_U_deterministic_sandwich_general_R}. Let
\begin{equation*}
 A_n=\frac{n^{a_r}}{1+x_n}\to\infty,
 \qquad B_n=A_n^{1/8},
 \qquad u_{n,x}=(1+x)B_n.
\end{equation*}
Then $u_{n,x}=o(n^{a_r})$ uniformly for $0\leq x\leq x_n$.  Since
$a_r\leq1/6$, we have
\begin{equation*}
 \sup_{0\leq x\leq x_n}\epsilon_n(u_{n,x})\to 0.
\end{equation*}
Moreover, $u_{n,x}/(1+x)=B_n\to\infty$.  The lower bound
\eqref{eq:multivariate_Mills_exact} and the univariate Mills bound imply
\begin{align*}
 \frac{\epsilon_n(u_{n,x})\overline\Phi(u_{n,x})}
 {\mathbb P(\min_{\ell\leq k}Z_\ell^{R_{J,\varepsilon}}>x)}
 \leq C\epsilon_n(u_{n,x})(1+x)^k 
 \exp\{C_k(1+x)^2-u_{n,x}^2/2\}=o(1)
\end{align*}
uniformly for $0\leq x\leq x_n$. A union bound over the fixed $k$
coordinates and \eqref{eq:one_sample_U_bad_event} therefore give
\begin{equation}
\label{eq:one_sample_bad_relative_general_R}
 \sup_{0\leq x\leq x_n}
 \frac{\mathbb P[\{\cap_{\ell=1}^k
 \mathcal A_{n,u_{n,x}}^{(j_\ell)}\}^c]}
 {\mathbb P(\min_{\ell\leq k}Z_\ell^{R_{J,\varepsilon}}>x)}
 \longrightarrow0.
\end{equation}

For each selected coordinate, apply the preceding construction to the
signed centered kernel
$\varepsilon_\ell\{h^{(j_\ell)}-\theta^{(j_\ell)}\}$. The linear terms
$W_{n,j_\ell}$, $D_{1n}^{(j_\ell)}$, and $T_n^{*(j_\ell)}$ acquire the
factor $\varepsilon_\ell$, whereas the quadratic normalizer and
$D_{2n}^{(j_\ell)}$ are unchanged. 
Thus \eqref{eq:one_sample_U_deterministic_sandwich_general_R} holds with
$L_{n,j_\ell}$ and $T_n^{*(j_\ell)}$ replaced by their signed versions.
Intersecting these signed sandwiches over the selected coordinates and using
\eqref{eq:one_sample_bad_relative_general_R}, we sandwich the numerator
with the corresponding probabilities for
$\min_\ell\varepsilon_\ell L_n^{(j_\ell)}$ at thresholds
$x+C/u_{n,x}$ and $x-C/u_{n,x}$.
Since $B_n\to\infty$, uniformly for $0\leq x\leq x_n$ and all
sufficiently large $n$,
\begin{equation*}
 -1\leq x-C/u_{n,x}\leq x+C/u_{n,x}\leq x_n+1.
\end{equation*}
Thus the compact negative-threshold extension in
\eqref{eq:triangular_array_fixed_dim_extended} controls both bounding
probabilities. Furthermore,
$(1+x)C/u_{n,x}\leq C/B_n\to0$, so
Lemma~\ref{lem:Gaussian_orthant_stability} shows that replacing $x$ by
$x\pm C/u_{n,x}$ changes the Gaussian denominator by a factor $1+o(1)$.
It follows that \eqref{eq:fixed_dim_one_sample_U_general_R} holds with
$T_n^{(j)}$ replaced by $T_n^{*(j)}$.

Finally, equations~(6.2)--(6.3) of \cite{shao2016cramer} give the exact
monotone transformation
\begin{equation}
\label{eq:one_sample_T_Tstar_general_R}
 \{\varepsilon_0 T_n^{(j)}>x\}
 = \Bigg\{\varepsilon T_n^{*(j)}>
 \frac{x}{\sqrt{1+\gamma_nx^2}}\Bigg\},
 \qquad
\gamma_n=\frac{m^2(n-1)}{(n-m)^2}=O(n^{-1}).
\end{equation}
The transformation $t\mapsto t/\sqrt{1-\gamma_nt^2}$ is odd and
strictly increasing on its natural domain, and its inverse is
$x\mapsto x/\sqrt{1+\gamma_nx^2}$.  Hence the event identity is exact
for both choices of $\varepsilon_0 \in \{-1,1 \}$.
Uniformly for $x\leq x_n$,
\begin{equation*}
 (1+x)\Bigg|x-\frac{x}{\sqrt{1+\gamma_nx^2}}\Bigg|
 \leq C\frac{(1+x_n)x_n^3}{n}=o(1),
\end{equation*}
because $a_r\leq1/6$. A final application of
Lemma~\ref{lem:Gaussian_orthant_stability} proves the lemma.
\end{proof}

\begin{lemma}[Two-sample U-statistic approximation]
\label{lem:fixed_dim_two_sample_U_general_R}
Assume Conditions~\textup{(C.1)}--\textup{(C.2)}.  Fix $k$ coordinates
$j_1<\cdots<j_k$ and signs $\varepsilon_1,\ldots,\varepsilon_k$, and put
\begin{equation*}
 R_{\bar n,J,\varepsilon}
 =D_\varepsilon R_{\bar n}(J)D_\varepsilon.
\end{equation*}
If, uniformly in $\bar n$, the selected indices, and the signs,
\begin{equation*}
 \lambda_{\min}(R_{\bar n,J,\varepsilon})\geq\lambda_0>0,
 \qquad
 R_{\bar n,J,\varepsilon}^{-1}1_k\geq\omega_0 1_k,
\end{equation*}
then
\begin{equation}
\label{eq:fixed_dim_two_sample_U_general_R}
\Bigg|
\frac{\mathbb P(\min_{\ell\leq k}
 \varepsilon_\ell T_{\bar n}^{(j_\ell)}>x)}
 {\mathbb P(\min_{\ell\leq k}
 Z_\ell^{R_{\bar n,J,\varepsilon}}>x)}-1
\Bigg|\longrightarrow0
\end{equation}
uniformly for $0\leq x\ll n^{a_r}$ and uniformly over the selected coordinates and signs.
\end{lemma}

\begin{proof}
Fix an arbitrary sequence $x_n=o(n^{a_r})$.
Define the normalized two-sample H\'ajek array by
\begin{equation*}
 \xi_{i,\ell}=\begin{cases}
 \displaystyle
 \frac{\varepsilon_\ell s_1
 \{h_1^{(j_\ell)}(X_i)-\theta^{(j_\ell)}\}}
      {n_1\varsigma_{\bar n,j_\ell}},&1\leq i\leq n_1,\\[2mm]
 \displaystyle
 \frac{\varepsilon_\ell s_2
 \{h_2^{(j_\ell)}(Y_{i-n_1})-\theta^{(j_\ell)}\}}
      {n_2\varsigma_{\bar n,j_\ell}},&n_1<i\leq n_1+n_2,
 \end{cases}
 \qquad 1\leq\ell\leq k,
\end{equation*}
where
\begin{equation*}
 \varsigma_{\bar n,j}^2
 =\frac{s_1^2}{n_1}\sigma_1^{(j)2}
  +\frac{s_2^2}{n_2}\sigma_2^{(j)2}.
\end{equation*}
Then the variables are independent across $i$,
$\sum_i\mathbb E\xi_{i,j}^2=1$, and the total correlation matrix of the
selected signed coordinates is $R_{\bar n,J,\varepsilon}$.  Moreover,
Condition~\textup{(C.1)} gives
\begin{equation}
\label{eq:two_sample_Lyapunov_array}
 \max_{1\leq\ell\leq k}\sum_{i=1}^{n_1+n_2}\mathbb E|\xi_{i,\ell}|^r
 \leq C\{n_1^{1-r/2}+n_2^{1-r/2}\}
 \leq Cn^{1-r/2}.
\end{equation}
Lemma~\ref{lem:fixed_dim_triangular_array}, applied to this signed array,
therefore yields
\begin{equation}
\label{eq:two_sample_linear_fixed_dim}
\sup_{-1\leq y\leq x_n+1}
\Bigg|
\frac{\mathbb P(\min_{\ell\leq k}
 \varepsilon_\ell L_{\bar n}^{(j_\ell)}>y)}
 {\mathbb P(\min_{\ell\leq k}
 Z_\ell^{R_{\bar n,J,\varepsilon}}>y)}-1
\Bigg|\longrightarrow0,
\end{equation}
where $L_{\bar n,j}$ is the self-normalized H\'ajek term.  Thus the compact
and moderate-deviation ranges are obtained from the same joint argument.

The supplement to \cite{chang2016cramer}, equations~(B.5)--(B.12), gives
\begin{equation*}
 T_{\bar n}^{*(j)}
 =\frac{W_{\bar n,j}+D_{1\bar n}^{(j)}}
 {V_{\bar n,j}\{1+D_{2\bar n}^{(j)}\}^{1/2}}.
\end{equation*}
Here $D_{2\bar n}^{(j)}$ denotes the actual relative perturbation of the
squared denominator in (B.10).  To avoid confusing it with the upper
bound denoted by $D_2$ in (B.11) of that supplement, write
$\widetilde D_{2\bar n}^{(j)}$ for the latter quantity.  Thus, for a
constant $C_0$ depending only on the fixed kernel orders,
\begin{equation}
\label{eq:two_sample_actual_D_bound}
 |D_{2\bar n}^{(j)}|\leq C_0\widetilde D_{2\bar n}^{(j)}.
\end{equation}
Let $N_{\bar n}=n_1n_2/(n_1+n_2)$, it satisfies $n/2\leq N_{\bar n}\leq n$.
We again identify the event used in the cited scalar proof.  Put
$\tau_{\bar n}=N_{\bar n}^{1/4}$, let
$\mathcal E_{\bar n,\tau_{\bar n}}^{(j)}$ be the event in (B.19) of the
supplement to \cite{chang2016cramer}, and define
\begin{align*}
 \mathcal G_{\bar n,u}^{(j)}
 =\mathcal E_{\bar n,\tau_{\bar n}}^{(j)}\cap
   \{u|D_{1\bar n}^{(j)}|\leq V_{\bar n,j}/4\},\qquad 
 \mathcal A_{\bar n,u}^{(j)}
 =\mathcal G_{\bar n,u}^{(j)}\cap
   \{C_0u^2\widetilde D_{2\bar n}^{(j)}\leq1/4\}.
\end{align*}
Equation~(B.19), with $\tau=\tau_{\bar n}$, and Proposition~B.2,
equation~(B.29) of \cite{chang2016cramer}, imply
\begin{align*}
 \mathbb P\{(\mathcal E_{\bar n,\tau_{\bar n}}^{(j)})^c\}
 \leq C\overline\Phi(u)
 \{e^{-cN_{\bar n}^{1/2}}+N_{\bar n}^{1-r/2}\},\qquad
 \mathbb P\{\mathcal E_{\bar n,\tau_{\bar n}}^{(j)}
                 \setminus\mathcal G_{\bar n,u}^{(j)}\}
 +\mathbb P\{\mathcal G_{\bar n,u}^{(j)}
                 \setminus\mathcal A_{\bar n,u}^{(j)}\}
 &\leq Cu^2N_{\bar n}^{-1/2}\overline\Phi(u),
\end{align*}
uniformly for $1\leq u\leq cN_{\bar n}^{a_r}$.  Indeed, (B.19) also
requires $u\leq\tau_{\bar n}/10$ and its auxiliary restriction (B.17).
In the notation of that supplement,
\begin{equation*}
 a_\ell=4^{1/(r-2)}
       (v_{\ell,r}/\sigma_\ell)^{r/(r-2)},\qquad \ell=1,2.
\end{equation*}
Condition~\textup{(C.1)} therefore gives $a_1\vee a_2\leq C$, and
the right-hand side of (B.17) is at least $c\sqrt n$.  Since
$u\leq cN_{\bar n}^{a_r}\leq cn^{1/6}=o(\sqrt n)$, (B.17) is
satisfied after decreasing $c$.  Finally, (B.29) requires
$u\leq c a_s^{-1/6}N_{\bar n}^{1/6}$, where $a_s$ depends only on the
fixed kernel orders and the constant in Condition~\textup{(C.2)}.
Both restrictions hold after decreasing $c$, because $a_r\leq1/6$.
The proof of Proposition~B.2 is unchanged if the fixed threshold $1/4$
is replaced by $1/(4C_0)$, only its numerical constants change. This
justifies the second event above together with \eqref{eq:two_sample_actual_D_bound}.


Proposition~B.2 itself is stated for all positive $s_1,s_2$.  Its
decomposition (C.62)--(C.64) also remains valid at the boundary: if
$s_1=1$, then the remainder $r=\varphi-\varphi_1$ and hence $U_1$ are
identically zero; if $s_2=1$, the analogous $Y$-remainder and its
degenerate U-statistic vanish.  When both orders equal one, only the
degenerate $(1,1)$ term in (C.64) remains.  The conditional inequalities
(C.65)--(C.66) therefore retain the same order after the missing terms
are set equal to zero. This verifies (B.29),
consequently,
\begin{equation}
\label{eq:two_sample_U_bad_event}
 \mathbb P\{(\mathcal A_{\bar n,u}^{(j)})^c\}
 \leq C\epsilon_{\bar n}(u)\overline\Phi(u),
 \qquad
\epsilon_{\bar n}(u)
 =(1+u)^rN_{\bar n}^{1-r/2}
  +(1+u)^3N_{\bar n}^{-1/2}.
\end{equation}
On $\mathcal A_{\bar n,u}^{(j)}$, the two defining inequalities give the
same deterministic sandwich as
\eqref{eq:one_sample_U_deterministic_sandwich_general_R}. Applying this
construction to
$\varepsilon_\ell\{h^{(j_\ell)}-\theta^{(j_\ell)}\}$ multiplies
$W_{\bar n,j_\ell}$, $D_{1\bar n}^{(j_\ell)}$, and
$T_{\bar n}^{*(j_\ell)}$ by $\varepsilon_\ell$, while leaving the
normalizer $D_{2\bar n}^{(j_\ell)}$ and the bounds unchanged. Hence the same sandwich holds simultaneously for the signed statistics used in \eqref{eq:two_sample_linear_fixed_dim}.
Choose
\begin{equation*}
 A_n=\frac{N_{\bar n}^{a_r}}{1+x_n},\qquad
 B_n=A_n^{1/8},\qquad u_{\bar n,x}=(1+x)B_n.
\end{equation*}
Here $A_n\to\infty$, $u_{\bar n,x}=o(N_{\bar n}^{a_r})$, and
$\sup_{x\leq x_n}\epsilon_{\bar n}(u_{\bar n,x})\to0$.
Because $u_{\bar n,x}/(1+x)=B_n\to\infty$, the same Mills-ratio
calculation used in \eqref{eq:one_sample_bad_relative_general_R}, now
with \eqref{eq:two_sample_U_bad_event}, shows that the complement of the
intersection of the $k$ good events is $o(1)$ relative to the relevant
Gaussian orthant probability.  Moreover, both shifted thresholds lie
in $[-1,x_n+1]$, and their distance from $x$ is $o\{(1+x)^{-1}\}$.
Combining the sandwich, \eqref{eq:two_sample_linear_fixed_dim}, and
Lemma~\ref{lem:Gaussian_orthant_stability} proves the conclusion for
$T_{\bar n}^{*}$.

Finally, equations~(B.5)--(B.7) of the same supplement give
\begin{equation}
\label{eq:two_sample_T_Tstar_general_R}
 \{\varepsilon T_{\bar n}^{(j)}>x\}
 = \Bigg\{\varepsilon T_{\bar n}^{*(j)}>
 \frac{x}{\sqrt{1+\gamma_{\bar n}x^2}}\Bigg\},
 \qquad
 \gamma_{\bar n}
 =\frac{s_1^2}{n_1-1}+\frac{s_2^2}{n_2-1}=O(n^{-1}).
\end{equation}
As in the one-sample case, the underlying transformation is odd and
strictly increasing, so this identity holds for both signs.
The resulting threshold displacement is $o((1+x)^{-1})$ uniformly for
$x\leq x_n$.  Lemma~\ref{lem:Gaussian_orthant_stability} completes the
proof.
\end{proof}

\begin{lemma}
\label{lem:bonferroni_transfer}
For each $n$, let $A_{n,1},\ldots,A_{n,p_n}$ be events, where $p_n\geq1$ may
be arbitrary, and let $q_n\in(0,1]$.  Suppose that, for every fixed integer
$k\geq1$,
\begin{equation}
\label{eq:fixed_intersection_assumption}
    \delta_{n,k}:=
    \max_{1\leq j_1<\cdots<j_k\leq p_n}
    \Bigg|
    \frac{
    \mathbb P(A_{n,j_1}\cap\cdots\cap A_{n,j_k})
    }{q_n^k}-1
    \Bigg|
    \longrightarrow0,
\end{equation}
where the maximum is interpreted as zero if $k>p_n$.  Then
\begin{equation}
\label{eq:bonferroni_transfer_conclusion}
    \frac{
    \mathbb P(\bigcup_{j=1}^{p_n}A_{n,j})
    }{1-(1-q_n)^{p_n}}
    \longrightarrow1.
\end{equation}
\end{lemma}

\begin{proof}
If $q_n=1$ along a subsequence, the case $k=1$ of
\eqref{eq:fixed_intersection_assumption} implies
$\min_j\mathbb P(A_{n,j})\to1$.  Hence both the numerator and denominator
in \eqref{eq:bonferroni_transfer_conclusion} converge to one.  We may
therefore restrict attention to $q_n<1$.

Write $\lambda_n=p_nq_n$ and pass to an arbitrary subsequence.  It is
enough to prove \eqref{eq:bonferroni_transfer_conclusion} along a further
subsequence on which $\lambda_n$ converges in $[0,\infty]$.

First suppose that $\lambda_n\to0$.  By the first two Bonferroni
inequalities and \eqref{eq:fixed_intersection_assumption},
\begin{equation*}
 p_nq_n(1+o(1))
 -\binom{p_n}{2}q_n^2(1+o(1))
 \leq
 \mathbb P(\bigcup_{j=1}^{p_n}A_{n,j})
 \leq p_nq_n(1+o(1)).
\end{equation*}
Thus the numerator is $\lambda_n\{1+o(1)\}$.  The denominator satisfies
$1-(1-q_n)^{p_n}\sim\lambda_n$, proving the claim.

Next suppose that $\lambda_n\to\infty$.  Let
$N_n=\sum_{j=1}^{p_n}1_{A_{n,j}}$.  From the cases $k=1,2$ of
\eqref{eq:fixed_intersection_assumption},
\begin{equation*}
    \mathbb EN_n=\lambda_n\{1+o(1)\}
\end{equation*}
and
\begin{equation*}
    \operatorname{Var}(N_n)
    \leq C\lambda_n+o(\lambda_n^2).
\end{equation*}
Consequently,
\begin{equation*}
    \mathbb P(N_n=0)
    \leq
    \frac{\operatorname{Var}(N_n)}{(\mathbb EN_n)^2}
    \longrightarrow0.
\end{equation*}
The numerator therefore converges to one.  Since
$1-(1-q_n)^{p_n}\geq1-e^{-\lambda_n}\to1$, the conclusion follows.

It remains to consider $\lambda_n\to\lambda\in(0,\infty)$.  If $p_n$ is
bounded along a further subsequence, take $p_n=p_0$ without loss of
generality and use the exact inclusion--exclusion formula together with
\eqref{eq:fixed_intersection_assumption} for $1\leq k\leq p_0$. If $p_n\to\infty$, then $q_n\to0$.  For a fixed integer $M\geq1$, the
Bonferroni inequalities give
\begin{equation*}
 \sum_{k=1}^{2M}(-1)^{k-1}S_{n,k}
 \leq
 \mathbb P\bigg(\bigcup_{j=1}^{p_n}A_{n,j}\bigg)
 \leq
 \sum_{k=1}^{2M-1}(-1)^{k-1}S_{n,k},
\end{equation*}
where
\begin{equation*}
 S_{n,k}=
 \sum_{1\leq j_1<\cdots<j_k\leq p_n}
 \mathbb P(A_{n,j_1}\cap\cdots\cap A_{n,j_k}).
\end{equation*}
For every fixed $k$,
\begin{equation*}
 S_{n,k}=\binom{p_n}{k}q_n^k\{1+o(1)\}
 \longrightarrow\frac{\lambda^k}{k!}.
\end{equation*}
Letting first $n\to\infty$ and then $M\to\infty$ squeezes the numerator
to $1-e^{-\lambda}$.  The denominator has the same limit.  Since the
original subsequence was arbitrary, the proof is complete.
\end{proof}
\begin{lemma}
\label{lem:central_U_transfer}
Suppose $p\leq n^{\varkappa}$ for a fixed
$0\leq\varkappa<r/2-1$, and put
\begin{equation*}
 b(r,\varkappa)=\frac{r/2-1-\varkappa}{r+1}.
\end{equation*}
\begin{enumerate}
\item Under Conditions~\textup{(B.1)}--\textup{(B.2)}, for every
$0<d<2b(r,\varkappa)$,
\begin{equation}
\label{eq:central_one_U_vs_projection}
 \sup_{0\leq x\leq\sqrt{d\log n}}
 \frac{\Bigl|\mathbb P(\max_{1\leq j\leq p}T_n^{(j)}>x)
 -\mathbb P(\max_{1\leq j\leq p}L_{n,j}>x)\Bigr|}
 {\overline\Phi(x)}\longrightarrow0,
\end{equation}
and
\begin{equation}
\label{eq:central_one_U_vs_projection_abs}
 \sup_{0\leq x\leq\sqrt{d\log n}}
 \frac{\Bigl|\mathbb P(\max_{1\leq j\leq p}|T_n^{(j)}|>x)
 -\mathbb P(\max_{1\leq j\leq p}|L_{n,j}|>x)\Bigr|}
 {\overline\Phi(x)}\longrightarrow0,
\end{equation}
where $L_{n,j}$ is the self-normalized H\'ajek projection.

\item Under Conditions~\textup{(C.1)}--\textup{(C.2)}, for every
$0<d<2b(r,\varkappa)$,
\begin{equation}
\label{eq:central_two_U_vs_projection}
 \sup_{0\leq x\leq\sqrt{d\log n}}
 \frac{\Bigl|\mathbb P(\max_{1\leq j\leq p}T_{\bar n}^{(j)}>x)
 -\mathbb P(\max_{1\leq j\leq p}L_{\bar n,j}>x)\Bigr|}
 {\overline\Phi(x)}\longrightarrow0,
\end{equation}
and
\begin{equation}
\label{eq:central_two_U_vs_projection_abs}
 \sup_{0\leq x\leq\sqrt{d\log n}}
 \frac{\Bigl|\mathbb P(\max_{1\leq j\leq p}|T_{\bar n}^{(j)}|>x)
 -\mathbb P(\max_{1\leq j\leq p}|L_{\bar n,j}|>x)\Bigr|}
 {\overline\Phi(x)}\longrightarrow0,
\end{equation}
where $n=\min\{n_1,n_2\}$ and $L_{\bar n,j}$ is the two-sample
self-normalized H\'ajek projection.
\end{enumerate}
\end{lemma}

\begin{proof}
We prove the one-sample assertion. Choose constants
\begin{equation*}
    \frac d2<\delta<a_r.
\end{equation*}
Such a $\delta$ exists because $d/2<b(r,\varkappa)<a_r$.  Put
$u_n=n^\delta$. For all sufficiently large $n$,
$u_n\geq1+\sqrt{d\log n}$. By
\eqref{eq:one_sample_U_bad_event} and a union bound over $j$,
\begin{equation}
\label{eq:central_one_U_bad_all}
\mathbb P\bigg(\Big\{\bigcap_{j=1}^p
                 \mathcal A_{n,u_n}^{(j)}\Big\}^c\bigg)
 =o(n^{-M})
\end{equation}
for every fixed $M>0$.  Indeed,
$\epsilon_n(u_n)=o(1)$ because $\delta<a_r$, while
$\overline\Phi(u_n)$ is super-polynomially small and $p$ is polynomial
in $n$.
Put
\begin{equation*}
 g_n(x)=\frac{x}{\sqrt{1+\gamma_nx^2}},
 \qquad
 h_n(x)=\frac{C}{u_n}+x-g_n(x),
\end{equation*}
where $\gamma_n$ is defined in
\eqref{eq:one_sample_T_Tstar_general_R}.  Since
$1-(1+t)^{-1/2}\leq t/2$ for $t\geq0$ and
$\gamma_n=O(n^{-1})$,
\begin{equation}
\label{eq:central_transfer_threshold_size}
 0\leq x-g_n(x)\leq Cx^3/n,
 \qquad
 h_n(x)\leq C\{u_n^{-1}+x^3/n\}.
\end{equation}
Let $M_n^L=\max_{j\leq p}L_{n,j}$ and
$M_n^T=\max_{j\leq p}T_n^{(j)}$.  The exact transformation
\eqref{eq:one_sample_T_Tstar_general_R} and the sandwich trick imply, on the intersection of the good events,
\begin{equation}
\label{eq:central_transfer_correct_sandwich}
 \{M_n^L>x+h_n(x)\}
 \subseteq\{M_n^T>x\}
 \subseteq\{M_n^L>x-h_n(x)\}.
\end{equation}
Indeed, applying the sandwich at the transformed threshold $g_n(x)$
gives the upper threshold
$g_n(x)-C/u_n=x-h_n(x)$, while
$x+h_n(x)\geq g_n(x)+C/u_n$; the latter stronger threshold yields the
left inclusion.
Uniformly on $0\leq x\leq\sqrt{d\log n}$, both shifted thresholds lie
in $[-1,\sqrt{d\log n}+1]$ for all sufficiently large $n$.  Let
$M^Z=\max_{j\leq p}Z_j^{R_h}$.  The extended Kolmogorov bound
\eqref{eq:self_normalized_absolute_rate} and Gaussian
anti-concentration for maxima give
\begin{align*}
 &\mathbb P\{x-h_n(x)<M_n^L\leq x+h_n(x)\}\\
 &\quad\leq
 \mathbb P\{x-h_n(x)<M^Z\leq x+h_n(x)\}
 +2n^{-b(r,\varkappa)+o(1)}\\
 &\quad\leq Ch_n(x)\sqrt{\log(2p)}
 +2n^{-b(r,\varkappa)+o(1)}.
\end{align*}
Consequently, \eqref{eq:central_one_U_bad_all} and
\eqref{eq:central_transfer_correct_sandwich} imply
\begin{align*}
 &\biggl|\mathbb P\Big(\max_{1\leq j\leq p}T_n^{(j)}>x\Big)
 -\mathbb P\Big(\max_{1\leq j\leq p}L_{n,j}>x\Big)\biggr|\\
 &\quad\leq o(n^{-M})
 +C\bigg(\frac1{u_n}+\frac{x^3}{n}\bigg)\sqrt{\log(2p)}
 +2n^{-b(r,\varkappa)+o(1)}.
\end{align*}
Uniformly for $x\leq\sqrt{d\log n}$, the first two displayed terms are
$n^{-\delta+o(1)}+n^{-1+o(1)}$. Since
$\overline\Phi(x)\geq n^{-d/2+o(1)}$ and $\delta>d/2$, division gives
\eqref{eq:central_one_U_vs_projection}. The last term is also negligible because $d/2<b(r,\varkappa)$.

For the two-sample assertion, choose the same
$d/2<\delta<a_r$ and put $u_{\bar n}=N_{\bar n}^\delta$, where
$N_{\bar n}=n_1n_2/(n_1+n_2)$ and $n/2\leq N_{\bar n}\leq n$.
Equation~\eqref{eq:two_sample_U_bad_event} and a union bound give the
counterpart of \eqref{eq:central_one_U_bad_all}.  Define
\begin{equation*}
 g_{\bar n}(x)=\frac{x}{\sqrt{1+\gamma_{\bar n}x^2}},
 \qquad
 h_{\bar n}(x)=\frac{C}{u_{\bar n}}+x-g_{\bar n}(x),
\end{equation*}
with $\gamma_{\bar n}$ from
\eqref{eq:two_sample_T_Tstar_general_R}.  Then
$h_{\bar n}(x)\leq C\{u_{\bar n}^{-1}+x^3/n\}$, and the same sandwich holds with the two-sample maxima by the identical two threshold identities just displayed. Use
\eqref{eq:two_sample_self_normalized_absolute_rate} in place of
\eqref{eq:self_normalized_absolute_rate}.  Since $N_{\bar n}$ is
comparable to $n$, division by
$\overline\Phi(x)\geq n^{-d/2+o(1)}$ proves
\eqref{eq:central_two_U_vs_projection}.

For the absolute-value assertions, apply the same argument to the
$2p$ signed coordinates.  The transformations in
\eqref{eq:one_sample_T_Tstar_general_R} and
\eqref{eq:two_sample_T_Tstar_general_R} are odd, the good events are
unchanged by sign, and the central Kolmogorov bounds above have the same
signed-coordinate versions.  This proves
\eqref{eq:central_one_U_vs_projection_abs} and
\eqref{eq:central_two_U_vs_projection_abs}.
\end{proof}

\subsection{Lemmas for extensions over optimal dimension range}
\begin{lemma}
\label{lem:Q_gaussian_tuple_estimates}
Let $R$ satisfy Condition~\textup{(D)}, let $x\to\infty$, and put
$\psi_p(x)=2p\overline\Phi(x)$.  For every fixed integer $m$, the
following statements hold uniformly for $1\leq k\leq2m$.

\begin{enumerate}
\item If $\psi_p(x)\to0$, then
\begin{equation}
\label{eq:Q_rare_pair_sum}
 \sum_{j<\ell}\sum_{\varepsilon_1,\varepsilon_2\in\{-1,1\}}
 \mathbb P(\varepsilon_1Z_j^R>x,\varepsilon_2Z_\ell^R>x)
 =o\{\psi_p(x)\}.
\end{equation}
\item If $\psi_p(x)\to\infty$, and
$N_R=\sum_{j=1}^p1_{\{|Z_j^R|>x\}}$, then
\begin{equation}
\label{eq:Q_large_variance}
 \operatorname{Var}(N_R)=o\{(\mathbb EN_R)^2\}.
\end{equation}
\item If $0<\liminf\psi_p(x)\leq\limsup\psi_p(x)<\infty$, then the
$k$th Gaussian Bonferroni sum
\begin{equation}
\label{eq:Q_gaussian_Bonferroni_sum}
 S_{R,k}=\sum_{j_1<\cdots<j_k}
 \sum_{\varepsilon_1,\ldots,\varepsilon_k}
 \mathbb P(\varepsilon_\ell Z_{j_\ell}^R>x,
           1\leq\ell\leq k)
\end{equation}
is bounded by a constant depending only on $k$, and
\begin{equation}
\label{eq:Q_gaussian_vs_independent_Bonferroni}
 S_{R,k}-\binom pk\{2\overline\Phi(x)\}^k\longrightarrow0.
\end{equation}
\end{enumerate}
For the one-sided counterparts, put
\begin{equation*}
 \psi_p^+(x)=p\overline\Phi(x),
 \qquad
 N_R^+=\sum_{j=1}^p\mathbf 1\{Z_j^R>x\},
\end{equation*}
and define
\begin{equation*}
 S_{R,k}^+
 =\sum_{1\leq j_1<\cdots<j_k\leq p}
 \mathbb P\bigl(Z_{j_\ell}^R>x,\ 1\leq\ell\leq k\bigr).
\end{equation*}
If $\psi_p^+(x)\to0$, then
\begin{equation}
\label{eq:Q_rare_pair_sum_one}
 \sum_{1\leq j<\ell\leq p}
 \mathbb P(Z_j^R>x,Z_\ell^R>x)
 =o\{\psi_p^+(x)\}.
\end{equation}
If $\psi_p^+(x)\to\infty$, then
\begin{equation}
\label{eq:Q_large_variance_one}
 \operatorname{Var}(N_R^+)
 =o\bigl\{(\mathbb EN_R^+)^2\bigr\}.
\end{equation}
Finally, if
$0<\liminf\psi_p^+(x)\leq\limsup\psi_p^+(x)<\infty$, then
\begin{equation}
\label{eq:Q_gaussian_Bonferroni_one}
 S_{R,k}^+=O_k(1),
 \qquad
 S_{R,k}^+-\binom pk\{\overline\Phi(x)\}^k\longrightarrow0.
\end{equation}
\end{lemma}

\begin{proof}
The normal comparison inequality used in equation~(4.16) of \cite{qiu2025self} states that
\begin{equation}
\label{eq:Li_Shao_pair_comparison_here}
 \mathbb P(\varepsilon_1Z_j^R>x,\varepsilon_2Z_\ell^R>x)
 \leq\overline\Phi(x)^2
 +\frac14|\rho_{j\ell}|
   \exp\{-x^2/(1+|\rho_{j\ell}|)\}.
\end{equation}
Summing this inequality and using
Condition~\textup{(D.1)} yields
\begin{equation}
\label{eq:Q_pair_sum_master}
 \sum_{j<\ell}\sum_{\varepsilon_1,\varepsilon_2}
 \mathbb P(\varepsilon_1Z_j^R>x,\varepsilon_2Z_\ell^R>x)
 \leq C\psi_p(x)^2
 +CA_1p^{c_0}e^{-x^2/(1+\rho_0)}.
\end{equation}
When $\psi_p(x)\to0$, Mills' inequality implies
$p=o\{xe^{x^2/2}\}$.  Hence
\begin{align*}
 \frac{p^{c_0}e^{-x^2/(1+\rho_0)}}{\psi_p(x)}
 &\leq C p^{c_0-1}(1+x)
 e^{-x^2/(1+\rho_0)+x^2/2}.
\end{align*}
If $c_0=1$, the last expression is
$O\{(1+x)e^{-\kappa_{\rho_0}x^2}\}=o(1)$. If $c_0>1$, the relation
$p=o\{xe^{x^2/2}\}$ makes it
\begin{equation*}
 o\Biggl[(1+x)^{c_0}
 \exp\Biggl\{\Biggl(\frac{c_0}{2}-
 \frac1{1+\rho_0}\Biggr)x^2\Biggr\}\Biggr]=o(1),
\end{equation*}
because $c_0<2/(1+\rho_0)$. Together with
\eqref{eq:Q_pair_sum_master}, this proves
\eqref{eq:Q_rare_pair_sum}.

For the second assertion, $\mathbb EN_R=\psi_p(x)$.  After the
independent product $\overline\Phi(x)^2$ is subtracted in each covariance,
\eqref{eq:Li_Shao_pair_comparison_here} bounds the total off-diagonal
covariance contribution by
\begin{equation*}
 CA_1p^{c_0}e^{-x^2/(1+\rho_0)}.
\end{equation*}
Since $\psi_p(x)\to\infty$, Mills' inequality gives
$x^2\leq2\log p+o(\log p)$.  Consequently,
\begin{align*}
 \frac{p^{c_0}e^{-x^2/(1+\rho_0)}}{\psi_p(x)^2}
 &\leq Cp^{c_0-2}(1+x)^2
       \exp\{\rho_0x^2/(1+\rho_0)\}\\
 &\leq p^{c_0-2/(1+\rho_0)+o(1)}=o(1).
\end{align*}
The diagonal contribution to the variance is $O(\psi_p(x))$, proving
\eqref{eq:Q_large_variance}.

It remains to prove the third assertion.  Fix
$0<\vartheta<(1-\rho_0)/\{4m(1+\rho_0)\}$.  For a $k$-tuple $J$, call a
pair inside $J$ strong if $|\rho_{j\ell}|>p^{-\vartheta}$.  The counting
argument in Lemma~6 of \cite{TonyCai2013}, used explicitly in
(4.21)--(4.23) of \cite{qiu2025self}, partitions all $k$-tuples into:
(when several largest weak subsets exist, fix the lexicographically
first one)
(i) $\mathcal J_k^c$, containing no strong pair; (ii)
$\mathcal J_{k|d,1}$, for which a largest weakly correlated subset has
size $d$ and one of the remaining indices has two strong links to that
subset; and (iii) $\mathcal J_{k|d,2}$, the remaining tuples.  Condition
$\max_{1\leq j\leq p}\sum_{\ell=1}^p\rho_{j\ell}^2\leq A_2$ gives
\begin{equation}
\label{eq:Q_tuple_cardinality}
 |\mathcal J_{k|d,1}|\leq C_mp^{d-1+2\vartheta k},
 \qquad
 |\mathcal J_{k|d,2}|\leq C_mp^{d+2\vartheta k}.
\end{equation}
For completeness, each strong neighbor of a fixed vertex contributes at
least $p^{-2\vartheta}$ to its squared-correlation row sum, so every
vertex has at most $A_2p^{2\vartheta}$ strong neighbors.  For a tuple in
$\mathcal J_{k|d,1}$, first choose the exceptional outside vertex
($p$ choices), then its two strong neighbors in the maximal weak subset
(at most $C_mp^{4\vartheta}$ choices), and then the remaining $d-2$
vertices of that subset (at most $p^{d-2}$ choices).  By maximality of
the weak subset, each of the remaining $k-d-1$ outside vertices has a
strong link to one of the already chosen vertices and hence has at most
$C_mp^{2\vartheta}$ choices.  The resulting bound is at most
$C_mp^{d-1+2\vartheta k}$.  For
$\mathcal J_{k|d,2}$, choose the $d$ vertices of the maximal weak subset
first and then use maximality to choose every outside vertex through one
of at most $C_mp^{2\vartheta}$ strong-neighbor choices.  This gives
$C_mp^{d+2\vartheta k}$.  Thus
\eqref{eq:Q_tuple_cardinality} follows.

In the present regime, Mills' bounds give
$x^2=2\log p+O(\log\log p)$ and
$\overline\Phi(x)\asymp p^{-1}$. On $\mathcal J_k^c$, delete all
off-diagonal entries of the selected signed correlation matrix. The
resulting matrix is $I_k$, and the entrywise perturbation is at most
$p^{-\vartheta}$. Condition~\textup{(D.2)} and
Lemma~\ref{lem:Gaussian_orthant_matrix_stability} therefore give,
uniformly in the signs and tuples,
\begin{equation}
\label{eq:Q_weak_tuple}
 \mathbb P(\varepsilon_\ell Z_{j_\ell}^R>x,\ \ell\leq k)
 =\overline\Phi(x)^k\{1+o(1)\}.
\end{equation}
For $J\in\mathcal J_{k|d,1}$, retain only the largest weak subset.
Equation~\eqref{eq:Q_weak_tuple} gives the upper bound $O(p^{-d})$;
notice that $\mathcal J_{k|1,1}$ is empty because a one-element subset
cannot have an outside vertex with two strong links.

It remains to justify the product bound for
$\mathcal J_{k|d,2}$. Let $S$ be a largest weak subset, choose an outside
vertex $j_0$, and let $j_1\in S$ be its unique strong neighbor in $S$.
Uniqueness is exactly the distinction between classes 1 and 2. On
$S\cup\{j_0\}$, form $R_0$ by retaining only the $(j_0,j_1)$
correlation and setting every other off-diagonal entry to zero. The
matrix $R_0$ consists of one $2\times2$ block and $d-1$ singleton
blocks. Its minimum eigenvalue is at least $1-\rho_0$, and its inverse
row sums are at least $(1+\rho_0)^{-1}$. All deleted entries have
absolute value at most $p^{-\vartheta}$. Hence
Lemma~\ref{lem:Gaussian_orthant_matrix_stability}, now in dimension
$d+1$, gives
\begin{align*}
 \mathbb P(\varepsilon_jZ_j^R>x, j\in S\cup\{j_0\})=\{1+o(1)\}\overline\Phi(x)^{d-1}
 \mathbb P(\varepsilon_{j_0}Z_{j_0}^R>x,
           \varepsilon_{j_1}Z_{j_1}^R>x).
\end{align*}
Applying \eqref{eq:Li_Shao_pair_comparison_here} to the remaining bivariate
factor gives
\begin{equation}
\label{eq:Q_bad_tuple_probability}
 O\{p^{-d-(1-\rho_0)/(1+\rho_0)}\log p\}.
\end{equation}
The probability of the full $k$-coordinate event is no larger than
that of this retained subset. Multiplying these probability bounds by
\eqref{eq:Q_tuple_cardinality}, and using the choice of $\vartheta$, shows
that the total contribution from both exceptional classes is $o(1)$.
Indeed, the two orders are at most
$p^{-1+2\vartheta k}$ and
$p^{-(1-\rho_0)/(1+\rho_0)+2\vartheta k}\log p$, respectively.
For $\mathcal J_k^c$, summing \eqref{eq:Q_weak_tuple} gives
\begin{equation*}
 \binom pk\{2\overline\Phi(x)\}^k+o(1).
\end{equation*}
Here replacing the number of weak tuples by $\binom pk$ changes the
independent expression by at most
$Cp^{k-1+2\vartheta k}\overline\Phi(x)^k=o(1)$.
This proves both \eqref{eq:Q_gaussian_Bonferroni_sum} and
\eqref{eq:Q_gaussian_vs_independent_Bonferroni}.  The one-sided version
is identical.
\end{proof}

\begin{lemma}
\label{lem:Poisson_binomial_transfer}
For each $n$, let $A_{n,1},\ldots,A_{n,M_n}$ be events.  Let
$G_{n,1},\ldots,G_{n,M_n}$ be independent events with probabilities
$q_{n,b}=\mathbb P(G_{n,b})>0$. Assume
\begin{equation}
\label{eq:max_block_probability_zero}
    \max_{1\leq b\leq M_n}q_{n,b}\longrightarrow 0
\end{equation}
and, for every fixed $k\geq1$,
\begin{equation}
\label{eq:block_fixed_intersections}
\max_{b_1<\cdots<b_k}
\Bigg|
\frac{\mathbb P(A_{n,b_1}\cap\cdots\cap A_{n,b_k})}
     {\prod_{\ell=1}^kq_{n,b_\ell}}-1
\Bigg|\longrightarrow0.
\end{equation}
Here the maximum in \eqref{eq:block_fixed_intersections} is interpreted
as zero when $k>M_n$. Then
\begin{equation}
\label{eq:Poisson_binomial_transfer_conclusion}
 \frac{\mathbb P(\bigcup_{b=1}^{M_n}A_{n,b})}
      {1-\prod_{b=1}^{M_n}(1-q_{n,b})}
 \longrightarrow1.
\end{equation}
\end{lemma}

\begin{proof}
Let $\lambda_n=\sum_bq_{n,b}$ and pass to an arbitrary subsequence.  Take
a further subsequence along which $\lambda_n$ converges in
$[0,\infty]$.

If $\lambda_n\to0$, the first two Bonferroni inequalities and
\eqref{eq:block_fixed_intersections} for $k=1,2$ give
\begin{equation*}
 \lambda_n\{1+o(1)\}-\frac12\lambda_n^2\{1+o(1)\}
 \leq\mathbb P(\cup_bA_{n,b})
 \leq\lambda_n\{1+o(1)\}.
\end{equation*}
Also $1-\prod_b(1-q_{n,b})\sim\lambda_n$, proving the result.

If $\lambda_n\to\infty$, let
$N_n=\sum_b1_{A_{n,b}}$.  From the cases $k=1,2$,
\begin{equation*}
 \mathbb EN_n=\lambda_n\{1+o(1)\},
 \qquad
 \operatorname{Var}(N_n)
 \leq C\lambda_n+o(\lambda_n^2).
\end{equation*}
Chebyshev's inequality yields $\mathbb P(N_n=0)\to0$.  The denominator in
\eqref{eq:Poisson_binomial_transfer_conclusion} is at least
$1-e^{-\lambda_n}\to1$.

Finally suppose $\lambda_n\to\lambda\in(0,\infty)$.  For fixed $m$, the
Bonferroni sums involve the elementary symmetric polynomials
\begin{equation*}
 e_{n,k}=\sum_{b_1<\cdots<b_k}\prod_{\ell=1}^kq_{n,b_\ell}.
\end{equation*}
Condition~\eqref{eq:max_block_probability_zero} implies
$e_{n,k}\to\lambda^k/k!$ for every fixed $k$.  One way to see this is to
expand $(\sum_bq_{n,b})^k$: the terms with repeated indices have total
mass at most $C_k(\max_bq_{n,b})\lambda_n^{k-1}=o(1)$, while the terms with
all indices distinct equal $k!e_{n,k}$.  Applying
\eqref{eq:block_fixed_intersections} in the truncated Bonferroni
inequalities and then letting $m\to\infty$ squeezes the numerator to
$1-e^{-\lambda}$.  Independence gives the same limit for the denominator.
Since the initial subsequence was arbitrary, the proof is complete.
\end{proof}

\section{Proofs of Theorems 2.1--2.3}
\label{app_self_normalized}


\subsection{Proof of Theorem 2.1}

\begin{proof}
The two nonasymptotic inequalities are precisely
Lemma~\ref{lem:rare_region_exact_R}. Along every sequence satisfying
$1\ll x\ll n^{a_r}$ and
$\kappa_{\rho_0}x^2-\log p-\log(1+x)\to\infty$, both
$\Delta_{n,r}(x)$ and $\eta_{p,\rho_0}(x)$ converge to zero.  Since the
sequence is arbitrary, the asymptotic assertions hold uniformly over the stated range.
\end{proof}

\subsection{Proof of Theorem 2.2}

\begin{proof}
Normalize each coordinate by
$\{n_1\mathbb EX_{1j}^2+n_2\mathbb EY_{1j}^2\}^{1/2}$ and regard the two
samples as one independent triangular array.  The stated uniform moment condition
implies
\begin{equation*}
 \max_{1\leq j\leq p}\sum_{i=1}^{n_1+n_2}\mathbb E|\xi_{i,j}|^r
 \leq C\{n_1^{1-r/2}+n_2^{1-r/2}\}
 \leq Cn^{1-r/2}.
\end{equation*}
Hence Lemma~\ref{lem:fixed_dim_triangular_array} applies with
$\beta_n\leq Cn^{1-r/2}$.  For two coordinates, a signed correlation
submatrix with off-diagonal entry $\widetilde\rho$ has minimum eigenvalue
at least $1-\rho_0$ and inverse row sums equal to
$(1+\widetilde\rho)^{-1}\geq(1+\rho_0)^{-1}$.  The corresponding
one-coordinate statements use the same lemma with $k=1$.  Put
\begin{equation*}
 q_x=\overline\Phi(x),\qquad
 \delta_{\bar n}(x)
 =(1+x)^rn^{1-r/2}
  +(1+x)n^{(1-r/2)/r}+n^{-(r-2)/(r+4)}.
\end{equation*}
The last term of $\delta_{\bar n}(x)$ is the $k=2$ value of
$\beta_n^{\alpha_{k,r}}$ in that lemma; it also dominates the
corresponding $k=1$ term.
The preceding applications of
Lemma~\ref{lem:fixed_dim_triangular_array} give, uniformly in $j<k$
and in $\varepsilon_1,\varepsilon_2\in\{-1,1\}$,
\begin{align}
 \mathbb P(L_{\bar n,j}>x)
 &=q_x\{1+O(\delta_{\bar n}(x))\},
 \label{eq:two_sample_sum_marginal}\\
 \mathbb P(\varepsilon_1L_{\bar n,j}>x,
           \varepsilon_2L_{\bar n,k}>x)
 &=\mathbb P(\varepsilon_1Z_j^{\widetilde R_{\bar n}}>x,
             \varepsilon_2Z_k^{\widetilde R_{\bar n}}>x)
   \{1+O(\delta_{\bar n}(x))\}.
 \label{eq:two_sample_sum_pair}
\end{align}
For the one-sided events, Lemma~\ref{lem:bivariate_Gaussian_upper}
and the lower Mills bound yield
\begin{equation}
\label{eq:two_sample_sum_pair_sum}
 \frac{\sum_{j<k}\mathbb P(Z_j^{\widetilde R_{\bar n}}>x,
                            Z_k^{\widetilde R_{\bar n}}>x)}{pq_x}
 \leq Cp(1+x)e^{-\kappa_{\rho_0}x^2}=o(1).
\end{equation}
The marginal sum in \eqref{eq:two_sample_sum_marginal} is
$pq_x\{1+o(1)\}$, and \eqref{eq:two_sample_sum_pair} shows that the
corresponding pair sum has the same negligible order as its Gaussian
counterpart.  The first two Bonferroni inequalities therefore give
\begin{equation*}
 \mathbb P\Big(\max_{j\leq p}L_{\bar n,j}>x\Big)
 =pq_x\{1+o(1)\}
 =\mathbb P\Big(\max_{j\leq p}Z_j^{\widetilde R_{\bar n}}>x\Big)
   \{1+o(1)\}.
\end{equation*}
For absolute values, sum \eqref{eq:two_sample_sum_marginal} over the two
signs and \eqref{eq:two_sample_sum_pair} over the four sign pairs.
Opposite signed events from the same coordinate are disjoint.  The
marginal sum becomes $2pq_x\{1+o(1)\}$, while the signed Gaussian pair
sum remains $o(pq_x)$ by \eqref{eq:two_sample_sum_pair_sum}.  A second
application of the Bonferroni inequalities proves the absolute-value
ratio.  Since $\delta_{\bar n}(x)=o(1)$ for $x=o(n^{a_r})$, all
remainders are uniform on the range stated in the theorem.
\end{proof}

\subsection{Proof of Theorem 2.3}

\begin{proof}
By \mainEquation{2.3}, there exists a constant $d$
such that
\begin{equation}
\label{eq:stitched_d_choice}
    \frac{\varkappa}{\kappa_{\rho_0}}
    <d<
    \frac{2(r/2-1-\varkappa)}{r+1}.
\end{equation}
Indeed, the interval in \eqref{eq:stitched_d_choice} is nonempty precisely
when \(\varkappa(r+1+2\kappa_{\rho_0}) <\kappa_{\rho_0}(r-2)\). Set $x_*=\sqrt{d\log n}$. For $0\leq x\leq x_*$, Lemma~\ref{lem:central_region_relative}
proves the desired one- and two-sided ratios uniformly.  For
$x_*\leq x\ll n^{a_r}$, first note that
\begin{equation*}
    \Delta_{n,r}(x)\longrightarrow0
\end{equation*}
uniformly for $x\ll n^{a_r}$.  Moreover, the function
$(1+x)e^{-\kappa_{\rho_0}x^2}$ is decreasing for all sufficiently large
$x$, and hence, by $p\leq n^{\varkappa}$ and the left inequality in
\eqref{eq:stitched_d_choice},
\begin{align*}
\sup_{x\geq x_*}
 p(1+x)e^{-\kappa_{\rho_0}x^2}
&\leq
 n^{\varkappa-\kappa_{\rho_0}d+o(1)}
 \longrightarrow0.
\end{align*}
Lemma~\ref{lem:rare_region_exact_R} now proves both ratios uniformly on
the tail region.  Combining the two regions completes the proof of
\mainTheorem{2.3}.
\end{proof}

\section{Proofs of Theorems 2.4 and 3.1--4.3}
\label{app_studentized_u}

\subsection{Proof of Theorem 3.1}

\begin{proof}
We first prove the one-sided assertion.  Put
\begin{equation*}
 A_j=\{T_n^{(j)}>x\},\qquad
 B_j=\{Z_j^{R_h}>x\},\qquad q_x=\overline\Phi(x).
\end{equation*}
The $k=1$ case of
Lemma~\ref{lem:fixed_dim_one_sample_U_general_R} gives
\begin{equation}
\label{eq:U_one_marginal_expansion}
 \max_{j\leq p}\biggl|\frac{\mathbb P(A_j)}{q_x}-1\biggr|=o(1).
\end{equation}
For $j<\ell$, Condition~\textup{(B.3)} and any diagonal sign matrix
$D_\varepsilon$ give
\begin{equation}
\label{eq:U_pair_geometry}
 \lambda_{\min}\{D_\varepsilon R_h(j,\ell)D_\varepsilon\}
 \geq1-\rho_0,\qquad
 \{D_\varepsilon R_h(j,\ell)D_\varepsilon\}^{-1}1_2
 \geq\frac1{1+\rho_0}1_2.
\end{equation}
In particular, the $k=2$ case of the same lemma, with both signs
positive, yields
\begin{equation}
\label{eq:U_one_pair_expansion}
 \max_{j<\ell}\biggl|
 \frac{\mathbb P(A_j\cap A_\ell)}
      {\mathbb P(B_j\cap B_\ell)}-1\biggr|=o(1).
\end{equation}
All three remainders in
\eqref{eq:U_one_marginal_expansion}--\eqref{eq:U_one_pair_expansion}
are uniform over the stated range of indices and thresholds.

Let
$D_G=\sum_{j<\ell}\mathbb P(B_j\cap B_\ell)$.  By
Lemma~\ref{lem:bivariate_Gaussian_upper} and
Lemma~\ref{lem:Mills_bounds_exact_R},
\begin{align}
 D_G
 &\leq p^2\exp\{-x^2/(1+\rho_0)\},\notag\\
 \frac{D_G}{pq_x}
 &\leq Cp(1+x)\exp\{-\kappa_{\rho_0}x^2\}
 =o(1).
\label{eq:U_one_pair_negligible}
\end{align}
The last equality follows from
$\kappa_{\rho_0}x^2-\log p-\log(1+x)\to\infty$.

Write $S_T=\sum_j\mathbb P(A_j)$ and $S_G=pq_x$.  The first two
Bonferroni inequalities, together with
\eqref{eq:U_one_marginal_expansion}--\eqref{eq:U_one_pair_negligible},
give
\begin{align*}
 S_G\{1+o(1)\}-(1+o(1))D_G
 &\leq\mathbb P\Bigl(\bigcup_{j=1}^pA_j\Bigr)
 \leq S_G\{1+o(1)\},\\
 S_G-D_G
 &\leq\mathbb P\Bigl(\bigcup_{j=1}^pB_j\Bigr)
 \leq S_G.
\end{align*}
Since $D_G=o(S_G)$, both union probabilities equal
$S_G\{1+o(1)\}$, proving \mainEquation{3.3}.

For the absolute-value assertion, replace each coordinate by its two
signed copies.  Equation~\eqref{eq:U_pair_geometry} permits every sign
pair, and the two opposite events belonging to the same coordinate are
disjoint.  Thus the marginal sum is
$2pq_x\{1+o(1)\}$, while the sum of all distinct-coordinate Gaussian
pair intersections is at most
$4p^2\exp\{-x^2/(1+\rho_0)\}=o(pq_x)$.  The same two Bonferroni
inequalities prove \mainEquation{3.4}.  Since the argument
holds along every admissible sequence $(p_n,x_n)$, both convergences are
uniform.
\end{proof}

\subsection{Proof of Theorem 4.1}

\begin{proof}
Put $q_x=\overline\Phi(x)$ and, for the one-sided assertion, define
\begin{equation*}
 A_j=\{T_{\bar n}^{(j)}>x\},\qquad
 B_j=\{Z_j^{R_{\bar n}}>x\}.
\end{equation*}
The $k=1$ and $k=2$ cases of
Lemma~\ref{lem:fixed_dim_two_sample_U_general_R} give
\begin{align}
 \max_{j\leq p}\biggl|\frac{\mathbb P(A_j)}{q_x}-1\biggr|&=o(1),
 \label{eq:two_U_marginal_expansion}\\
 \max_{j<\ell}\biggl|
 \frac{\mathbb P(A_j\cap A_\ell)}
      {\mathbb P(B_j\cap B_\ell)}-1\biggr|&=o(1).
 \label{eq:two_U_pair_expansion}
\end{align}
Indeed, Condition~\textup{(C.3)} implies that every signed
two-dimensional principal submatrix has minimum eigenvalue at least
$1-\rho_0$ and inverse row sums at least $(1+\rho_0)^{-1}$.
The remainders in
\eqref{eq:two_U_marginal_expansion}--\eqref{eq:two_U_pair_expansion}
are therefore uniform in $\bar n$, the selected coordinates, and the
signs.

Let $D_{\bar n,G}=\sum_{j<\ell}\mathbb P(B_j\cap B_\ell)$.  The
bivariate Gaussian bound and Mills' inequality give
\begin{equation}
\label{eq:two_U_pair_sum}
 \frac{D_{\bar n,G}}{pq_x}
 \leq Cp(1+x)e^{-\kappa_{\rho_0}x^2}=o(1).
\end{equation}
Consequently, the first two Bonferroni inequalities show that both
$\mathbb P(\cup_jA_j)$ and $\mathbb P(\cup_jB_j)$ equal
$pq_x\{1+o(1)\}$.  This proves \mainEquation{4.1}.
Applying the same calculation to all signed coordinates changes the
marginal sum to $2pq_x\{1+o(1)\}$ and proves
\mainEquation{4.2}.

For completeness of Remark 4.1, suppose that within each sample, all projection correlations are bounded in absolute value by $\rho_0$. Put
$a_\ell=s_\ell^2/n_\ell$. For $j\ne k$,
\begin{align*}
 |(\Sigma_{\bar n})_{jk}|
 \leq\rho_0\sum_{\ell=1}^2
 a_\ell\sigma_\ell^{(j)}\sigma_\ell^{(k)}\leq\rho_0
 \Bigl(\sum_{\ell=1}^2a_\ell\sigma_\ell^{(j)2}\Bigr)^{1/2}
 \Bigl(\sum_{\ell=1}^2a_\ell\sigma_\ell^{(k)2}\Bigr)^{1/2}.
\end{align*}
The second inequality is Cauchy--Schwarz.  Division by the two diagonal
standard deviations gives $|\rho_{\bar n,jk}|\leq\rho_0$, verifying
Condition~\textup{(C.3)}.
\end{proof}

\subsection{Proof of Theorem 2.4}

For the proof below, put
\begin{equation*}
    b(r,\varkappa)=\frac{r/2-1-\varkappa}{r+1}.
\end{equation*}

\begin{proof}
Choose $d$ such that
\begin{equation}
\label{eq:two_sample_stitched_d}
 \frac{\varkappa}{\kappa_{\rho_0}}<d<
 \frac{2(r/2-1-\varkappa)}{r+1}.
\end{equation}
Such a $d$ exists because $\varkappa<\varkappa_*(r,\rho_0)$. Put
$x_*=\sqrt{d\log n}$. Lemma~\ref{lem:central_two_sample_relative}
proves both ratios uniformly for $0\leq x\leq x_*$. For
$x_*\leq x\ll n^{a_r}$, \mainTheorem{2.2}
and the proof of its nonasymptotic comparison give an error bounded by
\begin{equation*}
 C\Biggl\{\frac{(1+x)^r}{n^{r/2-1}}
 +(1+x)n^{-(r-2)/(2r)}+n^{-(r-2)/(r+4)}
 +p(1+x)e^{-\kappa_{\rho_0}x^2}\Biggr\}.
\end{equation*}
The first three terms tend to zero uniformly for $x\ll n^{a_r}$. The last term is bounded by
$n^{\varkappa-\kappa_{\rho_0}d+o(1)}=o(1)$, by the left inequality in
\eqref{eq:two_sample_stitched_d}. Combining the two ranges proves the
theorem.
\end{proof}

\subsection{Proof of Theorem 3.2}

\begin{proof}
Choose $d$ satisfying
\begin{equation*}
 \frac{\varkappa}{\kappa_{\rho_0}}<d<
 \frac{2(r/2-1-\varkappa)}{r+1}.
\end{equation*}
The right inequality is $d<2b(r,\varkappa)$. In the central region
$0\leq x\leq\sqrt{d\log n}$, Lemma~\ref{lem:central_U_transfer} and
Lemma~\ref{lem:central_region_relative}, applied to the H\'ajek
projection, yield the asserted relative approximation. In the tail
region, \mainTheorem{3.1} applies, because
$p(1+x)e^{-\kappa_{\rho_0}x^2}
\leq n^{\varkappa-\kappa_{\rho_0}d+o(1)}=o(1)$. The moderate-deviation
remainder is uniform for $x\ll n^{a_r}$. This proves both the
one-sided and absolute-value assertions.
\end{proof}

\subsection{Proof of Theorem 4.2}

\begin{proof}
Choose $d$ such that
\begin{equation*}
 \frac{\varkappa}{\kappa_{\rho_0}}<d<
 \frac{2(r/2-1-\varkappa)}{r+1}
\end{equation*}
and put $x_*=\sqrt{d\log n}$.  For $0\leq x\leq x_*$,
Lemma~\ref{lem:central_U_transfer} gives
\begin{equation*}
 \biggl|\mathbb P\Big(\max_jT_{\bar n}^{(j)}>x\Big)
   -\mathbb P\Big(\max_jL_{\bar n,j}>x\Big)\biggr|
 =o\bigl\{\overline\Phi(x)\bigr\}.
\end{equation*}
The Gaussian maximum probability is at least $\overline\Phi(x)$.
Combining the last display with
Lemma~\ref{lem:central_two_sample_relative} therefore proves the desired
relative approximation on the central region.  The signed-coordinate
versions of the same two lemmas give the absolute-value assertion there.

For $x_*\leq x\ll n^{a_r}$, the function
$(1+x)e^{-\kappa_{\rho_0}x^2}$ is decreasing for all sufficiently large
$n$, and hence
\begin{equation*}
 \sup_{x\geq x_*}p(1+x)e^{-\kappa_{\rho_0}x^2}
 \leq n^{\varkappa-\kappa_{\rho_0}d+o(1)}=o(1).
\end{equation*}
\mainTheorem{4.1} now proves both relative approximations on the
tail region.  The two regions cover the stated range.
\end{proof}

\subsection{Proof of Theorem 3.3}

\begin{proof}
Fix arbitrary sequences $p=p_n\geq1$ and $0\leq x\ll n^{a_r}$. For each
fixed $k$, Lemma~\ref{lem:fixed_dim_one_sample_U_general_R}, with
$R_h(J)=I_k$, gives uniformly over distinct indices
\begin{equation*}
 \mathbb P\bigg(\bigcap_{\ell=1}^k\{T_n^{(j_\ell)}>x\}\bigg)
 =\overline\Phi(x)^k\{1+o(1)\}.
\end{equation*}
Lemma~\ref{lem:bonferroni_transfer}, with
$q_n=\overline\Phi(x)$, therefore gives
\begin{equation*}
 \mathbb P\Big(\max_{1\leq j\leq p}T_n^{(j)}>x\Big)
 =[1-\{1-\overline\Phi(x)\}^p]\{1+o(1)\},
\end{equation*}
which is exactly the Gaussian denominator. For the absolute-value
version, summing the fixed-dimensional signed orthant approximation over
the $2^k$ sign patterns gives
\begin{equation*}
 \mathbb P\bigg(\bigcap_{\ell=1}^k\{|T_n^{(j_\ell)}|>x\}\bigg)
 =\{2\overline\Phi(x)\}^k\{1+o(1)\}.
\end{equation*}
A second application of Lemma~\ref{lem:bonferroni_transfer} completes the
proof. Since the initial sequence was arbitrary, the convergence is
uniform over all $p\geq1$ and the stated range of $x$.
\end{proof}

\subsection{Proof of Theorem 4.3}

\begin{proof}
Fix arbitrary sequences $p=p_n\geq1$ and $0\leq x\ll n^{a_r}$.
For every fixed $k$ and every set of distinct indices,
Lemma~\ref{lem:fixed_dim_two_sample_U_general_R}, with selected
correlation matrix $I_k$, gives
\begin{equation*}
 \mathbb P\big(\cap_{\ell=1}^k\{T_{\bar n}^{(j_\ell)}>x\}\big)
 =\overline\Phi(x)^k\{1+o(1)\}.
\end{equation*}
The error is uniform over the selected indices.  Apply
Lemma~\ref{lem:bonferroni_transfer} with
$q_n=\overline\Phi(x)$ to obtain
\begin{equation*}
 \mathbb P\Big(\max_{j\leq p}T_{\bar n}^{(j)}>x\Big)
 =[1-\{1-\overline\Phi(x)\}^p]\{1+o(1)\}.
\end{equation*}
The expression in brackets is exactly
$\mathbb P(\max_{j\leq p}Z_j^I>x)$.

For absolute values, sum the joint signed-coordinate approximation over
the $2^k$ sign patterns.  The resulting fixed-intersection identity is
\begin{equation*}
 \mathbb P\big(\cap_{\ell=1}^k\{|T_{\bar n}^{(j_\ell)}|>x\}\big)
 =\{2\overline\Phi(x)\}^k\{1+o(1)\}.
\end{equation*}
A second application of Lemma~\ref{lem:bonferroni_transfer} proves the
absolute-value assertion.  The initial sequences were arbitrary, so the
two convergences are uniform over all $p\geq1$ and all thresholds in the
stated range.
\end{proof}

\section{Proofs of Theorems 5.1 and 5.2}
\label{app_q_allp}

\subsection{Proof of Theorem 5.1}

\begin{proof}
We prove the two-sided result along arbitrary sequences
$p=p_n\geq1$ and $0\leq x\ll n^{a_r}$.  First pass to a subsequence on
which either $p$ is constant or $p\to\infty$.

If $p=p_0$ is fixed, expand both maxima by the finite
inclusion--exclusion formula.  Lemma
\ref{lem:fixed_dim_one_sample_U_general_R} applies to every signed
intersection of distinct coordinates.  When $x$ is bounded, the
Gaussian union probability is bounded away from zero.  When $x\to\infty$,
the sum of the absolute values of the finitely many Gaussian
intersection terms is at most $C_{p_0}\overline\Phi(x)$, while the union
probability is at least $\overline\Phi(x)$.  In both cases the relative
error of the finite expansion tends to zero.

Next suppose $p\to\infty$ and $x$ remains bounded along a further
subsequence, say $0\leq x\leq C_0$.  Let
\begin{equation*}
 N_G=\sum_{j=1}^p1_{\{|Z_j^{R_h}|>x\}},\qquad
 N_T=\sum_{j=1}^p1_{\{|T_n^{(j)}|>x\}}.
\end{equation*}
The normal comparison inequality of \cite{li2002normal} gives, uniformly
for $0\leq x\leq C_0$,
\begin{equation*}
 \Big|\operatorname{Cov}\big(1{\{|Z_j^{R_h}|>x\}},
          1{\{|Z_\ell^{R_h}|>x\}}\big)\Big|
 \leq C_{C_0}\big|\rho_{j\ell}^h\big|.
\end{equation*}
Consequently, Condition~\textup{(D.1)} and $c_0<2$ imply
\begin{equation*}
 \operatorname{Var}(N_G)\leq Cp+Cp^{c_0}=o(p^2).
\end{equation*}
Since $\mathbb EN_G=2p\overline\Phi(x)\geq c_{C_0}p$, Chebyshev's
inequality gives $\mathbb P(N_G=0)\to0$.  The $k=1,2$ cases of Lemma
\ref{lem:fixed_dim_one_sample_U_general_R} imply
\begin{equation*}
 \mathbb EN_T=\mathbb EN_G\{1+o(1)\},\qquad
 \mathbb E\{N_T(N_T-1)\}
 =\mathbb E\{N_G(N_G-1)\}+o(p^2).
\end{equation*}
It follows that $\operatorname{Var}(N_T)=o(p^2)$ and hence
$\mathbb P(N_T=0)\to0$.  The two maximum probabilities both converge
to one.

It remains to consider $p\to\infty$ and $x\to\infty$.  Put
$\psi_p(x)=2p\overline\Phi(x)$ and pass to a further subsequence on which
$\psi_p(x)$ tends to zero, infinity, or a finite positive limit.

If $\psi_p(x)\to0$, Lemma
\ref{lem:fixed_dim_one_sample_U_general_R} with $k=1,2$, the first two
Bonferroni inequalities, and
\eqref{eq:Q_rare_pair_sum} show that both the Studentized and Gaussian
union probabilities equal $\psi_p(x)\{1+o(1)\}$.

If $\psi_p(x)\to\infty$, let
$N_T=\sum_{j=1}^p1_{\{|T_n^{(j)}|>x\}}$.  The $k=1,2$ cases of Lemma
\ref{lem:fixed_dim_one_sample_U_general_R}, together with
\eqref{eq:Q_large_variance}, give
\begin{equation*}
 \mathbb EN_T=\psi_p(x)\{1+o(1)\},
 \qquad
 \operatorname{Var}(N_T)=o\{(\mathbb EN_T)^2\}.
\end{equation*}
Thus $\mathbb P(N_T=0)\to0$.  The same conclusion for the Gaussian count
follows directly from \eqref{eq:Q_large_variance}. Both maximum
probabilities therefore converge to one.

Finally suppose $\psi_p(x)\to\lambda\in(0,\infty)$. Fix $m$, apply the
Bonferroni inequalities truncated at orders $2m$ and $2m-1$ to both the
Studentized and Gaussian unions. For every $k\leq2m$, Lemma
\ref{lem:fixed_dim_one_sample_U_general_R} gives a uniform relative
error $o(1)$ for every signed $k$-fold intersection. By
Lemma~\ref{lem:Q_gaussian_tuple_estimates}, the sum of all corresponding
Gaussian $k$-fold probabilities is $O_m(1)$, hence the difference between
the Studentized and Gaussian $k$th Bonferroni sums is $o(1)$. The same
lemma shows that the Gaussian Bonferroni sums differ by $o(1)$ from the
independent Gaussian sums. Letting first $n\to\infty$ and then
$m\to\infty$ squeezes both maximum probabilities to the same limit
$1-e^{-\lambda}$. The ratio therefore converges to one.

Every subsequence has a further subsequence covered by one of the cases
above, which proves uniform convergence.  The one-sided result is obtained
by removing the sign sums and replacing $2p\overline\Phi(x)$ by
$p\overline\Phi(x)$.
\end{proof}

\subsection{Proof of Theorem 5.2}

\begin{proof}
We give the two-sided proof along arbitrary sequences
$p=p_n\geq1$ and $0\leq x\ll n^{a_r}$.  Pass first to a subsequence on
which either $p$ is constant or $p\to\infty$.

If $p=p_0$ is fixed, finite inclusion--exclusion expresses both maximum
probabilities as finite sums of signed intersections.
Lemma~\ref{lem:fixed_dim_two_sample_U_general_R} replaces each
Studentized intersection by its Gaussian counterpart with relative error
$o(1)$.  For bounded $x$, the Gaussian union probability is bounded
below by a positive constant.  For $x\to\infty$, the sum of the absolute
Gaussian terms is at most $C_{p_0}\overline\Phi(x)$ and the union
probability is at least $2\overline\Phi(x)$.  Division proves the claim
for fixed $p$.

Suppose next that $p\to\infty$ and $0\leq x\leq C_0$.  Define
\begin{equation*}
 N_G=\sum_{j=1}^p1_{\{|Z_j^{R_{\bar n}}|>x\}},\qquad
 N_T=\sum_{j=1}^p1_{\{|T_{\bar n}^{(j)}|>x\}}.
\end{equation*}
The Gaussian normal-comparison inequality and Condition~\textup{(D.1)}
give
\begin{equation*}
 \mathbb EN_G=2p\overline\Phi(x)\geq c_{C_0}p,\qquad
 \operatorname{Var}(N_G)\leq Cp+Cp^{c_0}=o(p^2).
\end{equation*}
The $k=1,2$ cases of
Lemma~\ref{lem:fixed_dim_two_sample_U_general_R} yield
\begin{align*}
 \mathbb EN_T=\mathbb EN_G\{1+o(1)\}, \qquad
 \mathbb E\{N_T(N_T-1)\}
 =\mathbb E\{N_G(N_G-1)\}+o(p^2).
\end{align*}
It follows that $\operatorname{Var}(N_T)=o(p^2)$.  Chebyshev's
inequality therefore gives
$\mathbb P(N_G=0)+\mathbb P(N_T=0)\to0$, so both maximum probabilities
converge to one.

It remains to take $p\to\infty$ and $x\to\infty$. Put
$\psi_p(x)=2p\overline\Phi(x)$ and pass to a further subsequence along
which $\psi_p(x)$ tends to zero, infinity, or a finite positive limit.

If $\psi_p(x)\to0$, the marginal and pairwise approximations from
Lemma~\ref{lem:fixed_dim_two_sample_U_general_R}, together with
\eqref{eq:Q_rare_pair_sum}, give
\begin{equation*}
 \mathbb P(N_T>0)=\psi_p(x)\{1+o(1)\},\qquad
 \mathbb P(N_G>0)=\psi_p(x)\{1+o(1)\}
\end{equation*}
by the first two Bonferroni inequalities.  If $\psi_p(x)\to\infty$, the
same $k=1,2$ approximations and \eqref{eq:Q_large_variance} give
\begin{equation*}
 \mathbb EN_T=\psi_p(x)\{1+o(1)\},\qquad
 \operatorname{Var}(N_T)=o\{(\mathbb EN_T)^2\}.
\end{equation*}
The Gaussian count satisfies the same variance conclusion.  Thus both
maximum probabilities again tend to one.

Finally, suppose $\psi_p(x)\to\lambda\in(0,\infty)$. For a fixed $m$,
truncate the two inclusion--exclusion formulas at orders $2m$ and
$2m-1$.  For every $k\leq2m$, the difference between the Studentized and
Gaussian $k$th Bonferroni sums is $o(1)$: the relative error of each term
is uniform by Lemma~\ref{lem:fixed_dim_two_sample_U_general_R}, and the
sum of its Gaussian comparators is $O_m(1)$ by
\eqref{eq:Q_gaussian_Bonferroni_sum}.  Equation
\eqref{eq:Q_gaussian_vs_independent_Bonferroni} then replaces the
Gaussian sums by the independent ones with an additional $o(1)$ error.
Letting first $n\to\infty$ and then $m\to\infty$ shows that both maximum
probabilities converge to $1-e^{-\lambda}$. Their ratio tends to one.

The one-sided argument deletes the sign sums and uses
$\psi_p(x)=p\overline\Phi(x)$. Since every subsequence of an arbitrary
admissible sequence has a further subsequence covered above, the
convergence is uniform.
\end{proof}

\section{Proofs of Theorems 5.3 and 5.4}
\label{app_block_allp}

\subsection{Proof of Theorem 5.3}

\begin{proof}
We prove the two-sided result along an arbitrary sequence
$0\leq x\ll n^{a_r}$.  For each block $\mathcal I_b$, define
\begin{equation*}
 A_{n,b}=\Big\{\max_{j\in\mathcal I_b}|T_n^{(j)}|>x\Big\},
 \qquad
 G_{n,b}=\Big\{\max_{j\in\mathcal I_b}|Z_j^{R_h}|>x\Big\},
 \qquad q_{n,b}=\mathbb P(G_{n,b}).
\end{equation*}
Because $R_h$ is block diagonal, the Gaussian block events are
independent.  Moreover,
\begin{equation*}
 2\overline\Phi(x)\leq q_{n,b}\leq2b_0\overline\Phi(x).
\end{equation*}
If $x$ stays bounded along a subsequence, first consider bounded $M_p$.
Then $p\leq b_0M_p$ is bounded, and finite inclusion--exclusion together
with Lemma~\ref{lem:fixed_dim_one_sample_U_general_R} proves the result.
If instead $M_p\to\infty$, put
\begin{equation*}
 N_G=\sum_{b=1}^{M_p}1_{G_{n,b}},\qquad
 N_T=\sum_{b=1}^{M_p}1_{A_{n,b}}.
\end{equation*}
For bounded $x$, the displayed marginal bounds give
$\mathbb EN_G\geq cM_p$, while independence gives
$\operatorname{Var}(N_G)\leq M_p$.  The finite within-block
inclusion--exclusion argument below, used for one and two selected
blocks, gives
\begin{equation*}
 \mathbb EN_T=\mathbb EN_G\{1+o(1)\},\qquad
 \mathbb E\{N_T(N_T-1)\}
 =\mathbb E\{N_G(N_G-1)\}+o(M_p^2).
\end{equation*}
Thus $\operatorname{Var}(N_T)=o(M_p^2)$, and both block-union
probabilities converge to one.

It remains to consider a subsequence on which $x\to\infty$.  On this
subsequence, $\max_bq_{n,b}\to0$ by the displayed marginal bounds. Fix distinct blocks $b_1,\ldots,b_k$. Within each block, use the inclusion--exclusion identity for the union of the signed coordinate exceedance events. Multiplying the $k$ identities expresses $\mathbb P(\cap_{\ell=1}^kA_{n,b_\ell})$ as a finite alternating sum of
joint signed-coordinate exceedance probabilities involving at most
$kb_0$ coordinates.  Condition~\textup{(E)} and
Lemma~\ref{lem:fixed_dim_one_sample_U_general_R} replace every such term
by its Gaussian counterpart with a relative error $o(1)$, uniformly over
the selected blocks.

There is no cancellation problem in this replacement.  Indeed, the sum
of the absolute values of all Gaussian terms coming from one block is at
most
\begin{equation*}
 \sum_{\emptyset\ne J\subseteq\mathcal I_b}
 \sum_{\varepsilon\in\{-1,1\}^{|J|}}
 \mathbb P(\varepsilon_jZ_j>x\ \forall j\in J)
 \leq C_{b_0}\overline\Phi(x)
 \leq C_{b_0}q_{n,b}.
\end{equation*}
The first inequality uses the fixed block size and the fact that every
intersection is bounded by any one of its marginal probabilities.
Across different Gaussian blocks the probabilities factorize.  Hence the
sum of the absolute Gaussian terms in the $k$-block expansion is bounded
by $C_{k,b_0}\prod_{\ell=1}^kq_{n,b_\ell}$.  We have therefore proved
\begin{equation*}
 \max_{b_1<\cdots<b_k}
 \Bigg|
 \frac{\mathbb P(\cap_{\ell=1}^kA_{n,b_\ell})}
      {\prod_{\ell=1}^kq_{n,b_\ell}}-1
 \Bigg|\to0
\end{equation*}
for every fixed $k$.  Lemma~\ref{lem:Poisson_binomial_transfer} gives
the absolute-value assertion of \mainTheorem{5.3}. The one-sided proof uses only
the positive exceedance events and is otherwise identical.
\end{proof}

\subsection{Proof of Theorem 5.4}

\begin{proof}
For block $\mathcal I_b$, define
\begin{equation*}
 A_{\bar n,b}=\Big\{\max_{j\in\mathcal I_b}|T_{\bar n}^{(j)}|>x\Big\},
 \qquad
 G_{\bar n,b}=\Big\{\max_{j\in\mathcal I_b}
                    |Z_j^{R_{\bar n}}|>x\Big\},
 \qquad q_{\bar n,b}=\mathbb P(G_{\bar n,b}).
\end{equation*}
The Gaussian block events are independent, and
\begin{equation}
\label{eq:two_block_marginal_bounds}
 2\overline\Phi(x)\leq q_{\bar n,b}
 \leq2b_0\overline\Phi(x).
\end{equation}

Consider first a subsequence on which $x$ is bounded.  If the number of
blocks is bounded, then $p$ is bounded and finite inclusion--exclusion,
together with
Lemma~\ref{lem:fixed_dim_two_sample_U_general_R}, proves the result.  If
the number of blocks tends to infinity, put
$N_G=\sum_b1_{G_{\bar n,b}}$ and
$N_T=\sum_b1_{A_{\bar n,b}}$.  Independence and
\eqref{eq:two_block_marginal_bounds} imply
\begin{equation*}
 \mathbb EN_G\geq cM_p,\qquad
 \operatorname{Var}(N_G)\leq M_p.
\end{equation*}
Expanding the event in each of one or two selected blocks by finite
inclusion--exclusion and applying the fixed-dimensional lemma gives
\begin{equation*}
 \mathbb EN_T=\mathbb EN_G\{1+o(1)\},\qquad
 \mathbb E\{N_T(N_T-1)\}
 =\mathbb E\{N_G(N_G-1)\}+o(M_p^2).
\end{equation*}
Thus $\operatorname{Var}(N_T)=o(M_p^2)$, and both block-union
probabilities tend to one.

Now take a subsequence on which $x\to\infty$.  By
\eqref{eq:two_block_marginal_bounds},
$\max_bq_{\bar n,b}\to0$.  Fix distinct blocks
$b_1,\ldots,b_k$.  Within every block, use the inclusion--exclusion formula for the union of its signed coordinate events.  Multiplying these $k$ formulas gives a finite alternating sum of signed-coordinate intersections involving at most $kb_0$
coordinates. Condition~\textup{(E)} verifies the geometric assumptions
of Lemma~\ref{lem:fixed_dim_two_sample_U_general_R}, hence each
Studentized term equals its Gaussian counterpart times $1+o(1)$,
uniformly over the selected blocks.

To control the alternating expansion, observe that the sum of the
absolute Gaussian terms contributed by block $b$ is bounded by
\begin{equation*}
 \sum_{\emptyset\ne J\subseteq\mathcal I_b}
 \sum_{\varepsilon\in\{-1,1\}^{|J|}}
 \mathbb P(\varepsilon_jZ_j>x,\ j\in J)
 \leq C_{b_0}\overline\Phi(x)
 \leq C_{b_0}q_{\bar n,b}.
\end{equation*}
Gaussian independence across blocks then bounds the sum of the absolute
terms in the $k$-block expansion by
$C_{k,b_0}\prod_{\ell=1}^kq_{\bar n,b_\ell}$.  It follows that
\begin{equation*}
 \max_{b_1<\cdots<b_k}
 \Bigg|
 \frac{\mathbb P(\cap_{\ell=1}^kA_{\bar n,b_\ell})}
      {\prod_{\ell=1}^kq_{\bar n,b_\ell}}-1
 \Bigg|\longrightarrow0.
\end{equation*}
All hypotheses of Lemma~\ref{lem:Poisson_binomial_transfer} are now
verified, proving the two-sided assertion.  Deleting the negative signed
events gives the one-sided result.
\end{proof}

\section{Proof of Proposition 6.1}
\label{app:applications}

We first control the error introduced by estimating the H\'ajek
projections.

\begin{lemma}
\label{lem:rank_plugin_rate}
For the bounded rank kernels and under the lower
bounds of projection variance in \mainProposition{6.1},
\begin{equation}
\label{eq:rank_plugin_rates}
 \lVert\widehat R_W-R_W\rVert_{\max}
 =O_{\mathbb P}\bigl(\{\log(2p)/n\}^{1/2}\bigr),
 \qquad
 \lVert\widehat R_{MW,\bar n}-R_{MW,\bar n}\rVert_{\max}
 =O_{\mathbb P}\bigl(\{\log(2p)/n\}^{1/2}\bigr).
\end{equation}
\end{lemma}

\begin{proof}
For the one-sample statistic, put
\begin{equation*}
 H_{ij}=\frac1{n-1}\sum_{k\ne i}h^{(j)}(X_i,X_k).
\end{equation*}
Then $U_n^{(j)}=n^{-1}\sum_iH_{ij}$ and the estimator in
\mainProposition{6.1} satisfies
\begin{equation}
\label{eq:rank_one_sample_cov_expansion}
 (\widehat\Gamma_W)_{jk}
 =\frac{n(n-1)}{(n-2)^2}
 \left\{\frac1n\sum_{i=1}^nH_{ij}H_{ik}
       -U_n^{(j)}U_n^{(k)}\right\}.
\end{equation}
Every $H_{ij}$ lies in $[0,1]$.  Replacing one observation changes
$H_{aj}$ by at most one, every $H_{ij}$ with $i\ne a$ by at most
$1/(n-1)$, and $U_n^{(j)}$ by at most $2/n$.  It follows from
\eqref{eq:rank_one_sample_cov_expansion} that any fixed entry of
$\widehat\Gamma_W$ changes by at most $C/n$.  The bounded-difference
inequality therefore gives
\begin{equation}
\label{eq:rank_one_sample_concentration}
 \mathbb P\{|(\widehat\Gamma_W)_{jk}
 -\mathbb E(\widehat\Gamma_W)_{jk}|>t\}
 \leq2\exp(-cnt^2).
\end{equation}

Let $m_j(x)=\mathbb E\{h^{(j)}(x,X_2)\}=\theta_j+g_j(x)$.  Conditional
on $X_1$, expansion of the two empirical averages gives
\begin{align*}
 \mathbb E(H_{1j}H_{1k}\mid X_1)
 &=m_j(X_1)m_k(X_1)\\
 &\quad+\frac1{n-1}\bigl[\mathbb E\{h^{(j)}(X_1,X_2)
 h^{(k)}(X_1,X_2)\mid X_1\}-m_j(X_1)m_k(X_1)\bigr].
\end{align*}
Consequently,
\begin{equation*}
 \mathbb E(H_{1j}H_{1k})
 =\theta_j\theta_k+\operatorname{Cov}\{g_j(X_1),g_k(X_1)\}
  +O(n^{-1})
\end{equation*}
uniformly in $j,k$. The bounded-difference constants of $U_n^{(j)}$
are $2/n$, the Efron--Stein inequality and Cauchy--Schwarz therefore
give $|\operatorname{Cov}(U_n^{(j)},U_n^{(k)})|\leq C/n$. Since the
prefactor in \eqref{eq:rank_one_sample_cov_expansion} is
$1+O(n^{-1})$, we obtain
\begin{equation*}
 \max_{j,k\leq p}\left|
 \mathbb E(\widehat\Gamma_W)_{jk}
 -\operatorname{Cov}\{g_j(X_1),g_k(X_1)\}\right|\leq C/n.
\end{equation*}
Combining this bound with \eqref{eq:rank_one_sample_concentration} and
a union bound over $p^2$ entries yields
\begin{equation}
\label{eq:rank_one_sample_Gamma_rate}
 \lVert\widehat\Gamma_W-\operatorname{Cov}\{g(X_1)\}\rVert_{\max}
 =O_{\mathbb P}\bigl(\{\log(2p)/n\}^{1/2}+n^{-1}\bigr).
\end{equation}

For the two-sample statistic, write
$H_{1i,j}=n_2^{-1}\sum_kh^{(j)}(X_i,Y_k)$ and
$H_{2k,j}=n_1^{-1}\sum_ih^{(j)}(X_i,Y_k)$.  Then
\begin{equation*}
 (\widehat\Gamma_\ell)_{jk}
 =\frac{n_\ell}{n_\ell-1}
 \left\{\frac1{n_\ell}\sum_iH_{\ell i,j}H_{\ell i,k}
       -U_{MW,\bar n}^{(j)}U_{MW,\bar n}^{(k)}\right\}.
\end{equation*}
Changing one $X$ observation changes a fixed entry of either empirical
projection covariance by at most $C/n_1$, the corresponding bound for
a $Y$ observation is $C/n_2$. Thus, the sum of squared
bounded-difference constants is at most $C(1/n_1+1/n_2)\leq2C/n$.

Conditioning on $X_1$ and expanding the product of the two averages over
the $Y$ sample gives
\begin{equation*}
 \mathbb E(H_{11,j}H_{11,k})
 =\theta_j\theta_k
  +\operatorname{Cov}\{g_{1j}(X_1),g_{1k}(X_1)\}+O(n_2^{-1}).
\end{equation*}
The Efron--Stein bound for $U_{MW,\bar n}^{(j)}$ is
$O(1/n_1+1/n_2)$. This proves a uniform $O(n^{-1})$ bias bound for
$\widehat\Gamma_1$; interchanging the samples proves the same bound for
$\widehat\Gamma_2$. Bounded differences and a union bound now imply
\begin{equation}
\label{eq:rank_two_sample_Gamma_rate}
 \max_{\ell=1,2}\lVert\widehat\Gamma_\ell
 -\operatorname{Cov}\{g_\ell(X_1^{(\ell)})\}\rVert_{\max}
 =O_{\mathbb P}\bigl(\{\log(2p)/n\}^{1/2}+n^{-1}\bigr).
\end{equation}
We have used the following elementary perturbation bound: if $A$ is a
covariance matrix with positive diagonal and $E$ is symmetric with
$\lVert E\rVert_{\max}\leq\min_jA_{jj}/2$, then
\begin{equation}
\label{eq:rank_correlation_perturbation}
 \lVert\operatorname{corr}(A+E)-\operatorname{corr}(A)\rVert_{\max}
 \leq C\frac{\lVert E\rVert_{\max}}{\min_jA_{jj}}.
\end{equation}
Indeed, add and subtract
$(A_{jk}+E_{jk})/(A_{jj}A_{kk})^{1/2}$ and apply the mean-value theorem
to $x\mapsto x^{-1/2}$, using
$|A_{jk}|\leq(A_{jj}A_{kk})^{1/2}$.

For the one-sample statistic, the minimum diagonal of
$\operatorname{Cov}\{g(X_1)\}$ is at least $b^2$.  Thus
\eqref{eq:rank_one_sample_Gamma_rate} and
\eqref{eq:rank_correlation_perturbation} prove the first assertion of
\eqref{eq:rank_plugin_rates} whenever the covariance error is at most
$b^2/2$.  This restriction causes no gap if
$a_n=\{\log(2p)/n\}^{1/2}$ does not tend to zero: on the event that the
covariance error is at most $K(a_n+n^{-1})$, either the perturbation
bound applies, or $a_n+n^{-1}\geq b^2/(2K)$ and the elementary bound
between two correlation matrices,
$\lVert A_1-A_2\rVert_{\max}\leq2$, is itself
$O(a_n+n^{-1})=O(a_n)$.  Since $K$ can be chosen with arbitrarily high
fixed probability, this proves the asserted $O_{\mathbb P}(a_n)$ rate
without presupposing $a_n\to0$.

For the two-sample statistic, set
\begin{equation*}
 A=\frac{\operatorname{Cov}\{g_1(X_1)\}}{n_1}
   +\frac{\operatorname{Cov}\{g_2(Y_1)\}}{n_2},
 \qquad
 E=\frac{\widehat\Gamma_1-\operatorname{Cov}\{g_1(X_1)\}}{n_1}
   +\frac{\widehat\Gamma_2-\operatorname{Cov}\{g_2(Y_1)\}}{n_2}.
\end{equation*}
The minimum diagonal of $A$ is at least
$b^2(n_1^{-1}+n_2^{-1})$, while
\begin{equation*}
 \frac{\lVert E\rVert_{\max}}{\min_j A_{jj}}
 =O_{\mathbb P}\bigl(\{\log(2p)/n\}^{1/2}+n^{-1}\bigr)
\end{equation*}
by \eqref{eq:rank_two_sample_Gamma_rate}.  Hence the perturbation
condition gives the required rate whenever the displayed ratio is at
most $1/2$.  On its complement, the same bound by two, combined with
the preceding fixed-$K$ dichotomy, again gives the
$O_{\mathbb P}(a_n)$ rate. This proves the second assertion of
\eqref{eq:rank_plugin_rates}.
\end{proof}

\begin{proof}
Both kernels take values in $\{0,1\}$.  Their third moments and
full-kernel variances are therefore uniformly bounded.  For the
one-sample kernel, the assumed projection-variance lower bound verifies
Condition~\textup{(B.1)}, and
\begin{equation}
\label{eq:bounded_kernel_B2}
 |h^{(j)}-\theta_j|^2\leq1
 \leq b^{-2}\operatorname{Var}\{g_j(X_1)\}
\end{equation}
verifies Condition~\textup{(B.2)} after its fixed constants are enlarged.
The two projection-variance bounds in the Mann--Whitney problem give
Condition~\textup{(C.1)}, and the same argument gives
Condition~\textup{(C.2)}.

For any correlation matrix $A$ and $0<\beta<1$, a union bound gives
\begin{equation}
\label{eq:rank_Gaussian_critical_upper_bound}
 c_\beta(A)\leq\{2\log(2p/\beta)\}^{1/2}.
\end{equation}
Indeed, for $t\geq0$,
$\mathbb P(\lVert Z^A\rVert_\infty>t)
\leq2p\exp(-t^2/2)$.

Under Condition (B.3) or Condition (C.3), apply \mainTheorem{3.2} or
\mainTheorem{4.2}. Under Condition~\textup{(D)}, use
\mainTheorem{5.1} or \mainTheorem{5.2}; under Condition~\textup{(E)},
use \mainTheorem{5.3} or \mainTheorem{5.4}. The Gaussian critical
values lie in the required moderate-deviation range by
\eqref{eq:rank_Gaussian_critical_upper_bound}.

For either pair $(\widehat R,R)=(\widehat R_W,R_W)$ or
$(\widehat R_{MW,\bar n},R_{MW,\bar n})$, Lemma~\ref{lem:rank_plugin_rate}
implies
\begin{equation*}
 \lVert\widehat R-R\rVert_{\max}
 \{1\vee\log(2p/\lVert\widehat R-R\rVert_{\max})\}^2
 =o_{\mathbb P}(1).
\end{equation*}
Here and below, this expression is defined as zero when
$\widehat R=R$.
In the first regime this follows because $p$ is polynomial and
$\varkappa<1/10$, in the second it follows from
$\log(2p)=o(n^{1/5})$.  For a correlation matrix $A$, let
$F_A(t)=\mathbb P(\lVert Z^A\rVert_\infty\leq t)$.  With
$\Delta=\lVert\widehat R-R\rVert_{\max}$, the Gaussian comparison
inequality of \cite{Chernozhukov2014comparison}, applied to the $2p$
signed coordinates, yields
\begin{equation}
\label{eq:rank_Gaussian_comparison}
 \sup_{t\geq0}|F_{\widehat R}(t)-F_R(t)|
 \leq C\Delta^{1/3}
 \{1\vee\log(2p/\Delta)\}^{2/3}
 =o_{\mathbb P}(1),
\end{equation}
where the right-hand side is defined as zero when $\Delta=0$.
Since there are only two relevant pairs, we may choose a common
deterministic sequence $\eta_n\downarrow0$, with
$\eta_n<\min(\alpha,1-\alpha)/2$, such that the supremum in
\eqref{eq:rank_Gaussian_comparison} is at most $\eta_n$ for both pairs
with probability tending to one.

For every correlation matrix $A$, including a singular one,
\begin{equation*}
 \mathbb P(\lVert Z^A\rVert_\infty=t)
 \leq\sum_{j=1}^p\mathbb P(|Z_j^A|=t)=0,
 \qquad t\geq0.
\end{equation*}
Thus $F_A$ is continuous and $F_A\{c_\beta(A)\}=1-\beta$.  On the
preceding high-probability event, the definition of the quantile gives
\begin{equation}
\label{eq:rank_random_critical_bracket}
 c_{\alpha+\eta_n}(R)
 \leq c_\alpha(\widehat R)
 \leq c_{\alpha-\eta_n}(R).
\end{equation}
Let $M_n$ denote the relevant maximum of the absolute studentized rank
statistics under its null.  Equation
\eqref{eq:rank_random_critical_bracket} gives, on the same event,
\begin{equation*}
 \{M_n>c_{\alpha-\eta_n}(R)\}
 \subseteq\{M_n>c_\alpha(\widehat R)\}
 \subseteq\{M_n>c_{\alpha+\eta_n}(R)\}.
\end{equation*}
The two endpoints are deterministic and, by
\eqref{eq:rank_Gaussian_critical_upper_bound}, lie in the range of our moderate deviation theorems. After adding the probability of the complementary event to the two bounds, our theorems give
\begin{equation*}
 \alpha-\eta_n+o(1)
 \leq\mathbb P\{M_n>c_\alpha(\widehat R)\}
 \leq\alpha+\eta_n+o(1),
\end{equation*}
hence both tests have asymptotic level $\alpha$.

In both regimes of \mainProposition{6.1},
$a_n=\{\log(2p)/n\}^{1/2}\to0$.  The diagonal parts of
\eqref{eq:rank_one_sample_Gamma_rate} and
\eqref{eq:rank_two_sample_Gamma_rate}, together with the assumed lower
variance bounds, therefore imply
\begin{align*}
 \mathbb P\Bigl\{\min_{j\leq p}s_{1j}^2\geq b^2/2\Bigr\}\longrightarrow1,\qquad \mathbb P\Bigl\{\min_{j\leq p}\widehat\sigma_{MW,\bar n,j}^2
 \geq \tfrac12b^2(n_1^{-1}+n_2^{-1})\Bigr\}\longrightarrow1.
\end{align*}
Here $s_{1j}^2=(\widehat\Gamma_W)_{jj}$ for the order-two
one-sample kernel, and
$\widehat\sigma_{MW,\bar n,j}^2
=(\widehat\Gamma_1)_{jj}/n_1+(\widehat\Gamma_2)_{jj}/n_2$.
Consequently, with probability tending to one, every studentizer is
positive and the events that every target index belongs to its stated
interval are exactly
\begin{equation*}
 \max_{j\leq p}\left|\frac{\sqrt n(U_n^{(j)}-\theta_j)}{2s_{1j}}\right|
 \leq c_\alpha(\widehat R_W)
\end{equation*}
and
\begin{equation*}
 \max_{j\leq p}\left|
 \frac{U_{MW,\bar n}^{(j)}-\theta_j}
      {\widehat\sigma_{MW,\bar n,j}}\right|
 \leq c_\alpha(\widehat R_{MW,\bar n}),
\end{equation*}
respectively. Adding the $o(1)$ probability of the complementary
studentizer event, the preceding proof shows that both probabilities converge to $1-\alpha$.
\end{proof}

\end{document}